%% file: main_isit_long.tex
\documentclass[conference,letterpaper]{IEEEtran}
\IEEEoverridecommandlockouts
\usepackage{cite}
\usepackage{amsmath,amssymb,amsfonts,amsthm,mathtools}
\usepackage{bm}
\usepackage{braket}
\usepackage{graphicx}
\usepackage{tikz}
\usetikzlibrary{positioning,fit,backgrounds,calc,decorations.pathreplacing,arrows.meta}
\usepackage{pgfplots}
\pgfplotsset{compat=1.18}
\usepgfplotslibrary{groupplots,fillbetween,statistics}
\usetikzlibrary{patterns}
\definecolor{fblue}{HTML}{0F4D92}\definecolor{fbluelt}{HTML}{3775BA}\definecolor{fbluebg}{HTML}{EAF1F9}
\definecolor{fred}{HTML}{B64342}\definecolor{fredlt}{HTML}{E9A6A1}\definecolor{fredbg}{HTML}{F6CFCB}
\definecolor{fgreen}{HTML}{8BCF8B}\definecolor{fgreendk}{HTML}{3B7A3B}\definecolor{fgreenbg}{HTML}{DDF3DE}
\definecolor{fviolet}{HTML}{9A4D8E}\definecolor{fgold}{HTML}{FFD700}
\definecolor{fneutral}{HTML}{CFCECE}\definecolor{fgraymid}{HTML}{767676}\definecolor{fgraydk}{HTML}{4D4D4D}\definecolor{fblack}{HTML}{272727}
\pgfplotsset{f4p/.style={
  axis lines=left, axis line style={line width=0.8pt, -}, tick style={line width=0.8pt, black},
  tick align=outside, major tick length=2.5pt, minor tick length=1.5pt,
  every tick label/.append style={font=\scriptsize}, label style={font=\footnotesize},
  title style={font=\footnotesize, yshift=-1pt}, legend style={draw=none, fill=none, font=\scriptsize, row sep=-1pt},
  legend cell align=left, every axis plot/.append style={line width=1.2pt},
  clip mode=individual, scaled ticks=false}}
\definecolor{isitnavy}{HTML}{0F4D92}
\definecolor{isitbluebg}{HTML}{EBF2F8}
\definecolor{isitwarm}{HTML}{8A5A00}
\definecolor{isitwarmbg}{HTML}{FBF3E8}
\definecolor{isitred}{HTML}{B64342}
\definecolor{isitredbg}{HTML}{FBECEB}
\definecolor{isitgray}{HTML}{EFEFEF}
\usepackage{booktabs}
\usepackage{enumitem}
\usepackage{url}
\usepackage{cleveref}

\newtheoremstyle{isitplain}{1.5pt plus 0.4pt minus 0.2pt}{1.5pt plus 0.4pt minus 0.2pt}{\itshape}{}{\bfseries}{.}{0.5em}{}
\newtheoremstyle{isitdef}{1.5pt plus 0.4pt minus 0.2pt}{1.5pt plus 0.4pt minus 0.2pt}{\normalfont}{}{\bfseries}{.}{0.5em}{}
\theoremstyle{isitplain}
\newtheorem{theorem}{Theorem}
\newtheorem{lemma}{Lemma}
\newtheorem{proposition}{Proposition}
\newtheorem{corollary}{Corollary}
\theoremstyle{isitdef}
\newtheorem{definition}{Definition}
\newtheorem{example}{Example}
\newtheorem{remark}{Remark}
\makeatletter
\renewenvironment{proof}[1][\proofname]{\par
  \pushQED{\qed}%
  \normalfont \topsep1.5pt plus 0.5pt minus 0.5pt\relax
  \trivlist
  \item[\hskip\labelsep\itshape #1\@addpunct{.}]\ignorespaces
}{%
  \popQED\endtrivlist\@endpefalse
}
\makeatother

\newcommand{\isitenddef}{\nobreak\hfill$\triangle$}
\newcommand{\isitendenv}{\nobreak\hfill$\square$}

\crefname{theorem}{Theorem}{Theorems}
\Crefname{theorem}{Theorem}{Theorems}
\crefname{lemma}{Lemma}{Lemmas}
\Crefname{lemma}{Lemma}{Lemmas}
\crefname{proposition}{Proposition}{Propositions}
\Crefname{proposition}{Proposition}{Propositions}
\crefname{corollary}{Corollary}{Corollaries}
\Crefname{corollary}{Corollary}{Corollaries}
\crefname{definition}{Definition}{Definitions}
\Crefname{definition}{Definition}{Definitions}
\crefname{example}{Example}{Examples}
\Crefname{example}{Example}{Examples}
\crefname{remark}{Remark}{Remarks}
\Crefname{remark}{Remark}{Remarks}
\crefname{section}{Section}{Sections}
\Crefname{section}{Section}{Sections}
\crefname{table}{Table}{Tables}
\Crefname{table}{Table}{Tables}
\crefname{figure}{Fig.}{Figs.}
\Crefname{figure}{Fig.}{Figs.}

\newcommand{\Tr}{\mathrm{Tr}}
\newcommand{\defeq}{\triangleq}


\setlist{topsep=0.5pt,partopsep=0pt,parsep=0pt,itemsep=0pt}
\AtBeginDocument{%
  \setlength{\abovedisplayskip}{1.6pt plus 0.4pt minus 0.3pt}%
  \setlength{\belowdisplayskip}{1.6pt plus 0.4pt minus 0.3pt}%
  \setlength{\abovedisplayshortskip}{1.2pt plus 0.4pt minus 0.3pt}%
  \setlength{\belowdisplayshortskip}{1.2pt plus 0.4pt minus 0.3pt}%
}

\title{R\'enyi Entanglement Area Laws for Purified Gibbs States: Sharp Threshold and Upper Bounds}

\author{\IEEEauthorblockN{Chun Hei Michael Shiu\textsuperscript{1,2} and Yuwen Huang\textsuperscript{1,*}}
\IEEEauthorblockA{\textsuperscript{1}Thrust of Data Science and Analytics, The Hong Kong University of Science and Technology (Guangzhou), China\\
\textsuperscript{2}Department of Electrical and Computer Engineering, University of British Columbia, Vancouver, BC, Canada\\
Email: shiuchm@student.ubc.ca, yuwen.huang@ieee.org}%
\thanks{\textsuperscript{*}Corresponding author: Yuwen Huang (e-mail: yuwen.huang@ieee.org).}}

\begin{document}
\maketitle

\begin{abstract}
Adding an auxiliary copy represents a mixed thermal Gibbs state as a pure state, the purified Gibbs state. Pairing each region of a bipartition with its copy measures pure-state entanglement via R\'enyi entropies. An area law, bounding these entropies by inverse temperature $\beta$, local dimension, locality, and crossing strength rather than the number of sites, is sufficient for compact tensor-network approximations. Prior bounds address mixed-state correlations, approximate representations, or geometrically restricted systems, leaving open which orders $\alpha \in (0,\infty]$ admit this law on arbitrary graphs.

We prove that, for fixed locality and local dimension, this area law holds if and only if $\alpha \geq 1/2$, yielding upper bounds linear in crossing strength. For $0 < \alpha < 1/2$, splitting fixed strength over more weak crossing pairs causes divergence, although those states remain arbitrarily close to bond-dimension-one states. Bounding the crossing-term count restores area laws below $1/2$ in commuting and high-temperature bounded-degree systems. For $\alpha > 1$, a quantum-affinity bound halves both the state-dependent and operator-norm mutual-information bounds at $\alpha = \infty$ (prefactor $1/2$ asymptotically sharp among general bipartite Hamiltonians) and retains a relative-entropy bound quadratic in $\beta$ without the full Gibbs state. On ten $12$-qubit models, model-wise median ratios to the exact $\alpha = 1/2$ R\'enyi entropy span $1.05$ to $1.55$ (single instance up to $2.52$). At $\alpha = \infty$ and $\beta = 0.8$, our full-state-free hybrid bound is tighter than the state-dependent mutual-information bound on all $97$ instances and $6.74$ to $18.98$ times tighter than the operator-norm bound on model means. Across $500$ random graphs, median ratios to exact $\alpha = 1/2$ entropy are $1.82$ (evaluated) and $2.22$ (partition-function-free). Matrix-product-operator estimates remain nearly constant up to $64$ qubits.
\end{abstract}

\section{Introduction}
\label{sec:isit_intro}

A quantum system in thermal equilibrium is described by its Gibbs state~\cite{AmicoFazioOsterlohVedral2008,EisertCramerPlenio2010}. As Hilbert-space dimension grows exponentially with the number of sites~\cite{Feynman1982}, compact representations of this state require limited entanglement~\cite{VerstraeteMurgCirac2008,EisertCramerPlenio2010}. Because representing large quantum systems is challenging, a natural approach exploits decomposing a given system into small subsystems, whose joint representation depends on the entanglement generated across their boundary. For a pure state, region entropy (entanglement entropy) measures entanglement, but a positive-temperature Gibbs state is mixed~\cite{NielsenChuang2010}: even uncoupled regions carry thermal entropy, obscuring entanglement. Adding an auxiliary copy yields a pure state, the \emph{purified Gibbs state} (thermofield double state~\cite{TakahashiUmezawa1975,Israel1976,Watrous2018}). Dividing the system into two regions, each together with its copy, gives their entanglement entropy~\cite{DuttaFaulkner2021}.

The purified Gibbs state underlies tensor networks, including projected entangled pair states (PEPS)~\cite{Hastings2006,MolnarSchuchVerstraeteCirac2015} and matrix product density operators~\cite{GuthJarkovskyMolnarSchuchCirac2020}, as well as neural quantum states~\cite{NysCarrasquilla2025}. An \emph{area law}, where entanglement entropy scales with inter-region interactions rather than the number of sites~\cite{EisertCramerPlenio2010}, provides a sufficient condition for efficiency. For one-dimensional systems, an $\alpha < 1$ R\'enyi entropy area law guarantees an efficient matrix product state~\cite{VerstraeteCirac2006}, whereas a von Neumann ($\alpha = 1$) area law does not~\cite{SchuchWolfVerstraeteCirac2008}. Conversely, large low-order entropies need not preclude compact approximations. This motivates identifying which properties of the crossing interactions control the entanglement of the purified Gibbs state.

One line bounds mixed-state correlations~\cite{Alhambra2023}: linear mutual-information laws on arbitrary graphs by Wolf \emph{et al.}~\cite{WolfVerstraeteHastingsCirac2008}, negativity~\cite{she16}, variational R\'enyi mutual informations on commuting, high-temperature, and one-dimensional (1D) systems~\cite{ScaletAlhambraStyliarisCirac2021}, and cluster-expansion decay~\cite{KlieschGogolinKastoryanoRieraEisert2014}. Because $S_\infty$ never exceeds mutual information~\cite{burri2026minreflected} and bounds orders $\alpha > 1$ within $\alpha/(\alpha-1)$, Wolf \emph{et al.}~\cite{WolfVerstraeteHastingsCirac2008} imply $\alpha > 1$ laws, diverging as $\alpha \to 1^+$.

\begin{table*}[t]
\centering
\scriptsize
\caption{Comparison with prior thermal area-law results for quantum Gibbs states.}
\label{tab:isit_lit_comparison}
\renewcommand{\arraystretch}{0.74}
\setlength{\tabcolsep}{1.2pt}
\begin{tabular*}{\textwidth}{@{\extracolsep{\fill}}llllll@{}}
\toprule
Work & Bounded Quantity & R\'enyi Order $\alpha$ & Inverse-Temperature Scaling & Graph Requirement & Sharp $\alpha$ Threshold \\
\midrule
Wolf \emph{et al.}~\cite{WolfVerstraeteHastingsCirac2008} & Quantum mutual information & Implies $\alpha \in (1,\infty]$ & Linear & Arbitrary graph & None \\
Moln\'ar \emph{et al.}~\cite{MolnarSchuchVerstraeteCirac2015} & Approximate PEPS log-bond & Not applicable & Linear (log site/error factor) & Bounded-degree & None \\
Scalet \emph{et al.}~\cite{ScaletAlhambraStyliarisCirac2021} & Variational R\'enyi mutual info & Orders $\alpha > 0$ & Linear (commuting), nonlinear (1D, high-temp) & Commuting or lattice & None \\
Kuwahara \emph{et al.}~\cite{KuwaharaAlhambraAnshu2021} & Mutual info / 1D purification & $\alpha \in (0,1]$ (1D) & Sublinear ($\alpha = 1$), near-linear ($\alpha < 1$) & Regular lattice & None \\
\textbf{This work} & \textbf{Purified Gibbs R\'enyi entropy} & \textbf{All $\alpha \in [1/2,\infty]$} & \textbf{Linear (sharp)} & \textbf{Arbitrary (strength)} & \textbf{At $\alpha = 1/2$} \\
\bottomrule
\end{tabular*}
\end{table*}

A second line builds tensor-network approximations and purifications~\cite{MolnarSchuchVerstraeteCirac2015,GuthJarkovskyMolnarSchuchCirac2020,KuwaharaAlhambraAnshu2021}. Moln\'ar \emph{et al.}~\cite{MolnarSchuchVerstraeteCirac2015} attain PEPS log-bond linear in inverse temperature (times a log site-error factor) on bounded-degree graphs. Kuwahara \emph{et al.}~\cite{KuwaharaAlhambraAnshu2021} reach sublinear $2/3$-power scaling on regular lattices and 1D purification bounds for $0 < \alpha \leq 1$ with quasilinear-time algorithms. Both rely on bounded-degree or lattice assumptions (\cref{tab:isit_lit_comparison}). In particular, a few strong crossing interaction terms and many weak crossing interaction terms may have the same total strength. Studying different R\'enyi orders allows us to distinguish their effects on entanglement.

It therefore remains open for which R\'enyi orders $\alpha \in (0,\infty]$ the purified Gibbs state obeys an area law controlled solely by temperature and crossing strength, independent of interaction-graph topology. We resolve this question (\cref{tab:isit_alpha_regimes}) by combining a projective-norm bound~\cite{Zanardi2001,Watrous2018,Ryan2002,AubrunSzarek2017} for $\alpha \geq 1/2$, a spectral-width bound for $\alpha > 1$, and matching lower bounds.

\begin{table*}[t]
\centering
\scriptsize
\caption{Classification of R\'enyi entanglement entropies of the purified Gibbs state across orders $\alpha \in (0,\infty]$.}
\label{tab:isit_alpha_regimes}
\renewcommand{\arraystretch}{0.73}
\setlength{\tabcolsep}{1.5pt}
\begin{tabular*}{\textwidth}{@{\extracolsep{\fill}}llll@{}}
\toprule
R\'enyi Order $\alpha$ & Strength-Controlled Bound & Tightness & Main Result \\
\midrule
$0 < \alpha < 1/2$ & None (requires crossing-term count) & Diverges at fixed crossing strength & No strength-controlled law (\cref{thm:isit_tight,cor:isit_iff,prop:isit_term_count}) \\
$\alpha = 1/2$ & Projective-norm bound & Equality (explicit family) & Area-law threshold (\cref{thm:isit_entropic,thm:isit_tight,cor:isit_iff}) \\
$1/2 < \alpha \leq 1$ & Projective-norm bound & Linear scaling sharp & Strength-controlled area law (\cref{thm:isit_entropic,cor:isit_area}) \\
$1 < \alpha < \infty$ & Projective, relative-entropy, and spectral bounds & Halves Wolf \emph{et al.}\ bounds & Mutual non-dominance (\cref{thm:isit_spectral,prop:isit_nondom}) \\
$\alpha = \infty$ & Projective, relative-entropy, and spectral bounds & Prefactor $1/2$ (non-local) & Halves Wolf \emph{et al.} (\cref{thm:isit_spectral,prop:isit_spec_sharp}) \\
\bottomrule
\end{tabular*}
\end{table*}

Our main contributions are as follows.
\begin{enumerate}
    \setlength{\itemsep}{0pt}
    \item \emph{Threshold at $\alpha = 1/2$:} For fixed local dimension $d$ and locality $k$, we prove a strength-controlled area law holds on arbitrary graphs if and only if $\alpha \geq 1/2$, with bounds linear in $\beta$. For $0 < \alpha < 1/2$, splitting fixed strength over more weak pairs causes divergence, whereas bounding the crossing-term count restores area laws in commuting and high-temperature bounded-degree systems.
    \item \emph{Affinity and spectral-width bounds ($\alpha > 1$):} A relative-entropy bound retains $O(\beta^2)$ scaling without the full Gibbs state, and the quantum affinity inequality halves both bounds of Wolf \emph{et al.}~\cite{WolfVerstraeteHastingsCirac2008} at $\alpha = \infty$ with prefactor $1/2$ asymptotically sharp among general (non-local) bipartite Hamiltonians. Neither $C_\beta$ nor the full affinity/spectral bound is always tighter across $\alpha \in (1,\infty]$ even for two qubits ($d = 2, k = 2$), whereas comparing $C_\beta$ with the spectral-width bound alone covers $\alpha > 3$ at $d = 2$ and all $\alpha > 1$ at $d = 2^q$.
    \item \emph{Numerical validation:} On ten $12$-qubit models at $\beta = 0.8$, model-wise median ratios to exact $S_{1/2}$ span $1.05$ to $1.55$ (single instance up to $2.52$). At $\alpha = \infty$, our full-state-free hybrid bound is tighter than the state-dependent Wolf bound on all $97$ instances at $\beta = 0.8$ and $6.74$ to $18.98$ times tighter than the operator-norm bound on model means. On $500$ random graphs, median ratios to exact $S_{1/2}$ are $1.82$ (evaluated) and $2.22$ (partition-function-free) versus $11.06$ (basis bound), and matrix-product-operator estimates remain nearly constant up to $64$ qubits.
\end{enumerate}
Code, data, and Lean~4 proofs are available at \url{https://github.com/YuwenHuang0/purified-gibbs-area-law}.

\section{Preliminaries}
\label{sec:isit_prelim}
We formalize the quantum system model, purified Gibbs states, R\'enyi entanglement entropies, and projective cross norms. All Hilbert spaces are finite-dimensional, logarithms are base $e$, and $[N] \defeq \{1,\dots,N\}$ for every integer $N \geq 1$. On any Hilbert space $\mathcal{K}$, we write linear operators $\mathcal{L}(\mathcal{K})$ (with identity $\bm{I}_{\mathcal{K}}$ or $\bm{I}$), Hermitian subspace $\mathcal{L}_{\mathrm{Herm}}(\mathcal{K})$, and density operators $\mathcal{S}(\mathcal{K}) \defeq \{\bm{\rho} \in \mathcal{L}_{\mathrm{Herm}}(\mathcal{K}) \mid \bm{\rho} \succeq 0,\ \Tr(\bm{\rho}) = 1\}$, where $\bm{A} \succeq \bm{B}$ means $\bm{A} - \bm{B}$ is positive semidefinite. Every operator $\bm{M} \in \mathcal{L}(\mathcal{K})$ has Hermitian transpose $\bm{M}^\mathsf{H}$, operator norm (largest singular value) $\|\bm{M}\|_\infty$, and Hilbert--Schmidt norm $\|\bm{M}\|_2 \defeq \bigl(\Tr(\bm{M}^\mathsf{H}\bm{M})\bigr)^{\!\! 1/2}$. Additional conventions appear in Appendix~\ref{app:prelim}.

\subsection{Local Hamiltonians and Purified Gibbs States}
A local Hamiltonian sums few-site interaction terms. For integers $n \geq 1$ and $d \geq 2$, each site $v \in [n]$ carries a Hilbert space $\mathcal{H}_v$ with $2 \leq \dim(\mathcal{H}_v) \leq d$ (qubits when $d = 2$), forming $\mathcal{H} \defeq \bigotimes_{v=1}^n \mathcal{H}_v$. For integers $m \geq 1$ and $k \in [n]$, a Hamiltonian $\bm{H} = \sum_{\ell=1}^m \bm{h}_\ell \in \mathcal{L}_{\mathrm{Herm}}(\mathcal{H})$ is called \emph{$k$-local} if each term $\bm{h}_\ell = \tilde{\bm{h}}_\ell \otimes \bigotimes_{v \in [n] \setminus \mathcal{X}_\ell} \bm{I}_{\mathcal{H}_v}$ acts via $\tilde{\bm{h}}_\ell \in \mathcal{L}_{\mathrm{Herm}}\bigl(\bigotimes_{v \in \mathcal{X}_\ell} \mathcal{H}_v\bigr)$ on a subset $\mathcal{X}_\ell \subseteq [n]$ with $1 \leq |\mathcal{X}_\ell| \leq k$.

Partitioning $[n]$ into $L \subseteq [n]$ and $R \defeq [n] \setminus L$, written $L \mid R$, gives $\mathcal{H} = \mathcal{H}_L \otimes \mathcal{H}_R$ with $\mathcal{H}_L \defeq \bigotimes_{v \in L} \mathcal{H}_v$, $\mathcal{H}_R \defeq \bigotimes_{v \in R} \mathcal{H}_v$, $\bm{I}_L \defeq \bm{I}_{\mathcal{H}_L}$, and $\bm{I}_R \defeq \bm{I}_{\mathcal{H}_R}$ (empty spaces equal $\mathbb{C}$, with zero entropy). Using crossing indices $\mathcal{C}(L) \defeq \{\ell \in [m] \mid \mathcal{X}_\ell \cap L \neq \emptyset \text{ and } \mathcal{X}_\ell \cap R \neq \emptyset\}$, the crossing interaction is $\bm{V} \defeq \sum_{\ell \in \mathcal{C}(L)} \bm{h}_\ell$ with crossing strength
\begin{equation}
    \lambda_{\bm{H}}(L) \defeq \sum_{\ell \in \mathcal{C}(L)} \|\bm{h}_\ell\|_\infty. \label{eq:isit_cross}
\end{equation}
Generally, any $\bm{H} \in \mathcal{L}_{\mathrm{Herm}}(\mathcal{H}_L \otimes \mathcal{H}_R)$ decomposes into Hermitian operators $\bm{H}_L$ on $\mathcal{H}_L$, $\bm{H}_R$ on $\mathcal{H}_R$, $\bm{V}$ on $\mathcal{H}$, and decoupled $\bm{H}_0$ via
\begin{equation}
    \bm{H} = \bm{H}_0 + \bm{V}, \qquad \bm{H}_0 \defeq \bm{H}_L \otimes \bm{I}_R + \bm{I}_L \otimes \bm{H}_R. \label{eq:isit_bipart}
\end{equation}

\begin{figure*}[t]
\centering
\input{figures/tikz/fig1_mechanism.tex}
\caption{Area-law mechanism on the 1D Ising chain (\cref{ex:isit_chain}): (a) boundary split, (b) purified bipartition, and (c) R\'enyi-order bounds.}
\label{fig:isit_bipartition}
\end{figure*}
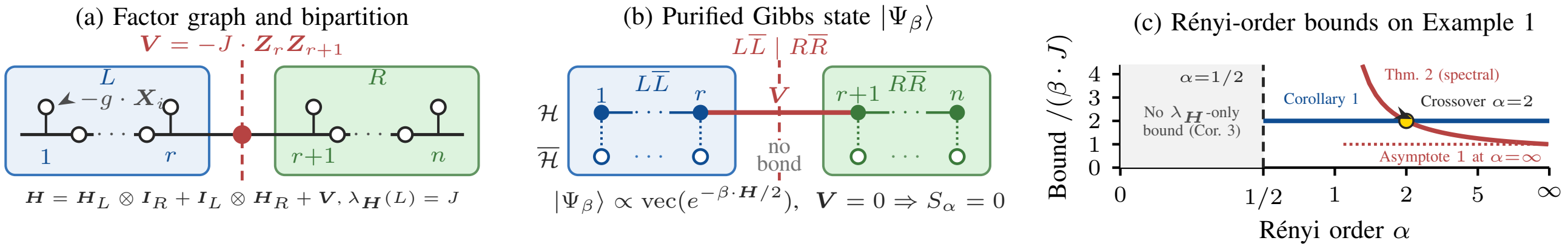

At inverse temperature $\beta \geq 0$, we define $Z_{\beta} \colon \mathcal{L}_{\mathrm{Herm}}(\mathcal{H}) \to \mathbb{R}_{>0}$ by $Z_{\beta}(\bm{H}) \defeq \Tr(e^{-\beta \cdot \bm{H}})$, Gibbs state $\bm{\rho}_{\beta} \defeq e^{-\beta \cdot \bm{H}}/Z_{\beta}(\bm{H}) \in \mathcal{S}(\mathcal{H})$, and Boltzmann half-operator $\bm{A}_{\beta} \defeq e^{-\beta \cdot \bm{H}/2}$. Adjoining an auxiliary copy $\overline{\mathcal{H}} \defeq \overline{\mathcal{H}_L} \otimes \overline{\mathcal{H}_R}$ (copies $\overline{L}, \overline{R}$), a product orthonormal basis $\{\ket{j}\}_{j=0}^{\dim(\mathcal{H})-1}$, and the map $\mathrm{vec} \colon \mathcal{L}(\mathcal{H}) \to \mathcal{H} \otimes \overline{\mathcal{H}}$ via $\mathrm{vec}(\bm{M}) \defeq \sum_{j=0}^{\dim(\mathcal{H})-1} (\bm{M}\ket{j}) \otimes \ket{j}$, the \emph{purified Gibbs state} (thermofield double state~\cite{TakahashiUmezawa1975,Israel1976,Watrous2018}) is $\ket{\Psi_\beta} \defeq \mathrm{vec}(\bm{A}_\beta)/\sqrt{Z_\beta(\bm{H})}$, with $\Tr_{\overline{\mathcal{H}}}(\ket{\Psi_\beta}\bra{\Psi_\beta}) = \bm{\rho}_\beta$. Pairing copies gives bipartition $L\overline{L} \mid R\overline{R}$ on $(\mathcal{H}_L \otimes \overline{\mathcal{H}_L}) \otimes (\mathcal{H}_R \otimes \overline{\mathcal{H}_R})$ (\cref{fig:isit_bipartition}(b)).

\begin{example}[One-dimensional quantum Ising chain] \label{ex:isit_chain}
The symbols $\bm{X}, \bm{Y}, \bm{Z} \in \mathcal{L}_{\mathrm{Herm}}(\mathbb{C}^2)$ denote the Pauli matrices. For integer $n \geq 2$ qubits ($\mathcal{H}_v = \mathbb{C}^2$) and real $J, g > 0$, the 1D transverse-field Ising model (TFIM)~\cite{Sachdev2011} is $\bm{H} \defeq -J \cdot \sum_{i=1}^{n-1} \bm{Z}_i \bm{Z}_{i+1} - g \cdot \sum_{i=1}^n \bm{X}_i$, where $\bm{X}_i, \bm{Z}_i$ act on qubit $i$ and $\bm{I}_{\mathbb{C}^2}$ elsewhere. Its interaction hypergraph~\cite{KlieschGogolinKastoryanoRieraEisert2014,Alhambra2023} has qubit vertices and term hyperedges, drawn as a factor graph in \cref{fig:isit_bipartition}(a) with term nodes and qubit wires. Splitting after $r \in [n-1]$ into $L = [r]$ and $R = \{r+1,\dots,n\}$ gives $\bm{V} = -J \cdot \bm{Z}_r \bm{Z}_{r+1}$ and $\lambda_{\bm{H}}(L) = J$.\isitendenv
\end{example}

In Subsection~\ref{subsec:isit_renyi}, we quantify entanglement across the purified bipartition $L\overline{L} \mid R\overline{R}$.

\subsection{R\'enyi Entropy and Projective Cross Norms}\label{subsec:isit_renyi}
Bipartite R\'enyi entropies quantify entanglement, and cross norms link order one-half to operator decompositions. For $\bm{\rho}_{L\overline{L}} \defeq \Tr_{R\overline{R}}(\ket{\Psi_\beta}\bra{\Psi_\beta}) \in \mathcal{S}(\mathcal{H}_L \otimes \overline{\mathcal{H}_L})$, any density operator $\bm{\rho} \in \mathcal{S}(\mathcal{K})$ on a Hilbert space $\mathcal{K}$, and $\alpha \in (0,\infty) \setminus \{1\}$, the quantum R\'enyi entropy~\cite{Renyi1961,tom15,Watrous2018} $S_\alpha \colon \mathcal{S}(\mathcal{K}) \to \mathbb{R}_{\geq 0}$ is $S_\alpha(\bm{\rho}) \defeq 1/(1-\alpha) \cdot \log\bigl(\Tr(\bm{\rho}^\alpha)\bigr)$, with limits $S_1(\bm{\rho}) \defeq -\Tr\bigl(\bm{\rho}\log(\bm{\rho})\bigr)$ and $S_\infty(\bm{\rho}) \defeq -\log(\|\bm{\rho}\|_\infty)$. We write $S_\alpha(\Psi_\beta; L\overline{L}) \defeq S_\alpha(\bm{\rho}_{L\overline{L}})$.

R\'enyi monotonicity~\cite[Cor.~4.1]{tom15} states that $\alpha \mapsto S_\alpha(\bm{\rho}) \colon (0,\infty] \to \mathbb{R}_{\geq 0}$ is non-increasing. Hence $S_\alpha(\Psi_\beta; L\overline{L}) \leq S_{1/2}(\Psi_\beta; L\overline{L})$ holds for all $\alpha \geq 1/2$, reducing all $\alpha \geq 1/2$ bounds to $\alpha = 1/2$.

\begin{definition}[Strength-controlled area law] \label{def:isit_area_law}
A R\'enyi order $\alpha \in (0, \infty]$ is called \emph{strength-controlled} if there exists a function $f_\alpha \colon \mathbb{R}_{\geq 0}^2 \times \mathbb{Z}_{\geq 2} \times \mathbb{Z}_{\geq 1} \to \mathbb{R}_{\geq 0}$ such that $S_\alpha(\Psi_\beta; L\overline{L}) \leq f_\alpha\bigl(\beta, \lambda_{\bm{H}}(L), d, k\bigr)$ holds for all $n, m \geq 1$, $d \geq 2$, $k \in [n]$, $k$-local Hermitian $\bm{H}$, bipartitions $L \mid R$, and $\beta \geq 0$.\isitenddef
\end{definition}

Next, projective cross norms quantify tensor decompositions of $\bm{A}_\beta$ and $\bm{V}$ across $\mathcal{H}_L \otimes \mathcal{H}_R$.

\begin{definition}[Projective cross norms~\cite{Ryan2002,AubrunSzarek2017}] \label{def:isit_cross_norms}
For $p \in \{2, \infty\}$, the projective cross norm $\|\cdot\|_{\pi,p} \colon \mathcal{L}(\mathcal{H}_L \otimes \mathcal{H}_R) \to \mathbb{R}_{\geq 0}$ on any operator $\bm{M} \in \mathcal{L}(\mathcal{H}_L \otimes \mathcal{H}_R)$ is defined by
\begin{equation*}
    \|\bm{M}\|_{\pi,p} \defeq \inf \biggl\{ \sum_{u=1}^q \|\bm{A}_u\|_p \cdot \|\bm{B}_u\|_p \;\Big|\; \bm{M} = \sum_{u=1}^q \bm{A}_u \otimes \bm{B}_u \biggr\},
\end{equation*}
where the infimum runs over all integers $q \geq 1$ and operators $\bm{A}_u \in \mathcal{L}(\mathcal{H}_L)$ and $\bm{B}_u \in \mathcal{L}(\mathcal{H}_R)$.\isitenddef
\end{definition}

At $\alpha = 1/2$, $\|\bm{A}_\beta\|_{\pi,2}$ determines $S_{1/2}(\Psi_\beta; L\overline{L})$ exactly.

\begin{lemma}[Exact projective-norm formula at $\alpha = 1/2$] \label{lem:isit_schmidt_entropy}
For any $\bm{H} \in \mathcal{L}_{\mathrm{Herm}}(\mathcal{H}_L \otimes \mathcal{H}_R)$ and $\beta \geq 0$, $\ket{\Psi_\beta}$ satisfies
\begin{equation*}
    S_{1/2}(\Psi_\beta; L\overline{L}) = 2 \cdot \log\biggl(\frac{\|\bm{A}_\beta\|_{\pi,2}}{\sqrt{Z_\beta(\bm{H})}}\biggr).
\end{equation*}
\end{lemma}
\begin{proof} See Appendix~\ref{app:prelim}. \end{proof}

In Section~\ref{sec:isit_proj}, we apply \cref{lem:isit_schmidt_entropy} to bound all orders $\alpha \geq 1/2$.

\section{Area-Law Upper Bounds for $\alpha \geq 1/2$}
\label{sec:isit_proj}
Perturbing a decoupled Boltzmann operator yields upper bounds for all orders at least one-half. At $\bm{V} = 0$, $\ket{\Psi_\beta}$ factorizes across $L\overline{L} \mid R\overline{R}$ with zero entropy, matching $\|\bm{A}_\beta\|_{\pi,2} = \sqrt{Z_\beta(\bm{H}_0)}$ in \cref{lem:isit_schmidt_entropy}. For general $\bm{V}$, Appendix~\ref{app:proj} (\cref{thm:isit_proj_op}) proves $\|\bm{A}_\beta\|_{\pi,2} \leq \sqrt{Z_\beta(\bm{H}_0)} \cdot e^{\beta \cdot \|\bm{V}\|_{\pi,\infty}/2}$, yielding our first bound via \cref{lem:isit_schmidt_entropy} and R\'enyi monotonicity.

\begin{theorem}[Projective-norm area-law bound] \label{thm:isit_entropic}
For a Hermitian Hamiltonian $\bm{H} = \bm{H}_0 + \bm{V}$ as in decomposition~\eqref{eq:isit_bipart} and any $\beta \geq 0$, every $\alpha \in [1/2, \infty]$ satisfies
\begin{equation}
    S_\alpha(\Psi_\beta; L\overline{L}) \leq \beta \cdot \|\bm{V}\|_{\pi,\infty} + \log\biggl(\frac{Z_\beta(\bm{H}_0)}{Z_\beta(\bm{H})}\biggr). \label{eq:isit_entropic}
\end{equation}
\end{theorem}
\begin{proof} See Appendix~\ref{app:proj}. \end{proof}

Shifting local terms between $\bm{V}$ and $(\bm{H}_L, \bm{H}_R)$ preserves $\bm{H}$. With $\bm{K}_0 \defeq \bm{K}_L \otimes \bm{I}_R + \bm{I}_L \otimes \bm{K}_R$, the set $\mathcal{D}(\bm{H}; L \mid R)$ collects all Hermitian triples $(\bm{K}_L, \bm{K}_R, \bm{W})$ on $\mathcal{H}_L, \mathcal{H}_R, \mathcal{H}$ obeying $\bm{K}_0 + \bm{W} = \bm{H}$. Minimizing bound~\eqref{eq:isit_entropic} over $\mathcal{D}(\bm{H}; L \mid R)$ defines the scalar \emph{thermal separator cost} $C_\beta(\bm{H}; L \mid R) \in \mathbb{R}_{\geq 0}$ (abbreviated $C_\beta$) as
\begin{equation}
    C_\beta \defeq \inf_{\substack{(\bm{K}_L, \bm{K}_R, \bm{W}) \\ \in \mathcal{D}(\bm{H}; L \mid R)}}
    \biggl(\beta \cdot \|\bm{W}\|_{\pi,\infty} + \log\Bigl(\frac{Z_\beta(\bm{K}_0)}{Z_\beta(\bm{H})}\Bigr)\biggr). \label{eq:isit_sep_cost}
\end{equation}
For any $(\bm{K}_L, \bm{K}_R, \bm{W}) \in \mathcal{D}(\bm{H}; L \mid R)$ with decoupled Gibbs state $\bm{\rho}_0 \defeq e^{-\beta \cdot \bm{K}_0}/Z_\beta(\bm{K}_0) \in \mathcal{S}(\mathcal{H})$, non-negativity of the quantum relative entropy $D(\bm{\rho}_0 \| \bm{\rho}_\beta) \geq 0$ (Bogoliubov inequality~\cite{NielsenChuang2010}) gives $\log\bigl(Z_\beta(\bm{K}_0)/Z_\beta(\bm{H})\bigr) \leq \beta \cdot \Tr(\bm{\rho}_0 \bm{W}) \leq \beta \cdot \|\bm{W}\|_\infty$. Substituting into~\eqref{eq:isit_sep_cost} eliminates $Z_\beta(\bm{H})$, yielding $n$-independent bounds.

\begin{corollary}[Boundary-only area-law bound] \label{cor:isit_var}
For $\bm{H} \in \mathcal{L}_{\mathrm{Herm}}(\mathcal{H})$, $\alpha \in [1/2, \infty]$, $\beta \geq 0$, and $(\bm{K}_L, \bm{K}_R, \bm{W}) \in \mathcal{D}(\bm{H}; L \mid R)$ with $\bm{\rho}_0 = e^{-\beta \cdot \bm{K}_0}/Z_\beta(\bm{K}_0)$,
\begin{align*}
    S_\alpha(\Psi_\beta; L\overline{L}) \leq C_\beta(\bm{H}; L \mid R) &\leq \beta \cdot \bigl(\|\bm{W}\|_{\pi,\infty} + \Tr(\bm{\rho}_0 \bm{W})\bigr) \\*
    &\leq \beta \cdot \bigl(\|\bm{W}\|_{\pi,\infty} + \|\bm{W}\|_\infty\bigr).
\end{align*}
In particular, any decomposition $\bm{H} = \bm{H}_0 + \bm{V}$ gives $S_\alpha(\Psi_\beta; L\overline{L}) \leq \beta \cdot \bigl(\|\bm{V}\|_{\pi,\infty} + \|\bm{V}\|_\infty\bigr)$.
\end{corollary}
\begin{proof} See Appendix~\ref{app:proj}. \end{proof}

In \cref{ex:isit_chain}, the equalities $\|\bm{V}\|_{\pi,\infty} = \|\bm{V}\|_\infty = J$ give $S_\alpha(\Psi_\beta; L\overline{L}) \leq 2 \cdot \beta \cdot J$ (\cref{fig:isit_bipartition}(c)). In Section~\ref{sec:isit_spec}, we refine this bound for $\alpha > 1$.

\begin{figure*}[t]
    \centering
    \input{figures/tikz/fig2_bounds.tex}
    \caption{Bound comparisons and threshold sharpness: (a)--(b) two-qubit projective versus spectral-width comparisons at $\alpha = \infty$ (\cref{prop:isit_nondom}) and (c) the $\alpha = 1/2$ threshold (\cref{thm:isit_tight}).}
    \label{fig:isit_bounds}
\end{figure*}
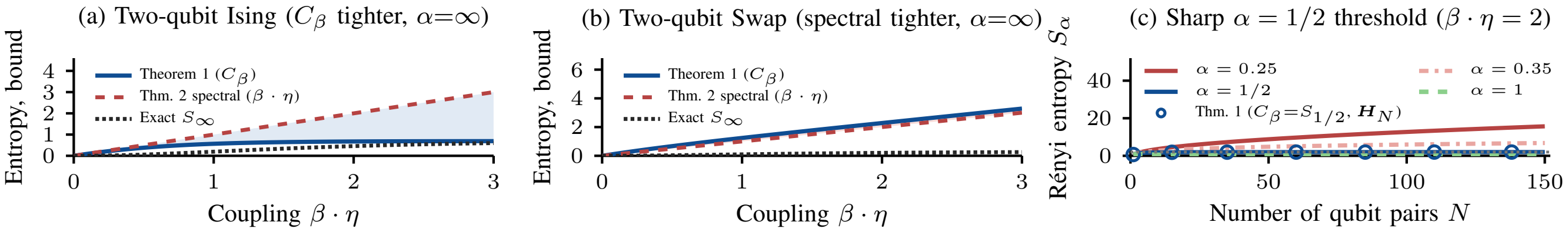

\section{Refined Area-Law Bounds for $\alpha > 1$}
\label{sec:isit_spec}
Comparing the purified state with a decoupled product state yields an order-dependent bound above one. Because standard R\'enyi inequalities~\cite{tom15,Watrous2018} yield $S_\alpha(\Psi_\beta; L\overline{L}) \leq \alpha/(\alpha-1) \cdot S_\infty(\Psi_\beta; L\overline{L})$ for $\alpha > 1$, it suffices to bound $S_\infty(\Psi_\beta; L\overline{L}) = -\log(\|\bm{\rho}_{L\overline{L}}\|_\infty)$.

In order to bound $S_\infty(\Psi_\beta; L\overline{L})$, we apply the quantum affinity inequality (Appendix~\ref{app:spec}, \cref{lem:isit_affinity}) against any decoupled Gibbs state $\bm{\rho}_0 = e^{-\beta \cdot \bm{K}_0}/Z_\beta(\bm{K}_0)$ with $(\bm{K}_L, \bm{K}_R, \bm{W}) \in \mathcal{D}(\bm{H}; L \mid R)$, or against the marginal product state $\bm{\rho}_L \otimes \bm{\rho}_R$ (defining reduced states $\bm{\rho}_L \defeq \Tr_R(\bm{\rho}_\beta) \in \mathcal{S}(\mathcal{H}_L)$ and $\bm{\rho}_R \defeq \Tr_L(\bm{\rho}_\beta) \in \mathcal{S}(\mathcal{H}_R)$). Writing $\lambda_{\max}, \lambda_{\min} \colon \mathcal{L}_{\mathrm{Herm}}(\mathcal{H}) \to \mathbb{R}$ for the largest and smallest eigenvalues, minimizing the one-sided relative entropy $D(\bm{\rho}_0 \| \bm{\rho}_\beta) = \beta \cdot \Tr(\bm{\rho}_0 \bm{W}) - \log\bigl(Z_\beta(\bm{K}_0)/Z_\beta(\bm{H})\bigr)$ and the energy range $\lambda_{\max}(\bm{W}) - \lambda_{\min}(\bm{W})$ over $\mathcal{D}(\bm{H}; L \mid R)$ defines the scalars $D_\beta(\bm{H}; L \mid R) \in \mathbb{R}_{\geq 0}$ and \emph{crossing spectral width} $\Delta_\lambda(\bm{H}; L \mid R) \in \mathbb{R}_{\geq 0}$ as
\begin{align}
    D_\beta(\bm{H}; L \mid R) &\defeq \inf_{\substack{(\bm{K}_L, \bm{K}_R, \bm{W}) \\ \in \mathcal{D}(\bm{H}; L \mid R)}} D(\bm{\rho}_0 \| \bm{\rho}_\beta), \nonumber \\*
    \Delta_\lambda(\bm{H}; L \mid R) &\defeq \inf_{\substack{(\bm{K}_L, \bm{K}_R, \bm{W}) \\ \in \mathcal{D}(\bm{H}; L \mid R)}} \bigl(\lambda_{\max}(\bm{W}) - \lambda_{\min}(\bm{W})\bigr). \label{eq:isit_delta_lambda}
\end{align}
These quantities yield our unified $\alpha > 1$ area-law bounds, directly halving both bounds of Wolf \emph{et al.}~\cite[Eq.~(3)]{WolfVerstraeteHastingsCirac2008}.

\begin{theorem}[Affinity and spectral-width area-law bounds] \label{thm:isit_spectral}
For any $\bm{H} \in \mathcal{L}_{\mathrm{Herm}}(\mathcal{H}_L \otimes \mathcal{H}_R)$ and $\beta \geq 0$ (writing $D_\beta$ and $\Delta_\lambda$ for $D_\beta(\bm{H}; L \mid R)$ and $\Delta_\lambda(\bm{H}; L \mid R)$),
\begin{equation}
\begin{aligned}
    S_\infty(\Psi_\beta; L\overline{L}) &\leq \min\Bigl\{D_\beta,\, \frac{\beta}{2} \cdot \Delta_\lambda\Bigr\}, \\
    S_\alpha(\Psi_\beta; L\overline{L}) &\leq \frac{\alpha}{\alpha-1} \cdot \min\Bigl\{D_\beta,\, \frac{\beta}{2} \cdot \Delta_\lambda\Bigr\}
\end{aligned}
\label{eq:isit_spec_bounds}
\end{equation}
for all $1 < \alpha < \infty$. Moreover, every $(\bm{K}_L, \bm{K}_R, \bm{W}) \in \mathcal{D}(\bm{H}; L \mid R)$ satisfies
\begin{equation}
\begin{aligned}
    S_\infty(\Psi_\beta; L\overline{L}) &\leq \frac{\beta}{2} \cdot \Tr\bigl(\bm{W}(\bm{\rho}_L \otimes \bm{\rho}_R - \bm{\rho}_\beta)\bigr) \\
    &\leq \frac{\beta}{2} \cdot \bigl(\lambda_{\max}(\bm{W}) - \lambda_{\min}(\bm{W})\bigr) \leq \beta \cdot \|\bm{W}\|_\infty.
\end{aligned}
\label{eq:isit_wolf_halving}
\end{equation}
\end{theorem}
\begin{proof} See Appendix~\ref{app:spec}. \end{proof}

Chain~\eqref{eq:isit_wolf_halving} halves both the state-dependent mutual-information bound $\beta \cdot \Tr\bigl(\bm{W}(\bm{\rho}_L \otimes \bm{\rho}_R - \bm{\rho}_\beta)\bigr)$ and the operator-norm bound $2 \cdot \beta \cdot \|\bm{W}\|_\infty$ of Wolf \emph{et al.}~\cite[Eq.~(3)]{WolfVerstraeteHastingsCirac2008} at $\alpha = \infty$. Simultaneously, $D_\beta(\bm{H}; L \mid R)$ in bound~\eqref{eq:isit_spec_bounds} retains quadratic high-temperature scaling $O(\beta^2)$ using only decoupled boundary expectations and partition-function ratios, requiring zero expectation on the full Gibbs state $\bm{\rho}_\beta$. Setting $\bm{W} = \bm{V}$ in~\eqref{eq:isit_bipart} gives $\Delta_\lambda(\bm{H}; L \mid R) \leq 2 \cdot \|\bm{V}\|_\infty$, independent of $\bm{H}_L$, $\bm{H}_R$, and $n$. In \cref{ex:isit_chain}, $\Delta_\lambda(\bm{H}; L \mid R) \leq 2 \cdot J$ gives $S_\alpha(\Psi_\beta; L\overline{L}) \leq (\alpha \cdot \beta)/(\alpha-1) \cdot J$, improving upon $2 \cdot \beta \cdot J$ (\cref{cor:isit_var}) for $\alpha > 2$ and halving to $\beta \cdot J$ at $\alpha = \infty$ (\cref{fig:isit_bipartition}(c)). More generally, because $\lambda_{\max}(\bm{W}) - \lambda_{\min}(\bm{W}) \leq 2 \cdot \|\bm{W}\|_\infty \leq \|\bm{W}\|_{\pi,\infty} + \|\bm{W}\|_\infty$ (Appendix~\ref{app:prelim}, \cref{lem:isit_norms}(ii)), the spectral-width bound in~\eqref{eq:isit_spec_bounds} is at least as tight as the norm-only bound of \cref{cor:isit_var} for all $\alpha \geq 2$.

Compared with $C_\beta(\bm{H}; L \mid R)$ in \cref{cor:isit_var}, however, neither $C_\beta(\bm{H}; L \mid R)$ nor the spectral-width bound in~\eqref{eq:isit_spec_bounds} is always tighter for any $\alpha > 1$ when local dimension may grow with $\alpha$ (or for $\alpha > 3$ at fixed $d = 2$). Moreover, for the full bound $B_\alpha \defeq \alpha/(\alpha-1) \cdot \min\{D_\beta(\bm{H}; L \mid R),\, (\beta/2) \cdot \Delta_\lambda(\bm{H}; L \mid R)\}$ in~\eqref{eq:isit_spec_bounds} (with prefactor $1$ at $\alpha = \infty$), neither $C_\beta(\bm{H}; L \mid R)$ nor $B_\alpha$ is always tighter for any $\alpha \in (1,\infty]$ even for two qubits ($d = 2$, $k = 2$). Combining \cref{cor:isit_var,thm:isit_spectral} yields $S_\alpha(\Psi_\beta; L\overline{L}) \leq \min\{C_\beta(\bm{H}; L \mid R),\, B_\alpha\}$ for $1 < \alpha \leq \infty$. Large projective norm relative to spectral width favors the spectral-width bound in~\eqref{eq:isit_spec_bounds}, whereas partition-function cancellation favors $C_\beta$. More specifically, these two bounds capture different aspects of the crossing interaction. The projective-norm bound accounts for its decomposition into product operators and the partition-function correction, whereas the spectral-width bound depends on its energy range. We illustrate both the spectral-width and full-bound comparisons in \cref{prop:isit_nondom} (\cref{fig:isit_bounds}(a)--(b)).

\begin{proposition}[Projective versus affinity and spectral comparisons] \label{prop:isit_nondom}
For any $\beta, \eta > 0$, four comparison regimes arise (with local Paulis $\bm{X}_L, \bm{Y}_L, \bm{Z}_L$ and $\bm{X}_R, \bm{Y}_R, \bm{Z}_R$ on $\mathbb{C}^2 \otimes \mathbb{C}^2$).
\begin{enumerate}
    \setlength{\itemsep}{0pt}
    \item \textbf{Ising coupling ($C_\beta$ tighter):} For $\bm{H} = \eta \cdot \bm{X}_L \otimes \bm{X}_R$, we have $C_\beta(\bm{H}; L \mid R) < (\beta/2) \cdot \Delta_\lambda(\bm{H}; L \mid R) = \beta \cdot \eta$ and $C_\beta(\bm{H}; L \mid R) < \log(2)$ (\cref{fig:isit_bounds}(a)), yielding $C_\beta(\bm{H}; L \mid R) < (\alpha \cdot \beta)/\bigl(2 \cdot (\alpha-1)\bigr) \cdot \Delta_\lambda(\bm{H}; L \mid R)$ for all $1 < \alpha < \infty$.
    \item \textbf{Swap coupling (spectral-width bound tighter):} For $\bm{H} = -\eta \cdot \bm{S}_2$ with swap operator $\bm{S}_2 \defeq (1/2) \cdot (\bm{I}_L \otimes \bm{I}_R + \bm{X}_L \otimes \bm{X}_R + \bm{Y}_L \otimes \bm{Y}_R + \bm{Z}_L \otimes \bm{Z}_R)$ obeying $\bm{S}_2^2 = \bm{I}_L \otimes \bm{I}_R$, we have $(\beta/2) \cdot \Delta_\lambda(\bm{H}; L \mid R) = \beta \cdot \eta < C_\beta(\bm{H}; L \mid R)$ at $\alpha = \infty$ (\cref{fig:isit_bounds}(b)). Defining $\alpha_0 \colon \mathbb{R}_{>0} \to (3,\infty)$ by $\alpha_0(\beta \cdot \eta) \defeq C_\beta(\bm{H}; L \mid R)/\bigl(C_\beta(\bm{H}; L \mid R) - \beta \cdot \eta\bigr)$, we have $\alpha_0(\beta \cdot \eta) > 3$ with $\lim_{\beta \cdot \eta \to 0^+} \alpha_0(\beta \cdot \eta) = 3$, and $(\alpha \cdot \beta)/\bigl(2 \cdot (\alpha-1)\bigr) \cdot \Delta_\lambda(\bm{H}; L \mid R) < C_\beta(\bm{H}; L \mid R)$ for all $\alpha \in \bigl(\alpha_0(\beta \cdot \eta), \infty\bigr)$.
    \item \textbf{Block-swap family (spectral-width, all $\alpha > 1$):} On $\mathcal{H}_L = \mathcal{H}_R = (\mathbb{C}^2)^{\otimes q}$ of dimension $d \defeq 2^q$ (integer $q \geq 1$), with block swap $\bm{F}_d \defeq \bm{S}_2^{\otimes q}$, Hamiltonian $\bm{H}_d \defeq -\eta \cdot \bm{F}_d$, and scaled coupling $x \defeq \beta \cdot \eta$, we have $C_\beta(\bm{H}_d; L \mid R) = d \cdot x - \log\bigl(\cosh(x) + \sinh(x)/d\bigr)$ and $\Delta_\lambda(\bm{H}_d; L \mid R) = 2 \cdot \eta$. Choosing $d > 1 + \alpha/(\alpha - 1)$ yields $\alpha \cdot \beta/\bigl(2 \cdot (\alpha - 1)\bigr) \cdot \Delta_\lambda(\bm{H}_d; L \mid R) < C_\beta(\bm{H}_d; L \mid R)$, whereas the first-qubit Ising coupling $\eta \cdot \bm{X}_{L,1} \otimes \bm{X}_{R,1}$ (identity on the remaining $q - 1$ qubit pairs) on the same space reverses this inequality for all $\alpha \in (1,\infty)$.
    \item \textbf{Two-qubit $XZ$ coupling (full bound~\eqref{eq:isit_spec_bounds}, all $\alpha \in (1,\infty]$):} On $\mathbb{C}^2 \otimes \mathbb{C}^2$ with $\bm{H}_{\mathrm{XZ}} \defeq -\eta \cdot (\bm{X}_L \otimes \bm{X}_R + \bm{Z}_L \otimes \bm{Z}_R)$ and $x = \beta \cdot \eta$, we have $C_\beta(\bm{H}_{\mathrm{XZ}}; L \mid R) = S_{1/2}(\Psi_\beta; L\overline{L}) = 2 \cdot x - 2 \cdot \log\bigl(\cosh(x)\bigr)$, crossing spectral width $\Delta_\lambda(\bm{H}_{\mathrm{XZ}}; L \mid R) = 4 \cdot \eta$, and $2 \cdot \log\bigl(\cosh(x)\bigr) - x \leq D_\beta(\bm{H}_{\mathrm{XZ}}; L \mid R) \leq 2 \cdot \log\bigl(\cosh(x)\bigr)$. With $B_\alpha = \alpha/(\alpha-1) \cdot \min\{D_\beta(\bm{H}_{\mathrm{XZ}}; L \mid R),\, (\beta/2) \cdot \Delta_\lambda(\bm{H}_{\mathrm{XZ}}; L \mid R)\}$ (prefactor $1$ at $\alpha = \infty$), we obtain $B_\alpha < C_\beta(\bm{H}_{\mathrm{XZ}}; L \mid R)$ whenever $0 < x \leq 2 \cdot (\alpha - 1)/(2 \cdot \alpha - 1)$ (or $0 < x \leq 1$ at $\alpha = \infty$), whereas $C_\beta(\bm{H}_{\mathrm{XZ}}; L \mid R) < B_\alpha$ holds simultaneously for all $\alpha \in (1,\infty]$ whenever $x \geq 3$.
\end{enumerate}
\end{proposition}
\begin{proof} See Appendix~\ref{app:spec}. \end{proof}

In Section~\ref{sec:isit_area}, we specialize \cref{cor:isit_var,thm:isit_spectral} to $k$-local systems.

\input{figures/generated/tab3_main_isit.tex}

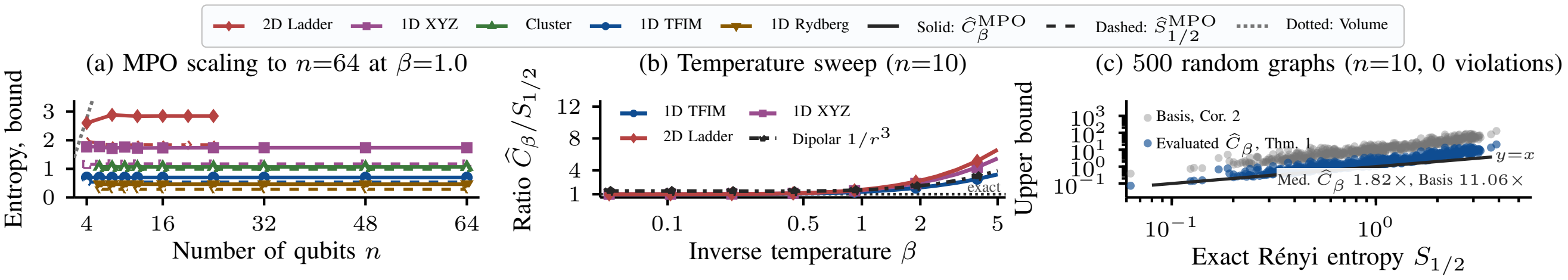
\begin{figure*}[t]
    \centering
    \input{figures/tikz/fig3_exp_main.tex}
    \caption{Empirical validation: (a) MPO estimates to $n = 64$ at $\beta = 1.0$, (b) temperature sweep at $n = 10$, and (c) $500$ random graphs at $n = 10$.}
    \label{fig:isit_exp_main}
\end{figure*}

\section{Area Laws for $k$-Local Hamiltonians}
\label{sec:isit_area}
Local Hamiltonians obey closed-form area laws without spatial lattice assumptions. Each crossing term in~\eqref{eq:isit_cross} acts on at most $\lfloor k/2 \rfloor$ sites on at least one of $L$ or $R$, bounding $\|\bm{V}\|_{\pi,\infty}$ linearly in $\lambda_{\bm{H}}(L)$.

\begin{theorem}[Crossing projective-norm bound] \label{thm:isit_local}
For any $k$-local Hamiltonian $\bm{H}$ with local dimension at most $d$ and any bipartition $L \mid R$ of $[n]$, we have
\begin{equation}
    \|\bm{V}\|_{\pi,\infty} \leq d^{2 \cdot \lfloor k/2\rfloor} \cdot \lambda_{\bm{H}}(L). \label{eq:isit_local}
\end{equation}
\end{theorem}
\begin{proof} See Appendix~\ref{app:area_tight}. \end{proof}

Applying \cref{thm:isit_local} and $\|\bm{V}\|_\infty \leq \lambda_{\bm{H}}(L)$ to \cref{cor:isit_var}, and $\Delta_\lambda(\bm{H}; L \mid R) \leq 2 \cdot \lambda_{\bm{H}}(L)$ to \cref{thm:isit_spectral}, yields topology-independent laws (calling the first the \emph{closed-form basis bound}).

\begin{corollary}[Area laws for $k$-local Hamiltonians] \label{cor:isit_area}
For any $k$-local Hamiltonian $\bm{H}$ with local dimension at most $d$, any bipartition $L \mid R$, and any $\beta \geq 0$, all orders $\alpha$ satisfy
\begin{align*}
    S_\alpha(\Psi_\beta; L\overline{L}) &\leq \beta \cdot \bigl(d^{2 \cdot \lfloor k/2\rfloor} + 1\bigr) \cdot \lambda_{\bm{H}}(L), \quad \alpha \in [1/2,\infty], \\*
    S_\alpha(\Psi_\beta; L\overline{L}) &\leq \frac{\alpha \cdot \beta}{\alpha-1} \cdot \lambda_{\bm{H}}(L), \qquad 1 < \alpha < \infty,
\end{align*}
with $S_\infty(\Psi_\beta; L\overline{L}) \leq \beta \cdot \lambda_{\bm{H}}(L)$ at $\alpha = \infty$.
\end{corollary}
\begin{proof} See Appendix~\ref{app:area_tight}. \end{proof}

If $\|\bm{h}_\ell\|_\infty \leq J$ for all $\ell \in \mathcal{C}(L)$ (real $J > 0$), then $\lambda_{\bm{H}}(L) \leq J \cdot |\mathcal{C}(L)|$ yields an area law in $|\mathcal{C}(L)|$ for $\alpha \in [1/2, \infty]$ independent of $n$ without commutativity. Absorbing identity and one-sided parts of crossing terms into $\bm{H}_L, \bm{H}_R$ yields shifted decoupled terms $\widetilde{\bm{H}}_L, \widetilde{\bm{H}}_R$ with $\widetilde{\bm{H}}_0 \defeq \widetilde{\bm{H}}_L \otimes \bm{I}_R + \bm{I}_L \otimes \widetilde{\bm{H}}_R$ and residual crossing terms $\widehat{\bm{h}}_\ell$, forming $\widetilde{\bm{V}} \defeq \sum_{\ell \in \mathcal{C}(L)} \widehat{\bm{h}}_\ell$ with $\widetilde{\bm{H}}_0 + \widetilde{\bm{V}} = \bm{H}$ and $\lambda_{\mathrm{tr}}(L) \defeq \sum_{\ell \in \mathcal{C}(L)} \|\widehat{\bm{h}}_\ell\|_\infty$. In \cref{ex:isit_chain}, \cref{cor:isit_area} gives $5 \cdot \beta \cdot J$ versus $2 \cdot \beta \cdot J$ from \cref{cor:isit_var}. In Section~\ref{sec:isit_tight}, we prove sharpness of the threshold, linear scaling, and prefactor $1/2$.

\section{Sharpness of the Threshold and Bounds}
\label{sec:isit_tight}
The preceding bounds in \cref{sec:isit_area} raise two natural questions, namely whether their dependence on crossing strength is optimal and whether the restriction to R\'enyi orders at least $1/2$ is necessary. We answer these questions through explicit Hamiltonian constructions. We first spread strength $\eta$ across $N$ weak pairs with $\lambda_{\bm{H}_N}(L) = \eta$ (\cref{fig:isit_bounds}(c)).

\begin{theorem}[Sharpness at $\alpha = 1/2$] \label{thm:isit_tight}
For real $\eta > 0$, integer $N \geq 1$, and $\beta \geq 0$ on $2 \cdot N$ qubits split into $L = \{L_1,\dots,L_N\}$ and $R = \{R_1,\dots,R_N\}$, the Hamiltonian $\bm{H}_N \defeq (\eta/N) \cdot \sum_{j=1}^N \bm{X}_{L_j} \otimes \bm{X}_{R_j}$ (identity elsewhere) has $\lambda_{\bm{H}_N}(L) = \eta$ and purified state $\ket{\Psi_\beta^{(N)}}$ obeying three properties.
\begin{enumerate}
    \setlength{\itemsep}{0pt}
    \item \textbf{Equality at $\alpha = 1/2$:} For all $N \geq 1$ and $\beta \geq 0$, we have $S_{1/2}(\Psi_\beta^{(N)}; L\overline{L}) = C_\beta(\bm{H}_N; L \mid R) = \beta \cdot \eta - N \cdot \log\bigl(\cosh(\beta \cdot \eta/N)\bigr)$.
    \item \textbf{Divergence for $0 < \alpha < 1/2$:} For any fixed $\beta > 0$, we have $S_\alpha(\Psi_\beta^{(N)}; L\overline{L}) \to \infty$ as $N \to \infty$ for every $0 < \alpha < 1/2$, whereas $S_{1/2}(\Psi_\beta^{(N)}; L\overline{L}) \to \beta \cdot \eta$.
    \item \textbf{Linear scaling:} For $\beta \cdot \eta \geq 1$, choosing $N = \lfloor \beta \cdot \eta \rfloor$ gives $S_\alpha(\Psi_\beta^{(N)}; L\overline{L}) \geq c \cdot \beta \cdot \eta$ for all $\alpha \in [1/2,\infty]$, where $c \defeq \log\bigl(1 + \tanh^2(1/2)\bigr) \approx 0.194$.
\end{enumerate}
\end{theorem}
\begin{proof} See Appendix~\ref{app:area_tight}. \end{proof}

In item~2 of \cref{thm:isit_tight}, the largest squared Schmidt coefficient satisfies $p_+(x_N)^N = \bigl(\cosh^2(x_N)/\cosh(2 \cdot x_N)\bigr)^N \to 1$ as $N \to \infty$ at fixed $\beta \cdot \eta > 0$, showing unit-fidelity approximation by a bond-dimension-one state despite divergent $S_\alpha$ for $0 < \alpha < 1/2$.

\begin{corollary}[Sharp strength-controlled threshold] \label{cor:isit_iff}
A R\'enyi order $\alpha \in (0,\infty]$ is strength-controlled (\cref{def:isit_area_law}) if and only if $\alpha \geq 1/2$. Moreover, the linear scaling in $\beta \cdot \lambda_{\bm{H}}(L)$ of \cref{cor:isit_area} cannot be made sublinear.
\end{corollary}
\begin{proof} See Appendix~\ref{app:area_tight}. \end{proof}

Allowing $|\mathcal{C}(L)|$-dependence restores bounds for $0 < \alpha < 1/2$ (with commutator $[\bm{A},\bm{B}] \defeq \bm{A}\bm{B} - \bm{B}\bm{A}$).

\begin{proposition}[Term-count area laws for $0 < \alpha < 1/2$] \label{prop:isit_term_count}
For any $k$-local $\bm{H} = \sum_{\ell=1}^m \bm{h}_\ell$ (local dimension $\leq d$) and $L \mid R$, two regimes admit $n$-independent bounds.
\begin{enumerate}
    \setlength{\itemsep}{0pt}
    \item \textbf{Commuting systems:} If $[\bm{h}_\ell, \bm{h}_{\ell'}] = 0$ for all $\ell, \ell' \in [m]$, then $\mathrm{rank}(\bm{\rho}_{L\overline{L}}) \leq d^{2 \cdot \lfloor k/2 \rfloor \cdot |\mathcal{C}(L)|}$ and $S_\alpha(\Psi_\beta; L\overline{L}) \leq 2 \cdot \lfloor k/2 \rfloor \cdot |\mathcal{C}(L)| \cdot \log(d)$ for all $\alpha \in (0,\infty]$ and $\beta \geq 0$.
    \item \textbf{High-temperature bounded-degree:} For real $J > 0$ and integer $\Delta \geq 1$, if each site lies in at most $\Delta$ supports $\mathcal{X}_\ell$ and $\|\bm{h}_\ell\|_\infty \leq J$ for all $\ell \in [m]$, then for every $\alpha \in (0, 1/2)$ there exists $g_\alpha \colon \mathbb{R}_{\geq 0} \times \mathbb{Z}_{\geq 0} \times \mathbb{Z}_{\geq 2} \times \mathbb{Z}_{\geq 1}^2 \times \mathbb{R}_{>0} \to \mathbb{R}_{\geq 0}$ such that $0 \leq \beta < 1/(8 \cdot k \cdot \Delta \cdot J)$ gives $S_\alpha(\Psi_\beta; L\overline{L}) \leq g_\alpha\bigl(\beta, |\mathcal{C}(L)|, d, k, \Delta, J\bigr)$.
\end{enumerate}
\end{proposition}
\begin{proof} See Appendix~\ref{app:area_tight}. \end{proof}

Next, a rank-one, non-local bipartite Hamiltonian shows that the prefactor $1/2$ in bounds~\eqref{eq:isit_spec_bounds} and~\eqref{eq:isit_wolf_halving} is asymptotically sharp without a fixed locality constraint.

\begin{proposition}[Sharpness at $\alpha = \infty$, general bipartite] \label{prop:isit_spec_sharp}
For integer $N \geq 1$ and real coupling $\eta > 0$ on $\mathcal{H}_L = \mathcal{H}_R = (\mathbb{C}^2)^{\otimes N}$ with maximally entangled state $\ket{\Phi_N} \defeq 2^{-N/2} \cdot \sum_{j=0}^{2^N-1} \ket{j}_L \otimes \ket{j}_R$, the operator $\bm{H}_{\Phi,N} \defeq -\eta \cdot \ket{\Phi_N}\bra{\Phi_N}$ obeys $\Delta_\lambda(\bm{H}_{\Phi,N}; L \mid R) = \eta$. At $\beta \cdot \eta = 4 \cdot N \cdot \log(2)$, we have $S_\infty(\Psi_\beta; L\overline{L}) > (\beta/2) \cdot \Delta_\lambda(\bm{H}_{\Phi,N}; L \mid R) - \log(4)$, and the ratios of $S_\infty(\Psi_\beta; L\overline{L})$ to both $(\beta/2) \cdot \Delta_\lambda(\bm{H}_{\Phi,N}; L \mid R)$ and $(\beta/2) \cdot \Tr\bigl(\bm{H}_{\Phi,N}(\bm{\rho}_L \otimes \bm{\rho}_R - \bm{\rho}_\beta)\bigr)$ approach $1$ as $N \to \infty$.
\end{proposition}
\begin{proof} See Appendix~\ref{app:area_tight}. \end{proof}

The two constructions above reflect different sensitivities of the R\'enyi entropies. The entropy $S_{1/2}$ is sensitive to the accumulation of small Schmidt probabilities, whereas $S_\infty$ depends only on the largest Schmidt probability. Here $\bm{H}_N$ spreads strength $\eta$ over $N$ weak pairs (attaining equality at $\alpha = 1/2$), whereas $\bm{H}_{\Phi,N}$ concentrates $\eta$ into one $2 \cdot N$-qubit projector (closing the $\alpha = \infty$ relative gap to $1/N$). The latter construction establishes sharpness for general bipartite Hamiltonians, and whether the same prefactor is optimal under fixed locality remains open. In Section~\ref{sec:isit_exp}, we test these bounds numerically.

\section{Numerical Experiments}
\label{sec:isit_exp}
Simulations use exact diagonalization ($n \leq 12$) and uncertified matrix-product-operator (MPO) numerical estimates ($n \leq 64$, cross-checked against exact diagonalization for $n \leq 12$, Appendix~\ref{app:exp}), with $|L| = \lfloor n/2 \rfloor$ (two-dimensional (2D) lattices: $2 \cdot \lfloor n/4 \rfloor$). Evaluating \cref{thm:isit_entropic,thm:isit_spectral} on $(\widetilde{\bm{H}}_L, \widetilde{\bm{H}}_R, \widetilde{\bm{V}})$ via boundary-grouped singular value decompositions yields the computable upper bound $\widehat{C}_\beta \geq C_\beta$ (without claiming global optimality), the partition-function-free bound $\widehat{B}_{Z\text{-free}}$ (\cref{cor:isit_var}), the relative-entropy bound $\widehat{D}_\beta \defeq \widehat{B}_{Z\text{-free}} - \widehat{C}_\beta \geq D_\beta$, the spectral bound $\widehat{B}_{\mathrm{spec}}(\infty) \defeq (\beta/2) \cdot (\lambda_{\max}(\widetilde{\bm{V}}) - \lambda_{\min}(\widetilde{\bm{V}}))$, the $\bm{\rho}_\beta$-free hybrid bound $\widehat{B}_{\mathrm{hyb}}(\infty) \defeq \min\{\widehat{C}_\beta, \widehat{D}_\beta, \widehat{B}_{\mathrm{spec}}(\infty)\}$, and the state-dependent affinity bound $\widehat{B}_{\mathrm{aff}}(\infty) \defeq (\beta/2) \cdot \Tr\bigl(\widetilde{\bm{V}}(\bm{\rho}_L \otimes \bm{\rho}_R - \bm{\rho}_\beta)\bigr)$. We compare with the Basis Bound (\cref{cor:isit_area} on $\lambda_{\mathrm{tr}}(L)$), volume ceiling $2 \cdot |L| \cdot \log(2)$ ($8.32$ at $n = 12$), and both Wolf \emph{et al.}~\cite[Eq.~(3)]{WolfVerstraeteHastingsCirac2008} bounds, namely the operator-norm bound (\emph{Wolf Op.}\ of $2 \cdot \beta \cdot \|\widetilde{\bm{V}}\|_\infty$) and the state-dependent bound (\emph{Wolf State}\ of $2 \cdot \widehat{B}_{\mathrm{aff}}(\infty)$). In \cref{tab:isit_exp_main} ($n = 12$, $\beta = 0.8$), model-wise median ratios of $\widehat{C}_\beta$ to exact $S_{1/2}$ span $1.052$ to $1.549$ (single disordered instance up to $2.521$). At $\alpha = \infty$, $\widehat{B}_{\mathrm{aff}}(\infty)$ halves Wolf State identically and $\widehat{B}_{\mathrm{spec}}(\infty)$ halves Wolf Op., while $\bm{\rho}_\beta$-free $\widehat{B}_{\mathrm{hyb}}(\infty)$ yields $6.74$ to $18.98$ times lower means than Wolf Op.\ and is tighter than Wolf State on all $97$ instances at $\beta = 0.8$ ($283/291$ across $\beta \in \{0.8, 1.0, 1.5\}$ and $463/500$ random graphs). Meanwhile, exact $S_1$ exceeds the mutual information $I(L{:}R)$ on all $97$ models at $\beta = 0.8$. \Cref{fig:isit_exp_main} summarizes three key empirical findings.
\begin{itemize}[leftmargin=*]
    \setlength{\itemsep}{0pt}
    \item \textbf{Scaling (\cref{fig:isit_exp_main}(a)):} At fixed crossing terms and $\beta = 1.0$, MPO estimates $\widehat{S}_{1/2}^{\mathrm{MPO}}$ and $\widehat{C}_\beta^{\mathrm{MPO}}$ remain nearly constant up to $n = 64$ (1D) and $n = 24$ (2D ladder).
    \item \textbf{Temperature (\cref{fig:isit_exp_main}(b)):} At $\beta = 0.05$, $\widehat{C}_\beta / S_{1/2}$ equals $1.00$ on the three nearest-neighbor chains and $1.42$ on the dipolar chain, rising to $3.49$ to $6.59$ at $\beta = 5.0$.
    \item \textbf{Random graphs (\cref{fig:isit_exp_main}(c)):} Across $500$ graphs at $n = 10$ ($0$ violations, $\widehat{C}_\beta - S_{1/2} \geq 0.0075$), median ratios to exact $S_{1/2}$ are $1.82$ ($\widehat{C}_\beta$, $54/500$ above ceiling) and $2.22$ ($\widehat{B}_{Z\text{-free}}$, $76/500$) versus $11.06$ (Basis Bound, $336/500$).
\end{itemize}
Further ablations, Wolf comparisons, MPO convergence sweeps, model definitions, and timings appear in \cref{tab:isit_exp_models,tab:isit_exp_ablation,tab:isit_exp_supp,tab:isit_wolf_comparison,tab:isit_mpo_convergence} and \cref{fig:isit_exp_ensemble,fig:isit_exp_sweeps} (Appendix~\ref{app:exp}).
In Section~\ref{sec:isit_conc}, we conclude with open problems.

\section{Conclusion and Open Problems}
\label{sec:isit_conc}
Our results distinguish between two boundary quantities, namely the total strength and the number of crossing interactions. For fixed locality and local dimension, the former alone suffices to control R\'enyi entanglement if and only if $\alpha \geq 1/2$. Below this threshold, the accumulation of weak crossing interactions can generate unbounded entanglement at fixed total strength. Bounding the number of crossing interactions restores area laws below one-half in commuting and high-temperature bounded-degree systems. Three open problems remain.
\begin{itemize}[leftmargin=*]
    \setlength{\itemsep}{0pt}
    \item \textbf{Orders $\alpha \in (1/2, 1]$ and fixed-$k$ $\alpha = \infty$:} Tightening strength-controlled bounds with $\alpha$ on $(1/2, 1]$ and determining the sharp $\alpha = \infty$ prefactor for fixed $k$ remain open.
    \item \textbf{Orders $\alpha \in (0, 1/2)$:} Establishing crossing-term-count bounds for general $k$-local Hamiltonians at arbitrary $\beta > 0$ remains open.
    \item \textbf{Optimizing decompositions:} Designing efficient multi-site optimization over $\mathcal{D}(\bm{H}; L \mid R)$ remains open.
\end{itemize}

\clearpage
\section*{Acknowledgment}
The first author (C.~H.~M.~Shiu) formulated the problem, built the theoretical framework, and carried out the mathematical derivations and proofs under the supervision of the second author (Y.~Huang). Both authors designed the numerical experiments and wrote the manuscript. Under IEEE and ISIT 2027 policies, the authors disclose auxiliary use of Google Gemini under their direction. In Sections~\ref{sec:isit_proj}--\ref{sec:isit_tight} and Appendices~\ref{app:prelim}--\ref{app:area_tight}, it cross-checked intermediate algebra and helped streamline proof exposition. In Section~\ref{sec:isit_exp} and Appendix~\ref{app:exp}, it assisted with formatting author-specified Python benchmark and plotting scripts. Across Sections~\ref{sec:isit_intro}--\ref{sec:isit_conc} and Appendices~\ref{app:prelim}--\ref{app:exp}, it aided English polishing and \LaTeX{} typesetting through author-led revisions. The authors independently verified every proof and numerical result and take full responsibility for the correctness, originality, and validity of this work.

\IEEEtriggeratref{18}
\bibliographystyle{IEEEtran}
\bibliography{references}

\clearpage
\appendices

\section{Additional Preliminaries and Proofs for Section~\ref{sec:isit_prelim}}
\label{app:prelim}
This appendix collects standard operator, entropy, and decomposition facts, proves the basic projective cross-norm properties, and establishes the exact half-order entropy formula (with asymptotic $O(\cdot)$ and $o(\cdot)$ notation following Knuth~\cite[Sec.~1.2.11.1]{Knuth1997}).
\begin{enumerate}[label=(\alph*), leftmargin=*, itemsep=0pt, topsep=1pt]
    \item \emph{Operators and traces~\cite{NielsenChuang2010,Watrous2018}:} Given a Hilbert space $\mathcal{H}$ and $\bm{M}, \bm{N} \in \mathcal{L}(\mathcal{H})$, the Hilbert--Schmidt inner product is $\langle \bm{M}, \bm{N} \rangle_{\mathrm{HS}} \defeq \Tr(\bm{M}^\mathsf{H} \bm{N})$. On a bipartite space $\mathcal{H}_A \otimes \mathcal{H}_B$, the partial trace $\Tr_B \colon \mathcal{L}(\mathcal{H}_A \otimes \mathcal{H}_B) \to \mathcal{L}(\mathcal{H}_A)$ (also written $\Tr_{\mathcal{H}_B}$) maps $\bm{A} \otimes \bm{B}$ to $\Tr(\bm{B}) \cdot \bm{A}$ for all $\bm{A} \in \mathcal{L}(\mathcal{H}_A)$ and $\bm{B} \in \mathcal{L}(\mathcal{H}_B)$, extended linearly.
    \item \emph{Norms and Hermitian order~\cite{Bhatia1997,Watrous2018}:} For any operator $\bm{M} \in \mathcal{L}(\mathcal{H})$ and $1 \leq p < \infty$, the Schatten $p$-norm is $\|\bm{M}\|_p \defeq \Bigl(\Tr\bigl((\bm{M}^\mathsf{H} \bm{M})^{p/2}\bigr)\Bigr)^{\!\! 1/p}$, with operator norm $\|\bm{M}\|_\infty$ and nuclear norm $\|\bm{M}\|_1$ (sum of singular values). For Hermitian operators $\bm{M}, \bm{N} \in \mathcal{L}_{\mathrm{Herm}}(\mathcal{H})$, the symbols $\lambda_{\min}(\bm{M})$ and $\lambda_{\max}(\bm{M})$ denote the smallest and largest eigenvalues of $\bm{M}$, and $\bm{M} \preceq \bm{N}$ means $\bm{N} - \bm{M}$ is positive semidefinite.
    \item \emph{Vectorization~\cite{Watrous2018}:} Given a product orthonormal basis $\{\ket{i_L}_L \otimes \ket{i_R}_R\}$ of $\mathcal{H} = \mathcal{H}_L \otimes \mathcal{H}_R$ and its copy on $\overline{\mathcal{H}} = \overline{\mathcal{H}_L} \otimes \overline{\mathcal{H}_R}$, the map $\mathrm{vec} \colon \mathcal{L}(\mathcal{H}) \to \mathcal{H} \otimes \overline{\mathcal{H}}$ sends $\bm{M} \in \mathcal{L}(\mathcal{H})$ to $\mathrm{vec}(\bm{M}) \defeq \sum_{i,j} \braket{i|\bm{M}|j}\ket{i}\otimes\ket{j}$. This map satisfies $\langle \mathrm{vec}(\bm{M}), \mathrm{vec}(\bm{N}) \rangle = \langle \bm{M}, \bm{N} \rangle_{\mathrm{HS}}$ and sends $\bm{A} \otimes \bm{B}$ across $L\overline{L} \mid R\overline{R}$ to $\mathrm{vec}(\bm{A}) \otimes \mathrm{vec}(\bm{B})$. Changing local bases acts by product unitaries on $\overline{\mathcal{H}}$ and leaves $S_\alpha(\Psi_\beta; L\overline{L})$ invariant.
    \item \emph{Classical R\'enyi and quantum relative entropies~\cite{Renyi1961,NielsenChuang2010}:} For a probability distribution $p = \{p_j\}_j$ and $\alpha \in (0,\infty) \setminus \{1\}$, the R\'enyi entropy is $S_\alpha(p) \defeq 1/(1-\alpha) \cdot \log\bigl(\sum_j p_j^\alpha\bigr)$, with limits $S_1(p) \defeq -\sum_j p_j \cdot \log(p_j)$ and $S_\infty(p) \defeq -\log(\max_j p_j)$, so $S_\alpha(\bm{\rho}) = S_\alpha\bigl(\lambda(\bm{\rho})\bigr)$ holds for any $\bm{\rho} \in \mathcal{S}(\mathcal{H})$ with spectrum $\lambda(\bm{\rho})$. For $\bm{\tau}, \bm{\omega} \in \mathcal{S}(\mathcal{H})$ with $\bm{\omega}$ positive definite, the quantum relative entropy~\cite[Thm.~11.7]{NielsenChuang2010} is $D(\bm{\tau} \| \bm{\omega}) \defeq \Tr\bigl(\bm{\tau}\log(\bm{\tau}) - \bm{\tau}\log(\bm{\omega})\bigr) \geq 0$.
    \item \emph{Operator-Schmidt decomposition~\cite{Zanardi2001,Watrous2018}:} Any nonzero operator $\bm{M} \in \mathcal{L}(\mathcal{H}_L \otimes \mathcal{H}_R)$ admits a decomposition $\bm{M} = \sum_{j=1}^r s_j \cdot \bm{A}_j \otimes \bm{B}_j$ for an integer $r \geq 1$, with operator-Schmidt coefficients $s_j > 0$ and Hilbert--Schmidt orthonormal sets $\{\bm{A}_j\}_{j=1}^r \subset \mathcal{L}(\mathcal{H}_L)$ and $\{\bm{B}_j\}_{j=1}^r \subset \mathcal{L}(\mathcal{H}_R)$.
\end{enumerate}

\begin{lemma}[Basic properties of projective cross norms] \label{lem:isit_norms}
Any operators $\bm{M}, \bm{N} \in \mathcal{L}(\mathcal{H}_L \otimes \mathcal{H}_R)$, any Hermitian $\bm{H} \in \mathcal{L}_{\mathrm{Herm}}(\mathcal{H}_L \otimes \mathcal{H}_R)$, and any inverse temperature $\beta \geq 0$ satisfy three properties.
\begin{enumerate}[label=(\roman*), leftmargin=*, itemsep=1pt]
    \item $\|\bm{M}\|_{\pi,2} = \sum_j s_j$ for the operator-Schmidt coefficients $\{s_j\}_j$ of $\bm{M}$, where the sum equals $0$ when $\bm{M} = 0$.
    \item $\|\bm{M}\|_\infty \leq \|\bm{M}\|_{\pi,\infty}$, and $\|\bm{M}+\bm{N}\|_{\pi,p} \leq \|\bm{M}\|_{\pi,p} + \|\bm{N}\|_{\pi,p}$ for $p \in \{2,\infty\}$.
    \item For the operator-Schmidt coefficients $\{s_j\}_j$ of $\bm{A}_\beta = e^{-\beta \cdot \bm{H}/2}$ across $\mathcal{H}_L \otimes \mathcal{H}_R$, the weights $p_j \defeq s_j^2/Z_\beta(\bm{H})$ form a probability distribution satisfying $S_\alpha(\Psi_\beta; L\overline{L}) = S_\alpha(p)$ for all $\alpha \in (0,\infty]$.
\end{enumerate}
\end{lemma}

\begin{proof}
For~(i), expanding $\bm{M} = \sum_{a,b} C_{a,b} \cdot \bm{E}_a \otimes \bm{F}_b$ in orthonormal operator bases $\{\bm{E}_a\}_a \subset \mathcal{L}(\mathcal{H}_L)$ and $\{\bm{F}_b\}_b \subset \mathcal{L}(\mathcal{H}_R)$ identifies $\{s_j\}_j$ with the singular values of the coefficient matrix $\bm{C} = (C_{a,b})$, giving $\|\bm{M}\|_{\pi,2} \leq \sum_j s_j$. Conversely, expanding each factor in $\bm{M} = \sum_u \bm{A}_u \otimes \bm{B}_u$ with coordinate vectors $\bm{a}_u, \bm{b}_u$ (satisfying $\|\bm{a}_u\|_2 = \|\bm{A}_u\|_2$ and $\|\bm{b}_u\|_2 = \|\bm{B}_u\|_2$) yields $\bm{C} = \sum_u \bm{a}_u \bm{b}_u^\top$. By the triangle inequality for the nuclear norm $\|\bm{C}\|_1$, we obtain
\begin{equation*}
    \sum_j s_j = \|\bm{C}\|_1 \leq \sum_u \|\bm{a}_u\|_2 \cdot \|\bm{b}_u\|_2 = \sum_u \|\bm{A}_u\|_2 \cdot \|\bm{B}_u\|_2.
\end{equation*}
Taking the infimum over all decompositions proves $\|\bm{M}\|_{\pi,2} = \sum_j s_j$.

For~(ii), any decomposition $\bm{M} = \sum_u \bm{A}_u \otimes \bm{B}_u$ gives $\|\bm{M}\|_\infty \leq \sum_u \|\bm{A}_u \otimes \bm{B}_u\|_\infty = \sum_u \|\bm{A}_u\|_\infty \cdot \|\bm{B}_u\|_\infty$, yielding $\|\bm{M}\|_\infty \leq \|\bm{M}\|_{\pi,\infty}$. Concatenating decompositions of $\bm{M}$ and $\bm{N}$ yields subadditivity of $\|\cdot\|_{\pi,p}$ for $p \in \{2,\infty\}$.

For~(iii), substituting the operator-Schmidt decomposition $\bm{A}_\beta = \sum_j s_j \cdot \bm{A}_j \otimes \bm{B}_j$ into $\|\bm{A}_\beta\|_2^2 = Z_\beta(\bm{H})$ gives $\sum_j s_j^2 = Z_\beta(\bm{H})$ by Hilbert--Schmidt orthonormality, and hence the weights $p_j \defeq s_j^2/Z_\beta(\bm{H})$ sum to $1$. Vectorizing $\bm{A}_\beta/\sqrt{Z_\beta(\bm{H})}$ across $(\mathcal{H}_L \otimes \overline{\mathcal{H}_L}) \otimes (\mathcal{H}_R \otimes \overline{\mathcal{H}_R})$ gives
\begin{equation*}
    \ket{\Psi_\beta} = \sum_j \sqrt{p_j} \cdot \mathrm{vec}(\bm{A}_j) \otimes \mathrm{vec}(\bm{B}_j).
\end{equation*}
Because $\mathrm{vec}$ preserves the Hilbert--Schmidt inner product, this expression is a Schmidt decomposition of $\ket{\Psi_\beta}$, yielding $S_\alpha(\Psi_\beta; L\overline{L}) = S_\alpha(p)$ for all $\alpha \in (0,\infty]$.
\end{proof}

\begin{proof}[Proof of \cref{lem:isit_schmidt_entropy}]
Evaluating \cref{lem:isit_norms}(iii) at $\alpha = 1/2$ and applying \cref{lem:isit_norms}(i) gives
\begin{equation*}
    S_{1/2}(\Psi_\beta; L\overline{L}) = 2 \cdot \log\Biggl(\sum_j \sqrt{p_j}\Biggr) = 2 \cdot \log\biggl(\frac{\|\bm{A}_\beta\|_{\pi,2}}{\sqrt{Z_\beta(\bm{H})}}\biggr). \qedhere
\end{equation*}
\end{proof}

In Appendix~\ref{app:proj}, we apply \cref{lem:isit_schmidt_entropy} to prove the area-law upper bounds for all $\alpha \in [1/2, \infty]$.

\section{Proofs for Section~\ref{sec:isit_proj}}
\label{app:proj}
This appendix proves the projective-norm upper bounds for all R\'enyi orders at least one-half using a Dyson-series estimate. We combine two standard operator inequalities. The first is the generalized Schatten--H\"older inequality~\cite[Prop.~3.14]{zag19},~\cite[Thm.~2.8]{Simon2005},
\begin{equation*}
    \Bigl\|\prod_{i=1}^q \bm{A}_i\Bigr\|_r \leq \prod_{i=1}^q \|\bm{A}_i\|_{p_i}, \qquad \frac{1}{r} = \sum_{i=1}^q \frac{1}{p_i},
\end{equation*}
valid for any integer $q \geq 1$, operators $\bm{A}_1,\dots,\bm{A}_q \in \mathcal{L}(\mathcal{H})$, and $p_i, r \in [1,\infty]$ (with $1/\infty \defeq 0$). The second is the Duhamel identity~\cite[Prop.~3.1]{gol11},~\cite{eng00} for $\bm{A}, \bm{B} \in \mathcal{L}(\mathcal{H})$ and $t \geq 0$, namely
\begin{equation}
    e^{-t \cdot (\bm{A}+\bm{B})} = e^{-t \cdot \bm{A}} - \int_0^t e^{-s \cdot \bm{A}} \bm{B} e^{-(t-s) \cdot (\bm{A}+\bm{B})}\, \mathrm{d}s. \label{eq:isit_duhamel}
\end{equation}

\begin{lemma}[Projective-norm exponential bound] \label{thm:isit_proj_op}
For a bipartite Hamiltonian $\bm{H} = \bm{H}_0 + \bm{V}$ as in decomposition~\eqref{eq:isit_bipart} and any $t \geq 0$, we have
\begin{equation}
    \|e^{-t \cdot \bm{H}}\|_{\pi,2} \leq \|e^{-t \cdot \bm{H}_L}\|_2 \cdot \|e^{-t \cdot \bm{H}_R}\|_2 \cdot e^{t \cdot \|\bm{V}\|_{\pi,\infty}}. \label{eq:isit_proj_op}
\end{equation}
Equality holds at $t = 0$.
\end{lemma}

This argument is closely related to the perturbative approach in~\cite{she16} for establishing a thermal area law for logarithmic negativity.

\begin{proof}
At $t = 0$, bound~\eqref{eq:isit_proj_op} holds with equality $\|\bm{I}_L\|_2 \cdot \|\bm{I}_R\|_2$. For $t > 0$ and each integer $q \geq 1$, the simplex $\Delta_q(t) \defeq \{(s_0,\dots,s_{q-1}) \in \mathbb{R}_{\geq 0}^q \mid \sum_{i=0}^{q-1} s_i \leq t\}$ has Lebesgue volume $t^q/q!$, with $s_q \defeq t - \sum_{i=0}^{q-1} s_i$ and $\mathrm{d}\mathbf{s} \defeq \mathrm{d}s_0 \cdots \mathrm{d}s_{q-1}$. Iterating Duhamel identity~\eqref{eq:isit_duhamel} $K \geq 1$ times with $\bm{A} = \bm{H}_0$ and $\bm{B} = \bm{V}$ leaves a remainder $\bm{R}_K$ obeying $\|\bm{R}_K\|_\infty \leq e^{t \cdot (\|\bm{H}_0\|_\infty + \|\bm{V}\|_\infty)} \cdot (t \cdot \|\bm{V}\|_\infty)^K/K!$. Because $\|\bm{R}_K\|_\infty \to 0$ as $K \to \infty$, this expansion yields the norm-convergent Dyson series
\begin{align*}
    e^{-t \cdot \bm{H}} &= e^{-t \cdot \bm{H}_0} \\*
    &\quad + \sum_{q=1}^\infty (-1)^q \cdot \int_{\Delta_q(t)} e^{-s_0 \cdot \bm{H}_0} \bm{V} \cdots \bm{V} e^{-s_q \cdot \bm{H}_0}\, \mathrm{d}\mathbf{s},
\end{align*}
with alternating factors $e^{-s_i \cdot \bm{H}_0}$ for $0 \leq i \leq q$.

For any tensor decomposition $\bm{V} = \sum_{u=1}^r \bm{X}_u \otimes \bm{Y}_u$, we write $\Gamma \defeq \sum_{u=1}^r \|\bm{X}_u\|_\infty \cdot \|\bm{Y}_u\|_\infty$. At $q = 0$, we have $\|e^{-t \cdot \bm{H}_0}\|_{\pi,2} \leq \|e^{-t \cdot \bm{H}_L}\|_2 \cdot \|e^{-t \cdot \bm{H}_R}\|_2$. For each $q \geq 1$, expanding the $q$ copies of $\bm{V}$ gives indices $\mathbf{u} = (u_1,\dots,u_q) \in [r]^q$ and product terms $\bm{P}_{\mathbf{u}}(\mathbf{s}) \otimes \bm{Q}_{\mathbf{u}}(\mathbf{s})$, where
\begin{equation*}
    \bm{P}_{\mathbf{u}}(\mathbf{s}) \defeq e^{-s_0 \cdot \bm{H}_L} \bm{X}_{u_1} e^{-s_1 \cdot \bm{H}_L} \cdots \bm{X}_{u_q} e^{-s_q \cdot \bm{H}_L}
\end{equation*}
and $\bm{Q}_{\mathbf{u}}(\mathbf{s})$ is defined analogously on $\mathcal{H}_R$. Applying the generalized Schatten--H\"older inequality with exponent $2$, norm $\infty$ on each $\bm{X}_{u_j}$, and $p_i = 2 \cdot t/s_i$ for $s_i > 0$ (factors with $s_i = 0$ equal $\bm{I}_L$) gives $\sum_{i:s_i>0} p_i^{-1} = 1/2$ and
\begin{align*}
    \|\bm{P}_{\mathbf{u}}(\mathbf{s})\|_2 &\leq \prod_{i:s_i>0} \bigl\|e^{-s_i \cdot \bm{H}_L}\bigr\|_{2 \cdot t/s_i} \cdot \prod_{j=1}^q \|\bm{X}_{u_j}\|_\infty \\
    &= \prod_{i:s_i>0} \bigl(\Tr(e^{-2 \cdot t \cdot \bm{H}_L})\bigr)^{s_i/(2 \cdot t)} \cdot \prod_{j=1}^q \|\bm{X}_{u_j}\|_\infty \\
    &= \|e^{-t \cdot \bm{H}_L}\|_2 \cdot \prod_{j=1}^q \|\bm{X}_{u_j}\|_\infty.
\end{align*}
Combining this bound with the analogous estimate for $\|\bm{Q}_{\mathbf{u}}(\mathbf{s})\|_2$ and summing over all $\mathbf{u} \in [r]^q$ yields
\begin{align*}
    \MoveEqLeft[1] \bigl\|e^{-s_0 \cdot \bm{H}_0} \bm{V} e^{-s_1 \cdot \bm{H}_0} \cdots e^{-s_q \cdot \bm{H}_0}\bigr\|_{\pi,2} \\
    &\leq \sum_{\mathbf{u} \in [r]^q} \|\bm{P}_{\mathbf{u}}(\mathbf{s})\|_2 \cdot \|\bm{Q}_{\mathbf{u}}(\mathbf{s})\|_2 \\
    &\leq \|e^{-t \cdot \bm{H}_L}\|_2 \cdot \|e^{-t \cdot \bm{H}_R}\|_2 \cdot \Gamma^q.
\end{align*}

By finite-dimensional norm equivalence, the Dyson series also converges in $\|\cdot\|_{\pi,2}$, and the triangle inequality applies to both each integral over $\Delta_q(t)$ and the series over $q$. Using the simplex volume $t^q/q!$ gives
\begin{align*}
    \|e^{-t \cdot \bm{H}}\|_{\pi,2} &\leq \|e^{-t \cdot \bm{H}_L}\|_2 \cdot \|e^{-t \cdot \bm{H}_R}\|_2 \cdot \sum_{q=0}^\infty \frac{(t \cdot \Gamma)^q}{q!} \\
    &= \|e^{-t \cdot \bm{H}_L}\|_2 \cdot \|e^{-t \cdot \bm{H}_R}\|_2 \cdot e^{t \cdot \Gamma}.
\end{align*}
Taking the infimum over all decompositions of $\bm{V}$ replaces $\Gamma$ by $\|\bm{V}\|_{\pi,\infty}$, proving bound~\eqref{eq:isit_proj_op}.
\end{proof}

\begin{proof}[Proof of \cref{thm:isit_entropic}]
Setting $t = \beta/2$ in \cref{thm:isit_proj_op} and using $Z_\beta(\bm{H}_0) = \|e^{-\beta \cdot \bm{H}_L/2}\|_2^2 \cdot \|e^{-\beta \cdot \bm{H}_R/2}\|_2^2$ gives
\begin{equation*}
    \|\bm{A}_\beta\|_{\pi,2} \leq \sqrt{Z_\beta(\bm{H}_0)} \cdot e^{\beta \cdot \|\bm{V}\|_{\pi,\infty}/2}.
\end{equation*}
Substituting this estimate into \cref{lem:isit_schmidt_entropy} proves bound~\eqref{eq:isit_entropic} at $\alpha = 1/2$, and R\'enyi monotonicity extends the bound to all $\alpha \in [1/2,\infty]$.
\end{proof}

\begin{proof}[Proof of \cref{cor:isit_var}]
Applying \cref{thm:isit_entropic} to any $(\bm{K}_L, \bm{K}_R, \bm{W}) \in \mathcal{D}(\bm{H}; L \mid R)$ and taking the infimum over $\mathcal{D}(\bm{H}; L \mid R)$ yields $S_\alpha(\Psi_\beta; L\overline{L}) \leq C_\beta(\bm{H}; L \mid R)$. For any $(\bm{K}_L, \bm{K}_R, \bm{W}) \in \mathcal{D}(\bm{H}; L \mid R)$ with $\bm{\rho}_0 = e^{-\beta \cdot \bm{K}_0}/Z_{\beta}(\bm{K}_0)$, non-negativity of quantum relative entropy gives
\begin{equation*}
    0 \leq D(\bm{\rho}_0 \| \bm{\rho}_\beta) = \beta \cdot \Tr(\bm{\rho}_0 \bm{W}) - \log\biggl(\frac{Z_\beta(\bm{K}_0)}{Z_\beta(\bm{H})}\biggr),
\end{equation*}
because $\bm{H} - \bm{K}_0 = \bm{W}$. Rearranging yields $\log\bigl(Z_\beta(\bm{K}_0)/Z_\beta(\bm{H})\bigr) \leq \beta \cdot \Tr(\bm{\rho}_0 \bm{W}) \leq \beta \cdot \|\bm{W}\|_\infty$ (alternatively, $\bm{K}_0 \succeq \bm{H} - \|\bm{W}\|_\infty \cdot \bm{I}$ implies $Z_\beta(\bm{K}_0) \leq e^{\beta \cdot \|\bm{W}\|_\infty} \cdot Z_\beta(\bm{H})$ by Weyl's monotonicity theorem~\cite[Cor.~III.2.3]{Bhatia1997}). Substituting this estimate into the objective of definition~\eqref{eq:isit_sep_cost} yields the chain of inequalities, and setting $(\bm{K}_L, \bm{K}_R, \bm{W}) = (\bm{H}_L, \bm{H}_R, \bm{V})$ gives the fixed-decomposition bound.
\end{proof}

\begin{remark}[Necessity of the projective cross norm] \label{rem:isit_pi_vs_op}
Replacing the projective cross norm $\|\cdot\|_{\pi,\infty}$ in \cref{thm:isit_entropic} by the smaller operator norm $\|\cdot\|_\infty$ makes the bound false. For the two-qubit swap Hamiltonian $\bm{H} = -\eta \cdot \bm{S}_2$ with $\bm{K}_0 = 0$, $\bm{W} = \bm{H}$, and $\beta \cdot \eta = 3$, we have $\|\bm{W}\|_\infty = \eta$, $Z_\beta(\bm{K}_0) = 4$, and $Z_\beta(\bm{H}) = 3 \cdot e^3 + e^{-3} \approx 60.306$, yielding $\beta \cdot \|\bm{W}\|_\infty + \log\bigl(Z_\beta(\bm{K}_0)/Z_\beta(\bm{H})\bigr) \approx 0.287$, whereas exact computation gives $S_{1/2}(\Psi_\beta; L\overline{L}) \approx 1.064$.\isitenddef
\end{remark}

In Appendix~\ref{app:spec}, we prove the spectral-width bound and two-qubit comparison for orders $\alpha > 1$.

\section{Proofs for Section~\ref{sec:isit_spec}}
\label{app:spec}
This appendix proves the affinity and spectral-width bounds for orders strictly above one and compares the projective-norm and spectral-width bounds. We first establish the quantum affinity inequality~\cite{Petz1986,Audenaert2014} relating state overlap to quantum relative entropy.

\begin{lemma}[Quantum affinity bound~\cite{Petz1986,Audenaert2014}] \label{lem:isit_affinity}
For positive-definite density operators $\bm{\tau}$ and $\bm{\omega}$ on $\mathcal{H}$, we have
\begin{equation*}
    -2 \cdot \log\bigl(\Tr(\sqrt{\bm{\tau}}\sqrt{\bm{\omega}})\bigr) \leq \min\{D(\bm{\tau}\|\bm{\omega}), D(\bm{\omega}\|\bm{\tau})\}.
\end{equation*}
\end{lemma}

\begin{proof}
Following Petz~\cite{Petz1986}, we spectral-decompose $\bm{\tau} = \sum_i \lambda_i \cdot \ket{u_i}\bra{u_i}$ and $\bm{\omega} = \sum_j \nu_j \cdot \ket{v_j}\bra{v_j}$ with $\lambda_i, \nu_j > 0$. We define $Q \colon [0,1] \to \mathbb{R}_{>0}$ for $t \in [0,1]$ by
\begin{equation*}
    Q(t) \defeq \Tr(\bm{\tau}^t \bm{\omega}^{1-t}) = \sum_{i,j} |\braket{u_i|v_j}|^2 \cdot \nu_j \cdot (\lambda_i/\nu_j)^t > 0.
\end{equation*}
By Cauchy--Schwarz (or H\"older's inequality) on this positive sum of exponentials, the function $f \colon [0,1] \to \mathbb{R}$ given by $f(t) \defeq \log\bigl(Q(t)\bigr)$ is convex on $[0,1]$. Moreover, $Q(1) = \Tr(\bm{\tau}) = 1$ gives $f(1) = 0$ and $f'(1) = Q'(1)/Q(1) = \Tr\Bigl(\bm{\tau}\bigl(\log(\bm{\tau}) - \log(\bm{\omega})\bigr)\Bigr) = D(\bm{\tau} \| \bm{\omega})$. Convexity between $t = 1/2$ and $t = 1$ gives
\begin{equation*}
    -2 \cdot \log\bigl(\Tr(\sqrt{\bm{\tau}}\sqrt{\bm{\omega}})\bigr) = \frac{f(1) - f(1/2)}{1 - 1/2} \leq f'(1) = D(\bm{\tau}\|\bm{\omega}).
\end{equation*}
Exchanging the roles of $\bm{\tau}$ and $\bm{\omega}$ completes the proof.
\end{proof}

\begin{proof}[Proof of \cref{thm:isit_spectral}]
For any $(\bm{K}_L, \bm{K}_R, \bm{W}) \in \mathcal{D}(\bm{H}; L \mid R)$, the decoupled Gibbs state is $\bm{\rho}_0 = e^{-\beta \cdot \bm{K}_0}/Z_{\beta}(\bm{K}_0)$, and $\ket{\Psi_{\beta,0}} \defeq \mathrm{vec}(e^{-\beta \cdot \bm{K}_0/2})/\sqrt{Z_\beta(\bm{K}_0)}$ is a unit product state across $L\overline{L} \mid R\overline{R}$. Because $\|\bm{\rho}_{L\overline{L}}\|_\infty$ equals the largest squared Schmidt coefficient of $\ket{\Psi_\beta}$ across $L\overline{L} \mid R\overline{R}$, variational maximization over product states, inner-product preservation of $\mathrm{vec}$, and $\Tr(\sqrt{\bm{\rho}_0}\sqrt{\bm{\rho}_\beta}) > 0$ give $\sqrt{\|\bm{\rho}_{L\overline{L}}\|_\infty} \geq |\braket{\Psi_{\beta,0} | \Psi_\beta}| = \Tr(\sqrt{\bm{\rho}_0}\sqrt{\bm{\rho}_\beta})$. Applying \cref{lem:isit_affinity} yields both
\begin{align*}
    S_\infty(\Psi_\beta; L\overline{L}) &\leq -2 \cdot \log(|\braket{\Psi_{\beta,0} | \Psi_\beta}|) \leq D(\bm{\rho}_0 \| \bm{\rho}_\beta), \\
    S_\infty(\Psi_\beta; L\overline{L}) &\leq \frac{1}{2} \cdot \bigl(D(\bm{\rho}_0 \| \bm{\rho}_\beta) + D(\bm{\rho}_\beta \| \bm{\rho}_0)\bigr) \\
    &= \frac{\beta}{2} \cdot \bigl(\Tr(\bm{\rho}_0 \bm{W}) - \Tr(\bm{\rho}_\beta \bm{W})\bigr) \\
    &\leq \frac{\beta}{2} \cdot \bigl(\lambda_{\max}(\bm{W}) - \lambda_{\min}(\bm{W})\bigr),
\end{align*}
where the second inequality uses $\min\{a,b\} \leq (a+b)/2$ and the log-partition terms $\pm\log\bigl(Z_\beta(\bm{H})/Z_\beta(\bm{K}_0)\bigr)$ cancel because $\bm{H} - \bm{K}_0 = \bm{W}$. Taking the infimum over $\mathcal{D}(\bm{H}; L \mid R)$ in both lines proves the $S_\infty$ bound in~\eqref{eq:isit_spec_bounds}. Writing $p_1 \geq p_2 \geq \dots$ for the eigenvalues of $\bm{\rho}_{L\overline{L}}$ (with $p_1 = \|\bm{\rho}_{L\overline{L}}\|_\infty$), $\sum_j p_j^\alpha \geq p_1^\alpha$ yields $S_\alpha(\bm{\rho}_{L\overline{L}}) \leq \alpha/(\alpha-1) \cdot S_\infty(\bm{\rho}_{L\overline{L}})$ for all $1 < \alpha < \infty$, establishing the second line of~\eqref{eq:isit_spec_bounds}.

In order to prove chain~\eqref{eq:isit_wolf_halving}, the case $\beta = 0$ is immediate because $\bm{\rho}_\beta$ is maximally mixed with $S_\infty(\Psi_0; L\overline{L}) = 0$. For $\beta > 0$, because $\bm{\rho}_\beta$ is positive definite, its reduced states $\bm{\rho}_L$ and $\bm{\rho}_R$ are positive definite with modular operators $\bm{K}_L^\star \defeq -(1/\beta) \cdot \log(\bm{\rho}_L)$ and $\bm{K}_R^\star \defeq -(1/\beta) \cdot \log(\bm{\rho}_R)$, forming $\bm{K}_0^\star \defeq \bm{K}_L^\star \otimes \bm{I}_R + \bm{I}_L \otimes \bm{K}_R^\star$ and $\bm{W}^\star \defeq \bm{H} - \bm{K}_0^\star$. Then $e^{-\beta \cdot \bm{K}_0^\star} = \bm{\rho}_L \otimes \bm{\rho}_R$ has unit trace $Z_\beta(\bm{K}_0^\star) = 1$, and $(\bm{K}_L^\star, \bm{K}_R^\star, \bm{W}^\star) \in \mathcal{D}(\bm{H}; L \mid R)$. Applying the symmetric relative-entropy line above to this triple gives
\begin{align*}
    S_\infty(\Psi_\beta; L\overline{L}) &\leq \frac{1}{2} \cdot \bigl(D(\bm{\rho}_L \otimes \bm{\rho}_R \| \bm{\rho}_\beta) + D(\bm{\rho}_\beta \| \bm{\rho}_L \otimes \bm{\rho}_R)\bigr) \\
    &= \frac{\beta}{2} \cdot \Tr\bigl(\bm{W}^\star(\bm{\rho}_L \otimes \bm{\rho}_R - \bm{\rho}_\beta)\bigr).
\end{align*}
For any $(\bm{K}_L, \bm{K}_R, \bm{W}) \in \mathcal{D}(\bm{H}; L \mid R)$, the difference $\bm{W}^\star - \bm{W} = (\bm{K}_L - \bm{K}_L^\star) \otimes \bm{I}_R + \bm{I}_L \otimes (\bm{K}_R - \bm{K}_R^\star)$ is decoupled across $L \mid R$. Because $\bm{\rho}_L \otimes \bm{\rho}_R$ and $\bm{\rho}_\beta$ share identical marginals on $L$ and $R$, we have $\Tr\bigl((\bm{W}^\star - \bm{W})(\bm{\rho}_L \otimes \bm{\rho}_R - \bm{\rho}_\beta)\bigr) = 0$, proving the first inequality in~\eqref{eq:isit_wolf_halving}. Evaluating the expectations against the extreme eigenvalues of $\bm{W}$ yields $\Tr\bigl(\bm{W}(\bm{\rho}_L \otimes \bm{\rho}_R - \bm{\rho}_\beta)\bigr) \leq \lambda_{\max}(\bm{W}) - \lambda_{\min}(\bm{W}) \leq 2 \cdot \|\bm{W}\|_\infty$, completing chain~\eqref{eq:isit_wolf_halving}.
\end{proof}

\begin{proof}[Proof of \cref{prop:isit_nondom}]
For item~1 ($\bm{H} = \eta \cdot \bm{X}_L \otimes \bm{X}_R$), choosing $\bm{K}_0 = 0$ and $\bm{W} = \bm{H}$ gives $\|\bm{W}\|_{\pi,\infty} = \eta$ and $Z_\beta(\bm{H}) = 4 \cdot \cosh(\beta \cdot \eta)$, yielding
\begin{align*}
    C_\beta(\bm{H}; L\mid R) &\leq \beta \cdot \eta - \log\bigl(\cosh(\beta \cdot \eta)\bigr) \\
    &= S_{1/2}(\Psi_\beta; L\overline{L}) < \min\{\beta \cdot \eta, \log(2)\},
\end{align*}
where equality follows from the $N = 1$ case of \cref{thm:isit_tight} (Appendix~\ref{app:area_tight}), and the strict bound follows from $\cosh(x) > \max\{1, e^x/2\}$ for all $x > 0$. Meanwhile, the two states $\bm{\tau}_\pm \defeq (1/4) \cdot (\bm{I} \pm \bm{X}_L \otimes \bm{X}_R)$ share identical marginals $(1/2) \cdot \bm{I}_2$. Hence $\Tr\bigl((\bm{\tau}_+-\bm{\tau}_-)\bm{K}_0\bigr) = 0$ holds for every $\bm{K}_0$, giving the dual lower bound
\begin{equation*}
    \Delta_\lambda(\bm{H}; L \mid R) \geq \Tr\bigl((\bm{\tau}_+-\bm{\tau}_-)\bm{H}\bigr) = 2 \cdot \eta,
\end{equation*}
which is attained at $\bm{K}_0 = 0$. Therefore, for all $1 < \alpha < \infty$,
\begin{align*}
    C_\beta(\bm{H}; L\mid R) &< \beta \cdot \eta = \frac{\beta}{2} \cdot \Delta_\lambda(\bm{H}; L \mid R) \\*
    &< \frac{\alpha \cdot \beta}{2 \cdot (\alpha-1)} \cdot \Delta_\lambda(\bm{H}; L \mid R).
\end{align*}

For item~2 ($\bm{H} = -\eta \cdot \bm{S}_2$), we define the linear functional $g \colon \mathcal{L}(\mathbb{C}^2 \otimes \mathbb{C}^2) \to \mathbb{C}$ by $g(\bm{M}) \defeq (1/2) \cdot \Tr(\bm{S}_2 \bm{M})$. Because $|g(\bm{P}\otimes \bm{Q})| = (1/2) \cdot |\Tr(\bm{P}\bm{Q})| \leq \|\bm{P}\|_\infty \cdot \|\bm{Q}\|_\infty$ for all $\bm{P}, \bm{Q} \in \mathcal{L}(\mathbb{C}^2)$, we have $|g(\bm{M})| \leq \|\bm{M}\|_{\pi,\infty}$ and $g(\bm{S}_2) = 2 = \|\bm{S}_2\|_{\pi,\infty}$. For any $(\bm{K}_L, \bm{K}_R, \bm{W}) \in \mathcal{D}(\bm{H}; L \mid R)$, substituting $\bm{W} = \bm{H} - \bm{K}_0$ with $g(\bm{H}) = -2 \cdot \eta$ and $g(\bm{K}_0) = (1/4) \cdot \Tr(\bm{K}_0)$ yields
\begin{equation*}
    \|\bm{W}\|_{\pi,\infty} \geq |g(\bm{W})| \geq -g(\bm{W}) = 2 \cdot \eta + \frac{1}{4} \cdot \Tr(\bm{K}_0).
\end{equation*}
Jensen's inequality also gives $\log\bigl(Z_\beta(\bm{K}_0)\bigr) \geq \log(4) - (\beta/4) \cdot \Tr(\bm{K}_0)$. Combining both estimates with $Z_\beta(\bm{H}) = 4 \cdot \cosh(\beta \cdot \eta) + 2 \cdot \sinh(\beta \cdot \eta)$ and minimizing over $\bm{K}_0$ (attained at $\bm{K}_0 = 0$) gives
\begin{align*}
    C_\beta(\bm{H}; L\mid R) &= 2 \cdot \beta \cdot \eta \\
    &\quad - \log\Bigl(\cosh(\beta \cdot \eta) + \frac{1}{2} \cdot \sinh(\beta \cdot \eta)\Bigr) \\*
    &> \beta \cdot \eta,
\end{align*}
because $\cosh(x) + (1/2) \cdot \sinh(x) < e^x$ for $x > 0$. Finally, the states $\bm{\sigma}_+ \defeq (1/6) \cdot (\bm{I}+\bm{S}_2)$ and $\bm{\sigma}_- \defeq (1/2) \cdot (\bm{I}-\bm{S}_2)$ share marginals $(1/2) \cdot \bm{I}_2$, giving $\Tr\bigl((\bm{\sigma}_- - \bm{\sigma}_+)\bm{K}_0\bigr) = 0$ and $\Delta_\lambda(\bm{H}; L \mid R) = \Tr\bigl((\bm{\sigma}_--\bm{\sigma}_+)\bm{H}\bigr) = 2 \cdot \eta$. Hence $(\beta/2) \cdot \Delta_\lambda(\bm{H}; L \mid R) = \beta \cdot \eta < C_\beta(\bm{H}; L\mid R)$ at $\alpha = \infty$. Setting $x \defeq \beta \cdot \eta > 0$ and $\alpha_0(x) \defeq C_\beta(\bm{H}; L\mid R)/\bigl(C_\beta(\bm{H}; L\mid R) - x\bigr)$, rearranging shows that $(\alpha \cdot x)/\bigl(2 \cdot (\alpha - 1)\bigr) \cdot 2 < C_\beta(\bm{H}; L\mid R)$ holds if and only if $\alpha > \alpha_0(x)$. Writing $y \defeq e^{-x/2} \in (0,1)$, the identity $3 + y^4 - 4 \cdot y = (y - 1)^2 \cdot (y^2 + 2 \cdot y + 3) > 0$ gives $\bigl(3 + e^{-2 \cdot x}\bigr)/4 > e^{-x/2}$ and therefore $C_\beta(\bm{H}; L\mid R) - x = -\log\bigl((3 + e^{-2 \cdot x})/4\bigr) < x/2$. Consequently, $\alpha_0(x) = 1 + x/\bigl(C_\beta(\bm{H}; L\mid R) - x\bigr) > 3$ for all $x > 0$. Moreover, expanding $e^{-2 \cdot x} = 1 - 2 \cdot x + O(x^2)$ gives $-\log\bigl((3 + e^{-2 \cdot x})/4\bigr) = x/2 + O(x^2)$, and hence $\lim_{x \to 0^+} \alpha_0(x) = 3$.

For item~3 (block-swap family on $\mathcal{H}_L = \mathcal{H}_R = (\mathbb{C}^2)^{\otimes q}$ of dimension $d \defeq 2^q$, $q \geq 1$), the operator $\bm{F}_d \defeq \bm{S}_2^{\otimes q}$ satisfies $\bm{F}_d^2 = \bm{I}$ and admits the Pauli-string expansion $\bm{F}_d = (1/d) \cdot \sum_{\bm{P} \in \{\bm{I},\bm{X},\bm{Y},\bm{Z}\}^{\otimes q}} \bm{P} \otimes \bm{P}$, giving $\|\bm{F}_d\|_{\pi,\infty} \leq d$. We define $g_d \colon \mathcal{L}(\mathbb{C}^d \otimes \mathbb{C}^d) \to \mathbb{C}$ by $g_d(\bm{M}) \defeq (1/d) \cdot \Tr(\bm{F}_d \bm{M})$. Because $|g_d(\bm{A} \otimes \bm{B})| = (1/d) \cdot |\Tr(\bm{A}\bm{B})| \leq (1/d) \cdot \|\bm{A}\|_1 \cdot \|\bm{B}\|_\infty \leq \|\bm{A}\|_\infty \cdot \|\bm{B}\|_\infty$, linearity gives $|g_d(\bm{M})| \leq \|\bm{M}\|_{\pi,\infty}$ and $g_d(\bm{F}_d) = d = \|\bm{F}_d\|_{\pi,\infty}$. Every decoupled operator $\bm{K}_0 = \bm{K}_L \otimes \bm{I}_R + \bm{I}_L \otimes \bm{K}_R$ satisfies $g_d(\bm{K}_0) = (1/d^2) \cdot \Tr(\bm{K}_0)$, so any $(\bm{K}_L, \bm{K}_R, \bm{W}) \in \mathcal{D}(\bm{H}_d; L \mid R)$ obeys
\begin{equation*}
    \|\bm{W}\|_{\pi,\infty} \geq -g_d(\bm{H}_d - \bm{K}_0) = d \cdot \eta + \frac{1}{d^2} \cdot \Tr(\bm{K}_0).
\end{equation*}
Combining this lower bound with Jensen's inequality $\log\bigl(Z_\beta(\bm{K}_0)\bigr) \geq \log(d^2) - (\beta/d^2) \cdot \Tr(\bm{K}_0)$ and the partition function $Z_\beta(\bm{H}_d) = d^2 \cdot \bigl(\cosh(x) + \sinh(x)/d\bigr)$ (using symmetric and antisymmetric dimensions $d \cdot (d \pm 1)/2$) yields $C_\beta(\bm{H}_d; L \mid R) = d \cdot x - \log\bigl(\cosh(x) + \sinh(x)/d\bigr)$, attained at $\bm{K}_0 = 0$. The states $\bm{\sigma}_+ \defeq (\bm{I} + \bm{F}_d)/\bigl(d \cdot (d + 1)\bigr)$ and $\bm{\sigma}_- \defeq (\bm{I} - \bm{F}_d)/\bigl(d \cdot (d - 1)\bigr)$ share marginals $(1/d) \cdot \bm{I}_d$, forcing $\Delta_\lambda(\bm{H}_d; L \mid R) = \Tr\bigl((\bm{\sigma}_- - \bm{\sigma}_+)\bm{H}_d\bigr) = 2 \cdot \eta$ (attained at $\bm{K}_0 = 0$). Because $\cosh(x) + \sinh(x)/d < e^x$ for $x > 0$ and $d \geq 2$, we have $C_\beta(\bm{H}_d; L \mid R) > (d - 1) \cdot x$. Choosing $d = 2^q > 1 + \alpha/(\alpha - 1)$ for any given $\alpha \in (1,\infty)$ gives $\alpha \cdot \beta/\bigl(2 \cdot (\alpha - 1)\bigr) \cdot \Delta_\lambda(\bm{H}_d; L \mid R) = \alpha/(\alpha - 1) \cdot x < (d - 1) \cdot x < C_\beta(\bm{H}_d; L \mid R)$. Conversely, on the same space $\mathbb{C}^d \otimes \mathbb{C}^d$, the first-qubit Ising Hamiltonian $\bm{H}_{\mathrm{I},q} \defeq \eta \cdot \bm{X}_{L,1} \otimes \bm{X}_{R,1}$ (acting as identity on the remaining $q - 1$ qubit pairs) decouples across those pairs, giving $C_\beta(\bm{H}_{\mathrm{I},q}; L \mid R) < \beta \cdot \eta = (\beta/2) \cdot \Delta_\lambda(\bm{H}_{\mathrm{I},q}; L \mid R) < \alpha \cdot \beta/\bigl(2 \cdot (\alpha - 1)\bigr) \cdot \Delta_\lambda(\bm{H}_{\mathrm{I},q}; L \mid R)$ for all $\alpha \in (1,\infty)$ by the same argument as item~1.
For item~4 (two-qubit $XZ$ coupling $\bm{H}_{\mathrm{XZ}} \defeq -\eta \cdot (\bm{X}_L \otimes \bm{X}_R + \bm{Z}_L \otimes \bm{Z}_R)$ on $\mathbb{C}^2 \otimes \mathbb{C}^2$ with $x \defeq \beta \cdot \eta > 0$), the two summands $\bm{X}_L \otimes \bm{X}_R$ and $\bm{Z}_L \otimes \bm{Z}_R$ commute, each squares to $\bm{I}$, and their product equals $-\bm{Y}_L \otimes \bm{Y}_R$. Setting $u \defeq t \cdot \eta$ for any $t \geq 0$ yields
\begin{align*}
    \MoveEqLeft[1] e^{-t \cdot \bm{H}_{\mathrm{XZ}}} = \cosh^2(u) \cdot \bm{I}_L \otimes \bm{I}_R \\
    &\quad + \cosh(u) \cdot \sinh(u) \cdot (\bm{X}_L \otimes \bm{X}_R + \bm{Z}_L \otimes \bm{Z}_R) \\
    &\quad + \sinh^2(u) \cdot (-\bm{Y}_L) \otimes \bm{Y}_R.
\end{align*}
Taking the trace at $t = \beta$ gives $Z_\beta(\bm{H}_{\mathrm{XZ}}) = 4 \cdot \cosh^2(x)$ (matching Bell eigenvalues $-2 \cdot \eta, 0, 0, 2 \cdot \eta$). Evaluating the expansion at $t = \beta/2$ (where $u = x/2 \geq 0$), the four pairs $\{\bm{I}/\sqrt{2}, \bm{X}/\sqrt{2}, \bm{Z}/\sqrt{2}, \pm\bm{Y}/\sqrt{2}\}$ are Hilbert--Schmidt orthonormal, yielding the exact operator-Schmidt coefficients $2 \cdot \cosh^2(x/2)$, $2 \cdot \cosh(x/2) \cdot \sinh(x/2)$, $2 \cdot \cosh(x/2) \cdot \sinh(x/2)$, and $2 \cdot \sinh^2(x/2)$. Their sum is $\|\bm{A}_\beta\|_{\pi,2} = 2 \cdot \bigl(\cosh(x/2) + \sinh(x/2)\bigr)^2 = 2 \cdot e^x$. By \cref{lem:isit_schmidt_entropy}, $S_{1/2}(\Psi_\beta; L\overline{L}) = 2 \cdot x - 2 \cdot \log\bigl(\cosh(x)\bigr)$. Choosing $\bm{K}_0 = 0$ and $\bm{W} = \bm{H}_{\mathrm{XZ}}$ in definition~\eqref{eq:isit_sep_cost} gives $\|\bm{W}\|_{\pi,\infty} \leq 2 \cdot \eta$ and the matching upper bound $2 \cdot x - 2 \cdot \log\bigl(\cosh(x)\bigr)$, forcing equality $C_\beta(\bm{H}_{\mathrm{XZ}}; L \mid R) = S_{1/2}(\Psi_\beta; L\overline{L}) = 2 \cdot x - 2 \cdot \log\bigl(\cosh(x)\bigr)$ via \cref{cor:isit_var}.

For the crossing spectral width, setting $\bm{K}_0 = 0$ gives $\Delta_\lambda(\bm{H}_{\mathrm{XZ}}; L \mid R) \leq 2 \cdot \|\bm{H}_{\mathrm{XZ}}\|_\infty \leq 4 \cdot \eta$. Conversely, the two Bell projectors $\bm{\tau}_+ \defeq (1/4) \cdot (\bm{I} - \bm{X}_L \otimes \bm{X}_R - \bm{Z}_L \otimes \bm{Z}_R - \bm{Y}_L \otimes \bm{Y}_R)$ and $\bm{\tau}_- \defeq (1/4) \cdot (\bm{I} + \bm{X}_L \otimes \bm{X}_R + \bm{Z}_L \otimes \bm{Z}_R - \bm{Y}_L \otimes \bm{Y}_R)$ share identical marginals $(1/2) \cdot \bm{I}_2$. Thus $\Tr\bigl((\bm{\tau}_+ - \bm{\tau}_-)\bm{K}_0\bigr) = 0$ holds for every decoupled $\bm{K}_0$, yielding $\Delta_\lambda(\bm{H}_{\mathrm{XZ}}; L \mid R) \geq \Tr\bigl((\bm{\tau}_+ - \bm{\tau}_-)\bm{H}_{\mathrm{XZ}}\bigr) = 4 \cdot \eta$ and therefore $\Delta_\lambda(\bm{H}_{\mathrm{XZ}}; L \mid R) = 4 \cdot \eta$.

For $D_\beta(\bm{H}_{\mathrm{XZ}}; L \mid R)$, choosing $\bm{K}_0 = 0$ yields the maximally mixed state $\bm{\rho}_0 = (1/4) \cdot \bm{I}$ with $\Tr(\bm{\rho}_0 \bm{H}_{\mathrm{XZ}}) = 0$, giving the upper bound $D_\beta(\bm{H}_{\mathrm{XZ}}; L \mid R) \leq -\log\bigl(4/Z_\beta(\bm{H}_{\mathrm{XZ}})\bigr) = 2 \cdot \log\bigl(\cosh(x)\bigr)$. Conversely, every $(\bm{K}_L, \bm{K}_R, \bm{W}) \in \mathcal{D}(\bm{H}_{\mathrm{XZ}}; L \mid R)$ produces a product Gibbs state $\bm{\rho}_0 = \bm{\rho}_{0,L} \otimes \bm{\rho}_{0,R}$ with $S_1(\bm{\rho}_0) \leq \log(4)$ (from $D(\bm{\rho}_0 \| \bm{I}/4) \geq 0$). Writing $x_L \defeq \Tr(\bm{\rho}_{0,L} \bm{X})$, $z_L \defeq \Tr(\bm{\rho}_{0,L} \bm{Z})$, $x_R \defeq \Tr(\bm{\rho}_{0,R} \bm{X})$, and $z_R \defeq \Tr(\bm{\rho}_{0,R} \bm{Z})$, positive semidefiniteness of a unit-trace qubit state forces $x_L^2 + z_L^2 \leq 1$ and $x_R^2 + z_R^2 \leq 1$. Cauchy--Schwarz yields $x_L \cdot x_R + z_L \cdot z_R \leq 1$ and hence $\Tr(\bm{\rho}_0 \bm{H}_{\mathrm{XZ}}) = -\eta \cdot (x_L \cdot x_R + z_L \cdot z_R) \geq -\eta$. Substituting into $D(\bm{\rho}_0 \| \bm{\rho}_\beta) = -S_1(\bm{\rho}_0) + \beta \cdot \Tr(\bm{\rho}_0 \bm{H}_{\mathrm{XZ}}) + \log\bigl(Z_\beta(\bm{H}_{\mathrm{XZ}})\bigr)$ gives $D_\beta(\bm{H}_{\mathrm{XZ}}; L \mid R) \geq 2 \cdot \log\bigl(\cosh(x)\bigr) - x$.

Finally, differentiating $t^2/2 - \log\bigl(\cosh(t)\bigr)$ twice yields $\log\bigl(\cosh(x)\bigr) < x^2/2$ for all $x > 0$. Setting $s_\alpha \defeq \alpha/(\alpha - 1)$ for $1 < \alpha < \infty$ and $s_\infty \defeq 1$, whenever $0 < x \leq 2/(s_\alpha + 1)$ (equivalently $x \leq 2 \cdot (\alpha - 1)/(2 \cdot \alpha - 1)$, or $x \leq 1$ at $\alpha = \infty$), we have $s_\alpha \cdot x^2 \leq 2 \cdot x - x^2$ and therefore
\begin{align*}
    B_\alpha &\leq s_\alpha \cdot D_\beta(\bm{H}_{\mathrm{XZ}}; L \mid R) \leq 2 \cdot s_\alpha \cdot \log\bigl(\cosh(x)\bigr) \\
    &< s_\alpha \cdot x^2 \leq 2 \cdot x - x^2 < 2 \cdot x - 2 \cdot \log\bigl(\cosh(x)\bigr) \\
    &= C_\beta(\bm{H}_{\mathrm{XZ}}; L \mid R).
\end{align*}
In the opposite regime $x \geq 3$, the inequality $\cosh(x) > e^x/2$ implies $\log\bigl(\cosh(x)\bigr) > x - \log(2)$, and therefore $C_\beta(\bm{H}_{\mathrm{XZ}}; L \mid R) < 2 \cdot \log(2) < 3/2$ (because $\log(2) < 3/4$, as $2^4 = 16 < \sum_{j=0}^4 3^j/j! = 131/8 \leq e^3$). Simultaneously, $D_\beta(\bm{H}_{\mathrm{XZ}}; L \mid R) \geq 2 \cdot \log\bigl(\cosh(x)\bigr) - x > x - 2 \cdot \log(2) > 3/2 > 2 \cdot \log(2)$ and $(\beta/2) \cdot \Delta_\lambda(\bm{H}_{\mathrm{XZ}}; L \mid R) = 2 \cdot x \geq 6 > 2 \cdot \log(2)$. Because $s_\alpha \geq 1$ for all $\alpha \in (1,\infty]$, it follows that $C_\beta(\bm{H}_{\mathrm{XZ}}; L \mid R) < B_\infty \leq B_\alpha$ simultaneously for all $\alpha \in (1,\infty]$.
\end{proof}

\section{Proofs for Sections~\ref{sec:isit_area} and~\ref{sec:isit_tight}}
\label{app:area_tight}
In this appendix, we prove the closed-form $k$-local area laws, the sharp one-half threshold, the crossing-term-count bounds below one-half, and the sharpness of the high-order asymptotic prefactor.

\begin{proof}[Proof of \cref{thm:isit_local}]
For each crossing index $\ell \in \mathcal{C}(L)$, because $|\mathcal{X}_\ell| \leq k$, at least one of $\mathcal{X}_\ell \cap L$ or $\mathcal{X}_\ell \cap R$ contains at most $\lfloor k/2\rfloor$ sites. By symmetry, we take $|\mathcal{X}_\ell \cap L| \leq \lfloor k/2\rfloor$ with local Hilbert-space dimension $d_\ell \leq d^{\lfloor k/2\rfloor}$. Writing $\check{\bm{h}}_\ell \defeq \tilde{\bm{h}}_\ell \otimes \bm{I}_{R \setminus \mathcal{X}_\ell} \in \mathcal{L}\bigl(\bigotimes_{v \in \mathcal{X}_\ell \cap L} \mathcal{H}_v \otimes \mathcal{H}_R\bigr)$, expanding in an orthonormal basis $\{\ket{i}\}_{i=1}^{d_\ell}$ of $\bigotimes_{v \in \mathcal{X}_\ell \cap L} \mathcal{H}_v$, and setting $\bm{E}_{i,j} \defeq \ket{i}\bra{j} \otimes \bm{I}_{L \setminus \mathcal{X}_\ell} \in \mathcal{L}(\mathcal{H}_L)$ give
\begin{equation*}
    \bm{h}_\ell = \sum_{i,j=1}^{d_\ell} \bm{E}_{i,j} \otimes \bm{B}_{i,j}, \qquad \|\bm{B}_{i,j}\|_\infty \leq \|\check{\bm{h}}_\ell\|_\infty = \|\bm{h}_\ell\|_\infty,
\end{equation*}
where each $\bm{B}_{i,j} \defeq (\bra{i} \otimes \bm{I}_R)\check{\bm{h}}_\ell(\ket{j} \otimes \bm{I}_R) \in \mathcal{L}(\mathcal{H}_R)$. Because $\|\bm{E}_{i,j}\|_\infty = 1$, each local term satisfies
\begin{align*}
    \|\bm{h}_\ell\|_{\pi,\infty} &\leq \sum_{i,j=1}^{d_\ell} \|\bm{E}_{i,j}\|_\infty \cdot \|\bm{B}_{i,j}\|_\infty \\
    &\leq d_\ell^2 \cdot \|\bm{h}_\ell\|_\infty \leq d^{2 \cdot \lfloor k/2\rfloor} \cdot \|\bm{h}_\ell\|_\infty.
\end{align*}
Summing over $\ell \in \mathcal{C}(L)$ via subadditivity (\cref{lem:isit_norms}(ii)) yields bound~\eqref{eq:isit_local}.
\end{proof}

\begin{proof}[Proof of \cref{cor:isit_area}]
Combining \cref{cor:isit_var,thm:isit_local} with $\|\bm{V}\|_\infty \leq \lambda_{\bm{H}}(L)$ yields the first bound, and combining \cref{thm:isit_spectral} with $\Delta_\lambda(\bm{H}; L \mid R) \leq \lambda_{\max}(\bm{V}) - \lambda_{\min}(\bm{V}) \leq 2 \cdot \lambda_{\bm{H}}(L)$ yields the second and third bounds.
\end{proof}

\begin{proof}[Proof of \cref{thm:isit_tight}]
We partition $2 \cdot N$ qubits into $L = \{L_1,\dots,L_N\}$ and $R = \{R_1,\dots,R_N\}$, and analyze the Hamiltonian
\begin{equation*}
    \bm{H}_N \defeq \frac{\eta}{N} \cdot \sum_{j=1}^N \bm{X}_{L_j} \otimes \bm{X}_{R_j}.
\end{equation*}
Because the pairs $(L_j, R_j)$ are disjoint, we have $\lambda_{\bm{H}_N}(L) = \|\bm{H}_N\|_{\pi,\infty} = \|\bm{H}_N\|_\infty = \eta$. For any $\beta \geq 0$, we write $x_N \defeq (\beta \cdot \eta)/(2 \cdot N)$. By commutativity, the operator $\bm{A}_\beta^{(N)} \defeq e^{-\beta \cdot \bm{H}_N/2}$ factorizes as $\bigotimes_{j=1}^N e^{-x_N \cdot \bm{X}_{L_j}\otimes \bm{X}_{R_j}}$. Expanding each two-qubit factor in the Hilbert--Schmidt orthonormal pair $\{\bm{I}/\sqrt{2}, \bm{X}/\sqrt{2}\}$ gives
\begin{equation*}
    e^{-x_N \cdot \bm{X}\otimes \bm{X}} = 2 \cdot \cosh(x_N) \cdot \frac{\bm{I}}{\sqrt{2}} \otimes \frac{\bm{I}}{\sqrt{2}} - 2 \cdot \sinh(x_N) \cdot \frac{\bm{X}}{\sqrt{2}} \otimes \frac{\bm{X}}{\sqrt{2}}.
\end{equation*}
Reading off the single-pair operator-Schmidt coefficients $2 \cdot \cosh(x_N)$ and $2 \cdot \sinh(x_N)$ gives $Z_\beta(\bm{H}_N) = \bigl(4 \cdot \cosh(2 \cdot x_N)\bigr)^N$ and, by \cref{lem:isit_norms}(iii), product Schmidt probabilities $p_{\mathbf{s}}^{(N)} = \prod_{j=1}^N p_{s_j}(x_N)$ for $\mathbf{s} \in \{+,-\}^N$ with $p_+(x) \defeq \cosh^2(x)/\cosh(2 \cdot x)$ and $p_-(x) \defeq \sinh^2(x)/\cosh(2 \cdot x)$. Additivity yields, for all $\alpha \in (0,\infty) \setminus \{1\}$,
\begin{equation}
    S_\alpha(\Psi_\beta^{(N)}; L\overline{L}) = \frac{N}{1-\alpha} \cdot \log\bigl(p_+^\alpha(x_N) + p_-^\alpha(x_N)\bigr). \label{eq:isit_SN}
\end{equation}

For item~1 ($\alpha = 1/2$), formula~\eqref{eq:isit_SN} gives $S_{1/2}(\Psi_\beta^{(N)}; L\overline{L}) = \beta \cdot \eta - N \cdot \log\bigl(\cosh(\beta \cdot \eta/N)\bigr)$. Evaluating the decomposition $\bm{K}_0 = 0$ and $\bm{W} = \bm{H}_N$ gives $Z_\beta(\bm{K}_0) = 4^N$ and
\begin{align*}
    C_\beta(\bm{H}_N; L \mid R) &\leq \beta \cdot \|\bm{H}_N\|_{\pi,\infty} + \log\biggl(\frac{Z_\beta(\bm{K}_0)}{Z_\beta(\bm{H}_N)}\biggr) \\
    &= \beta \cdot \eta - N \cdot \log\bigl(\cosh(\beta \cdot \eta/N)\bigr) \\
    &= S_{1/2}(\Psi_\beta^{(N)}; L\overline{L}).
\end{align*}
Combined with \cref{cor:isit_var}, this upper bound forces equality $S_{1/2}(\Psi_\beta^{(N)}; L\overline{L}) = C_\beta(\bm{H}_N; L \mid R)$.

For item~2 ($0 < \alpha < 1/2$), for any $\beta > 0$, as $N \to \infty$ we have $x_N \to 0$, $p_+(x_N) = 1 - x_N^2 + O(x_N^4)$, and $p_-(x_N) = x_N^2 + O(x_N^4)$. Because $2 \cdot \alpha < 1$, we obtain $p_+^\alpha(x_N) = 1 + O(x_N^2)$ and $p_-^\alpha(x_N) = x_N^{2 \cdot \alpha} \cdot \bigl(1 + o(1)\bigr)$ with $x_N^2 = o(x_N^{2 \cdot \alpha})$. Substituting into formula~\eqref{eq:isit_SN} gives
\begin{align*}
    S_\alpha(\Psi_\beta^{(N)}; L\overline{L}) &= \frac{1}{1-\alpha} \cdot \biggl(\frac{\beta \cdot \eta}{2}\biggr)^{\!\! 2 \cdot \alpha} \!\!\!\! \cdot N^{1-2 \cdot \alpha} \cdot \bigl(1+o(1)\bigr) \\
    &\to \infty, \\*
    S_{1/2}(\Psi_\beta^{(N)}; L\overline{L}) &= \beta \cdot \eta - \frac{(\beta \cdot \eta)^2}{2 \cdot N} + O(N^{-3}) \to \beta \cdot \eta,
\end{align*}
as illustrated in \cref{fig:isit_bounds}(c).

For item~3 ($\alpha \geq 1/2$), we have $p_+(x) = \bigl(1+\tanh^2(x)\bigr)^{-1} > p_-(x)$ for $x > 0$, giving $S_\infty(\Psi_\beta^{(N)}; L\overline{L}) = N \cdot \psi(x_N)$ with $\psi(x) \defeq \log\bigl(1+\tanh^2(x)\bigr) = \log\bigl(\cosh(2 \cdot x)\bigr) - 2 \cdot \log\bigl(\cosh(x)\bigr)$. Defining $g \colon (0,\infty) \to \mathbb{R}$ by $g(x) \defeq \psi(x)/(2 \cdot x)$, we obtain $S_\infty(\Psi_\beta^{(N)}; L\overline{L}) = \beta \cdot \eta \cdot g(x_N)$. When $\beta \cdot \eta \geq 1$, choosing $N = \lfloor \beta \cdot \eta \rfloor \geq 1$ guarantees $(1/2) \cdot \beta \cdot \eta < N \leq \beta \cdot \eta$ and hence $x_N \in [1/2, 1)$. Differentiating gives $2 \cdot x^2 \cdot g'(x) = u(x) \defeq x \cdot \psi'(x) - \psi(x)$ and $u'(x) = x \cdot \psi''(x)$, where
\begin{equation*}
    \psi''(x) = \frac{4 \cdot \bigl(\cosh(2 \cdot x) + 1 - \cosh^2(2 \cdot x)\bigr)}{\cosh^2(2 \cdot x) \cdot \bigl(\cosh(2 \cdot x) + 1\bigr)}.
\end{equation*}
Because $\psi''(x)$ vanishes only once on $(0,\infty)$ (at $\cosh(2 \cdot x) = (1+\sqrt{5})/2$, changing sign from positive to negative), and $\lim_{x \to 0^+} u(x) = 0$, the function $u$ increases and then decreases, precluding any local minimum of $g$ inside $(1/2, 1)$. Hence $\min_{x \in [1/2,1]} g(x) = \min\{g(1/2), g(1)\} = g(1/2) = \log\bigl(1+\tanh^2(1/2)\bigr) \approx 0.194$, and R\'enyi monotonicity yields
\begin{equation*}
    S_\alpha(\Psi_\beta^{(N)}; L\overline{L}) \geq S_\infty(\Psi_\beta^{(N)}; L\overline{L}) \geq c \cdot \beta \cdot \eta
\end{equation*}
for all $\alpha \in [1/2,\infty]$, with $c \defeq \log\bigl(1+\tanh^2(1/2)\bigr) \approx 0.194$.
\end{proof}

\begin{proof}[Proof of \cref{cor:isit_iff}]
Sufficiency for $\alpha \geq 1/2$ follows directly from \cref{cor:isit_area}, which depends only on $(\beta, \lambda_{\bm{H}}(L), d, k)$. Conversely, for any $0 < \alpha < 1/2$, any fixed $\beta > 0$, and any $\eta > 0$, the $2$-local qubit family $\bm{H}_N$ of \cref{thm:isit_tight} maintains $\lambda_{\bm{H}_N}(L) = \eta$ while $S_\alpha(\Psi_\beta^{(N)}; L\overline{L}) \to \infty$ as $N \to \infty$, precluding any function $f_\alpha\bigl(\beta, \lambda_{\bm{H}}(L), d, k\bigr)$. Finally, item~3 of \cref{thm:isit_tight} rules out sublinear scaling in $\beta \cdot \lambda_{\bm{H}}(L)$ for every $\alpha \in [1/2, \infty]$.
\end{proof}

\begin{proof}[Proof of \cref{prop:isit_term_count}]
We write $B \defeq |\mathcal{C}(L)|$. For item~1 (commuting terms), writing $\bm{H}_0 \defeq \sum_{\ell \in [m] \setminus \mathcal{C}(L)} \bm{h}_\ell = \bm{H}_L \otimes \bm{I}_R + \bm{I}_L \otimes \bm{H}_R$ and decomposing $\bm{H} = \bm{H}_0 + \sum_{\ell \in \mathcal{C}(L)} \bm{h}_\ell$ yields the exact factorization
\begin{equation*}
    \bm{A}_\beta = \bigl(e^{-\beta \cdot \bm{H}_L/2} \otimes e^{-\beta \cdot \bm{H}_R/2}\bigr) \prod_{\ell \in \mathcal{C}(L)} e^{-\beta \cdot \bm{h}_\ell/2}.
\end{equation*}
Each operator $e^{-\beta \cdot \bm{h}_\ell/2}$ acts only on $\mathcal{X}_\ell$, so the matrix-unit expansion in the proof of \cref{thm:isit_local} writes it as a sum of at most $d^{2 \cdot \lfloor k/2 \rfloor}$ tensor products across $\mathcal{H}_L \otimes \mathcal{H}_R$. Because operator-Schmidt rank is submultiplicative under operator products and $e^{-\beta \cdot \bm{H}_L/2} \otimes e^{-\beta \cdot \bm{H}_R/2}$ has operator-Schmidt rank $1$, the operator $\bm{A}_\beta$ has operator-Schmidt rank at most $d^{2 \cdot \lfloor k/2 \rfloor \cdot B}$. By \cref{lem:isit_norms}(iii), $\mathrm{rank}(\bm{\rho}_{L\overline{L}}) \leq d^{2 \cdot \lfloor k/2 \rfloor \cdot B}$, and the uniform-distribution maximum of $S_\alpha$ gives $S_\alpha(\Psi_\beta; L\overline{L}) \leq 2 \cdot \lfloor k/2 \rfloor \cdot B \cdot \log(d)$ for all $\alpha \in (0,\infty]$ and $\beta \geq 0$.

For item~2 (high-temperature bounded-degree systems), when $\beta = 0$, $k = 1$, or $B = 0$, the state $\ket{\Psi_\beta}$ is a product state across $L\overline{L} \mid R\overline{R}$ with $S_\alpha(\Psi_\beta; L\overline{L}) = 0$. Therefore we take $k \geq 2$, $B \geq 1$, and $0 < \beta < 1/(8 \cdot k \cdot \Delta \cdot J)$, writing $t \defeq \beta/2$, $\bm{H}_0 \defeq \bm{H}_L \otimes \bm{I}_R + \bm{I}_L \otimes \bm{H}_R$, $\mathrm{ad}_{\bm{A}}(\bm{B}) \defeq \bm{A}\bm{B} - \bm{B}\bm{A}$, and $\bm{W}_r \defeq (1/r!) \cdot \mathrm{ad}_{\bm{H}_0}^r(\bm{V})$ for every integer $r \geq 0$. Setting $C_0 \defeq 2 \cdot (k-1) \cdot \Delta \cdot J$, the temperature condition implies $2 \cdot t \cdot C_0 = 2 \cdot (k-1) \cdot \Delta \cdot J \cdot \beta < 1/4$.

First, we bound both the operator norm and the operator-Schmidt rank of $\bm{W}_r$. For each $\ell \in \mathcal{C}(L)$, the support obeys $|\mathcal{X}_\ell| \leq k \leq 2 \cdot (k-1)$ because $k \geq 2$. Expanding $\mathrm{ad}_{\bm{H}_0}^r(\bm{h}_\ell)$ by linearity, at step $i \in \{0,\dots,r-1\}$ an operator acting on at most $(i+2) \cdot (k-1)$ sites fails to commute with at most $(i+2) \cdot (k-1) \cdot \Delta$ local terms in $\bm{H}_0 = \sum_{\ell \in [m] \setminus \mathcal{C}(L)} \bm{h}_\ell$. Each commutator enlarges the support by at most $k - 1$ sites and multiplies the operator norm by at most $2 \cdot J$. Dividing $\prod_{i=0}^{r-1} \bigl((i+2) \cdot (k-1) \cdot \Delta \cdot 2 \cdot J\bigr) = (r+1)! \cdot C_0^r$ by $r!$ and summing over $\ell \in \mathcal{C}(L)$ gives $\|\bm{W}_r\|_\infty \leq B \cdot J \cdot (r+1) \cdot C_0^r$. Moreover, expanding each $\bm{h}_\ell$ into at most $d^{2 \cdot \lfloor k/2 \rfloor}$ tensor products $\bm{E}_{i,j} \otimes \bm{B}_{i,j}$ (as in the proof of \cref{thm:isit_local}) and noting that $\mathrm{ad}_{\bm{H}_L \otimes \bm{I}_R}$ and $\mathrm{ad}_{\bm{I}_L \otimes \bm{H}_R}$ commute, the binomial expansion yields
\begin{equation*}
    \frac{\mathrm{ad}_{\bm{H}_0}^r(\bm{E}_{i,j} \otimes \bm{B}_{i,j})}{r!} = \sum_{a=0}^r \frac{\mathrm{ad}_{\bm{H}_L}^a(\bm{E}_{i,j})}{a!} \otimes \frac{\mathrm{ad}_{\bm{H}_R}^{r-a}(\bm{B}_{i,j})}{(r-a)!},
\end{equation*}
so $\bm{W}_r$ has operator-Schmidt rank at most $B \cdot d^{2 \cdot \lfloor k/2 \rfloor} \cdot (r+1)$.

Second, we expand $\bm{A}_\beta = \bm{G}(t) e^{-t \cdot \bm{H}_0}$, where $\bm{G}(s) \defeq e^{-s \cdot \bm{H}} e^{s \cdot \bm{H}_0}$ obeys $(\mathrm{d}/\mathrm{d}s)\bm{G}(s) = -\bm{G}(s)\bm{V}(s)$ with $\bm{G}(0) = \bm{I}$ and $\bm{V}(s) \defeq e^{-s \cdot \bm{H}_0}\bm{V}e^{s \cdot \bm{H}_0} = \sum_{r=0}^\infty (-s)^r \cdot \bm{W}_r$. Because $\sup_{0 \leq s \leq t} \|(-s)^r \cdot \bm{W}_r\|_\infty \leq B \cdot J \cdot (r + 1) \cdot (t \cdot C_0)^r$ and $t \cdot C_0 < 1/8 < 1$, the Weierstrass $M$-test guarantees uniform operator-norm convergence of $\bm{V}(s)$ on $[0, t]$, and hence of each product $\bm{V}(s_q) \cdots \bm{V}(s_1)$ on the compact simplex $\{0 \leq s_q \leq \dots \leq s_1 \leq t\}$. Iterating the integral equation $\bm{G}(s) = \bm{I} - \int_0^s \bm{G}(s')\bm{V}(s')\,\mathrm{d}s'$ $K$ times (yielding terms $q = 1,\dots,K-1$) preserves the exact reverse time order $\bm{V}(s_q) \cdots \bm{V}(s_1)$ and leaves a remainder bounded in operator norm by $\sup_{0 \leq s \leq t} \|\bm{G}(s)\|_\infty \cdot \bigl(t \cdot \sup_{0 \leq s \leq t} \|\bm{V}(s)\|_\infty\bigr)^K / K! \to 0$. Uniform convergence allows term-by-term integration over the simplex, pulling each $\mathbf{s}$-independent operator product $\bm{W}_{r_q} \cdots \bm{W}_{r_1}$ outside the scalar integral to yield
\begin{equation*}
    \bm{G}(t) = \bm{I} + \sum_{q=1}^\infty (-1)^q \cdot \sum_{r_1,\dots,r_q \geq 0} c_{q,\mathbf{r}}(t) \cdot \bm{W}_{r_q} \cdots \bm{W}_{r_1},
\end{equation*}
where $c_{q,\mathbf{r}}(t) \defeq \int_{0 \leq s_q \leq \dots \leq s_1 \leq t} \prod_{i=1}^q (-s_i)^{r_i}\,\mathrm{d}\mathbf{s}$ obeys $|c_{q,\mathbf{r}}(t)| \leq t^{q + r_1 + \dots + r_q}/q!$ (justified by the absolute norm bound $\sum_{q=1}^\infty \sum_{u=0}^\infty (\mu^q/q!) \cdot 2^{-u} \leq 2 \cdot (e^\mu - 1)$ derived below). Using $\sum_{r_1+\dots+r_q = u} \prod_{i=1}^q (r_i + 1) = \binom{u + 2 \cdot q - 1}{2 \cdot q - 1} \leq 2^{u + 2 \cdot q - 1} \leq 4^q \cdot 2^u$ and $2 \cdot t \cdot C_0 < 1/4$, the terms with fixed $q \geq 1$ and $u \defeq r_1 + \dots + r_q$ contribute total operator norm at most $(\mu^q/q!) \cdot 2^{-u}$, where $\mu \defeq 4 \cdot t \cdot B \cdot J = 2 \cdot \beta \cdot B \cdot J$. For integers $Q \geq Q_0 \defeq \max\{1, \lceil 2 \cdot e \cdot \mu \rceil\}$ and $U \geq 1$, the truncation $\bm{G}^{(Q,U)}(t)$ retaining $\bm{I}$ and all terms with $1 \leq q \leq Q$ and $r_1 + \dots + r_q \leq U$ obeys
\begin{align*}
    \MoveEqLeft[1] \bigl\|\bm{G}(t) - \bm{G}^{(Q,U)}(t)\bigr\|_\infty \\
    &\leq 2 \cdot \sum_{q=Q+1}^\infty \frac{\mu^q}{q!} + \biggl(\sum_{q=1}^Q \frac{\mu^q}{q!}\biggr) \cdot \sum_{u=U+1}^\infty 2^{-u} \\
    &\leq 4 \cdot \biggl(\frac{e \cdot \mu}{Q}\biggr)^{\!\! Q} + e^\mu \cdot 2^{-U} \defeq \varepsilon(Q,U),
\end{align*}
using $q! \geq (q/e)^q$ and $\mu/(q+1) \leq 1/(2 \cdot e) < 1/2$ for $q \geq Q$.

Third, we bound the operator-Schmidt rank of $\bm{A}^{(Q,U)} \defeq \bm{G}^{(Q,U)}(t) e^{-t \cdot \bm{H}_0}$. Because operator-Schmidt rank is submultiplicative under operator products, the factor $e^{-t \cdot \bm{H}_0}$ has operator-Schmidt rank $1$, and the sum $\sum_{u=0}^U \binom{u + 2 \cdot q - 1}{2 \cdot q - 1} = \binom{U + 2 \cdot q}{2 \cdot q}$, summing over $1 \leq q \leq Q$ and $r_1 + \dots + r_q \leq U$ bounds the operator-Schmidt rank of $\bm{A}^{(Q,U)}$ by the positive integer
\begin{equation*}
    M(Q,U) \defeq 1 + \sum_{q=1}^Q \bigl(B \cdot d^{2 \cdot \lfloor k/2 \rfloor}\bigr)^q \cdot \binom{U + 2 \cdot q}{2 \cdot q}.
\end{equation*}

Finally, for any fixed $\alpha \in (0, 1/2)$ and $j \in \mathbb{Z}_{\geq 0}$, we define $Q_j \defeq Q_0 + j$, $U_j \defeq Q_0 + \bigl\lceil (2/\alpha) \cdot (j+1) \cdot \log(j+2) \bigr\rceil$, and $M_j \defeq M(Q_j, U_j)$. Because $Q_j$ and $U_j$ increase strictly in $j$, so does $M_j$. Extending the non-increasing Schmidt probabilities $\{p_m\}$ of $\ket{\Psi_\beta}$ by zeros, using $\|\bm{A}_\beta - \bm{A}^{(Q_j,U_j)}\|_2 \leq \|\bm{G}(t) - \bm{G}^{(Q_j,U_j)}(t)\|_\infty \cdot \|e^{-t \cdot \bm{H}_0}\|_2 \leq \varepsilon(Q_j,U_j) \cdot \sqrt{Z_{\beta}(\bm{H}_0)}$, the Eckart--Young tail bound~\cite{Bhatia1997}, \cref{lem:isit_norms}(iii), and $Z_{\beta}(\bm{H}_0)/Z_{\beta}(\bm{H}) \leq e^{\beta \cdot B \cdot J}$ (\cref{cor:isit_var}) yield
\begin{align*}
    \sum_{m=M_j+1}^\infty p_m &\leq \frac{\bigl\|\bm{A}_\beta - \bm{A}^{(Q_j,U_j)}\bigr\|_2^2}{Z_{\beta}(\bm{H})} \\
    &\leq \varepsilon(Q_j,U_j)^2 \cdot \frac{Z_{\beta}(\bm{H}_0)}{Z_{\beta}(\bm{H})} \leq \varepsilon(Q_j,U_j)^2 \cdot e^{\beta \cdot B \cdot J}.
\end{align*}
Applying H\"older's inequality on $\{1,\dots,M_0\}$ and on each shell $\{M_j + 1,\dots,M_{j+1}\}$ gives
\begin{equation*}
    \sum_{m=1}^\infty p_m^\alpha \leq M_0^{1-\alpha} + \sum_{j=0}^\infty a_j,
\end{equation*}
where $a_j \defeq M_{j+1}^{1-\alpha} \cdot \bigl(\varepsilon(Q_j,U_j)^2 \cdot e^{\beta \cdot B \cdot J}\bigr)^{\!\! \alpha}$. Because $\binom{U + 2 \cdot q}{2 \cdot q}$ increases with $q$ for $U \geq 1$ and obeys $\bigl(1 + U/(2 \cdot Q)\bigr)^{\!\! 2 \cdot Q} \leq \binom{U + 2 \cdot Q}{2 \cdot Q} \leq \Bigl(e \cdot \bigl(1 + U/(2 \cdot Q)\bigr)\Bigr)^{\!\! 2 \cdot Q}$, we have $(1/j) \cdot \log(M_{j+1}) = 2 \cdot \log\bigl(\log(j)\bigr) + O(1)$ and $(1/j) \cdot \log\bigl(\varepsilon(Q_j,U_j)\bigr) \leq -\log(j) + O(1)$ as $j \to \infty$ (because $2 \cdot \log(2)/\alpha > 4 \cdot \log(2) > 1$), so
\begin{equation*}
    \frac{\log(a_j)}{j} \leq 2 \cdot (1-\alpha) \cdot \log\bigl(\log(j)\bigr) - 2 \cdot \alpha \cdot \log(j) + O(1) \to -\infty.
\end{equation*}
Hence $\lim_{j \to \infty} a_j^{1/j} = 0 < 1$, and the Cauchy root test guarantees $\sum_{j=0}^\infty a_j < \infty$. Setting $g_\alpha(\beta, B, d, k, \Delta, J) \defeq 1/(1-\alpha) \cdot \log\bigl(M_0^{1-\alpha} + \sum_{j=0}^\infty a_j\bigr)$ for $\beta > 0$, $k \geq 2$, and $B \geq 1$, and $g_\alpha(\beta, B, d, k, \Delta, J) \defeq 0$ whenever $\beta = 0$, $k = 1$, or $B = 0$, yields a finite upper bound independent of $n$ and the graph topology. (The same statement holds for real $\Delta \geq 1$ by replacing $\Delta$ with $\lfloor \Delta \rfloor$ because vertex degrees are integers, and the Lean~4 proof verifies this exact statement via an equivalent algebraic Cauchy-product expansion with a slightly larger binomial rank cap sharing the same leading asymptotic rate.)
\end{proof}

\begin{proof}[Proof of \cref{prop:isit_spec_sharp}]
With $d_N \defeq 2^N$, we denote the projector $\bm{P}_\Phi \defeq \ket{\Phi_N}\bra{\Phi_N}$ for $\ket{\Phi_N} = (1/\sqrt{d_N}) \cdot \sum_{j=0}^{d_N-1} \ket{j}_L \otimes \ket{j}_R$. Choosing $\bm{K}_0 = 0$ and $\bm{W} = \bm{H}_{\Phi,N}$ gives $\Delta_\lambda(\bm{H}_{\Phi,N}; L \mid R) \leq \eta$. Conversely, the states $\bm{\tau}_+ \defeq (\bm{I} - \bm{P}_\Phi)/(d_N^2-1)$ and $\bm{\tau}_- \defeq \bm{P}_\Phi$ share marginals $(1/d_N) \cdot \bm{I}_{d_N}$. This identity yields $\Tr\bigl((\bm{\tau}_+-\bm{\tau}_-)\bm{K}_0\bigr) = 0$ and $\Delta_\lambda(\bm{H}_{\Phi,N}; L \mid R) \geq \Tr\bigl((\bm{\tau}_+-\bm{\tau}_-)\bm{H}_{\Phi,N}\bigr) = \eta$.

Next, with $x \defeq e^{\beta \cdot \eta/2}$, the identity $\bm{P}_\Phi^2 = \bm{P}_\Phi$ gives $\bm{A}_\beta = \bm{I} + (x-1) \cdot \bm{P}_\Phi$ and $Z_\beta(\bm{H}_{\Phi,N}) = x^2 + d_N^2 - 1$. Expanding in a real orthonormal basis $\{\bm{E}_a\}_{a=0}^{d_N^2-1}$ of $\mathbb{R}^{d_N\times d_N}$ with $\bm{E}_0 = \bm{I}_{d_N}/\sqrt{d_N}$ yields $\bm{I}_{d_N} \otimes \bm{I}_{d_N} = d_N \cdot \bm{E}_0 \otimes \bm{E}_0$ and $\bm{P}_\Phi = (1/d_N) \cdot \sum_{a=0}^{d_N^2-1} \bm{E}_a\otimes \bm{E}_a$. Consequently, the largest operator-Schmidt coefficient of $\bm{A}_\beta$ is $s_1 = d_N + (x-1)/d_N$. By \cref{lem:isit_norms}(iii), the largest Schmidt probability equals
\begin{equation*}
    p_1 = \frac{s_1^2}{Z_\beta(\bm{H}_{\Phi,N})} = \frac{(d_N^2 + x - 1)^2}{d_N^2 \cdot (x^2 + d_N^2 - 1)}.
\end{equation*}
Choosing $\beta \cdot \eta = 4 \cdot N \cdot \log(2) = 4 \cdot \log(d_N)$ (so that $x = d_N^2$) yields $p_1 = (2 \cdot d_N^2 - 1)^2 / \bigl(d_N^2 \cdot (d_N^4 + d_N^2 - 1)\bigr) < 4/d_N^2 = 4 \cdot e^{-\beta \cdot \eta/2}$. Therefore,
\begin{align*}
    S_\infty(\Psi_\beta; L\overline{L}) &= -\log(p_1) > \frac{\beta \cdot \eta}{2} - \log(4) \\*
    &= \frac{\beta}{2} \cdot \Delta_\lambda(\bm{H}_{\Phi,N}; L \mid R) - \log(4).
\end{align*}
Dividing by $(\beta/2) \cdot \Delta_\lambda(\bm{H}_{\Phi,N}; L \mid R) = 2 \cdot N \cdot \log(2)$ and combining with chain~\eqref{eq:isit_wolf_halving} of \cref{thm:isit_spectral} (at $\bm{W} = \bm{H}_{\Phi,N}$, where $\lambda_{\max}(\bm{H}_{\Phi,N}) - \lambda_{\min}(\bm{H}_{\Phi,N}) = \eta = \Delta_\lambda(\bm{H}_{\Phi,N}; L \mid R)$) yields
\begin{align*}
    1 - \frac{1}{N} &< \frac{S_\infty(\Psi_\beta; L\overline{L})}{(\beta/2) \cdot \Delta_\lambda(\bm{H}_{\Phi,N}; L \mid R)} \\
    &\leq \frac{S_\infty(\Psi_\beta; L\overline{L})}{(\beta/2) \cdot \Tr\bigl(\bm{H}_{\Phi,N}(\bm{\rho}_L \otimes \bm{\rho}_R - \bm{\rho}_\beta)\bigr)} \leq 1,
\end{align*}
so both ratios approach $1$ as $N \to \infty$. Furthermore, the $d_N^2$ Pauli-string operators $\bm{Q}_a \in \{\bm{I}, \bm{X}, \bm{Y}, \bm{Z}\}^{\otimes N}$ satisfy $\bm{P}_\Phi = (1/d_N^2) \cdot \sum_{a=0}^{d_N^2-1} \bm{Q}_a \otimes \bm{Q}_a^*$ (where $\bm{Q}_a^*$ denotes entrywise complex conjugation) and $\|\bm{Q}_a\|_\infty = \|\bm{Q}_a^*\|_\infty = 1$. Thus $\|\bm{P}_\Phi\|_{\pi,\infty} \leq (1/d_N^2) \cdot \sum_{a=0}^{d_N^2-1} \|\bm{Q}_a\|_\infty \cdot \|\bm{Q}_a^*\|_\infty = 1$, and combining with $\|\bm{P}_\Phi\|_\infty = 1$ (\cref{lem:isit_norms}(ii)) gives $\|\bm{P}_\Phi\|_{\pi,\infty} = 1$. Because $\|\bm{A}_\beta\|_{\pi,2} = d_N + (x-1)/d_N + (d_N^2 - 1) \cdot (x-1)/d_N = d_N \cdot x$, evaluating definition~\eqref{eq:isit_sep_cost} at $\bm{K}_0 = 0$ and $\bm{W} = \bm{H}_{\Phi,N}$ gives
\begin{align*}
    C_\beta(\bm{H}_{\Phi,N}; L \mid R) &\leq \beta \cdot \eta + \log\biggl(\frac{d_N^2}{Z_\beta(\bm{H}_{\Phi,N})}\biggr) \\
    &= 2 \cdot \log\biggl(\frac{d_N \cdot x}{\sqrt{Z_\beta(\bm{H}_{\Phi,N})}}\biggr) \\*
    &= S_{1/2}(\Psi_\beta; L\overline{L}),
\end{align*}
forcing equality $C_\beta(\bm{H}_{\Phi,N}; L \mid R) = S_{1/2}(\Psi_\beta; L\overline{L})$. At $x = d_N^2$, we have $Z_\beta(\bm{H}_{\Phi,N}) = d_N^4 + d_N^2 - 1 > d_N^4$ and hence $C_\beta(\bm{H}_{\Phi,N}; L \mid R) < \log(d_N^2) = (\beta/2) \cdot \Delta_\lambda(\bm{H}_{\Phi,N}; L \mid R)$, giving $1 - 1/N < S_\infty(\Psi_\beta; L\overline{L})/C_\beta(\bm{H}_{\Phi,N}; L \mid R) \leq 1$ as well.
\end{proof}

In Appendix~\ref{app:exp}, we document the numerical protocols, ablation studies, and supplementary sweeps.

\section{Additional Numerical Results}
\label{app:exp}
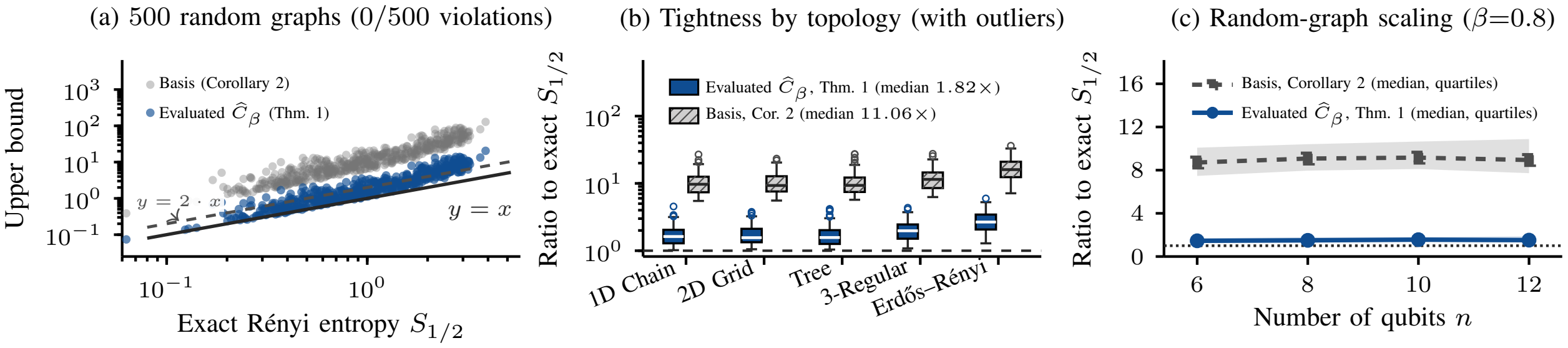
\begin{figure*}[t]
    \centering
    \input{figures/tikz/fig4_ensemble.tex}
    \caption{Random-graph validation at $n = 10$ across $500$ instances (boxes and shaded bands show $25$th--$75$th percentile quartiles) and scaling for $n \in \{6, 8, 10, 12\}$ at $\beta = 0.8$ ($75$ graphs per $n$).}
    \label{fig:isit_exp_ensemble}
\end{figure*}

In this appendix, we document the numerical protocols, model definitions, Wolf \emph{et al.} comparisons, ablations, MPO convergence sweeps, and random-graph checks. All quantitative tables (\cref{tab:isit_exp_main,tab:isit_exp_ablation,tab:isit_exp_supp,tab:isit_wolf_comparison,tab:isit_mpo_convergence}) and boxplot coordinates (\cref{fig:isit_exp_ensemble}(b)) are generated directly from the archived JSON files without manual transcription.

For every $\bm{H}$ with $n \leq 12$, exact diagonalization computes $\bm{A}_\beta = e^{-\beta \cdot \bm{H}/2}$ across $L \mid R$ with $|L| = \lfloor n/2 \rfloor$ ($2 \cdot \lfloor n/4 \rfloor$ on 2D ladders and grids). Random 3-regular graphs use exhaustive balanced minimum-crossing bisection, verified with $0$ disconnected realizations and $0$ suboptimal bipartitions across all $30$ instances at $n = 12$ (minimum edge expansion $0.50$, minimum adjacency spectral gap $0.3542$), $100$ instances at $n = 10$ (minimum expansion $0.50$, minimum spectral gap $0.4384$), and $60$ scaling instances across $n \in \{6, 8, 10, 12\}$. Erd\H{o}s--R\'enyi graphs ($p = 0.30$) use index split $L = [\lfloor n/2 \rfloor]$ (adding bridge edge $(1, \lfloor n/2 \rfloor + 1)$ if uncoupled). All $500$ random-graph instances use $500$ distinct integer seeds and inverse temperatures $\beta \in [0.3, 1.8]$ drawn deterministically from a single fixed pseudorandom stream.

A singular value decomposition (SVD) of the reshaped operator yields exact R\'enyi entropies $S_\alpha(\Psi_\beta; L\overline{L})$ via \cref{lem:isit_norms}(iii). Absorbing identity and one-sided components of crossing terms into $\bm{H}_L, \bm{H}_R$ yields shifted decoupled terms $\widetilde{\bm{H}}_L, \widetilde{\bm{H}}_R$ and locally traceless $\widetilde{\bm{V}}$ obeying $\widetilde{\bm{H}}_L \otimes \bm{I}_R + \bm{I}_L \otimes \widetilde{\bm{H}}_R + \widetilde{\bm{V}} = \bm{H}$ with strength $\lambda_{\mathrm{tr}}(L)$. We distinguish the true variational infima $C_\beta$, $D_\beta$, and $\Delta_\lambda$ from the computable finite-decomposition upper bounds $\widehat{C}_\beta \geq C_\beta$ (exact partition-function ratio with boundary-grouped SVD cross-norm estimate $\widehat{\gamma}_\infty \geq \|\widetilde{\bm{V}}\|_{\pi,\infty}$), $\widehat{B}_{Z\text{-free}}$ (\cref{cor:isit_var} using $\Tr(\bm{\rho}_0 \widetilde{\bm{V}})$), $\widehat{\Delta}_\lambda \defeq \lambda_{\max}(\widetilde{\bm{V}}) - \lambda_{\min}(\widetilde{\bm{V}}) \geq \Delta_\lambda$, $\widehat{D}_\beta \defeq \widehat{B}_{Z\text{-free}} - \widehat{C}_\beta \geq D_\beta$, $\widehat{B}_{\mathrm{spec}}(\infty) \defeq (\beta/2) \cdot \widehat{\Delta}_\lambda$, $\widehat{B}_{\mathrm{hyb}}(\infty) \defeq \min\{\widehat{C}_\beta, \widehat{D}_\beta, \widehat{B}_{\mathrm{spec}}(\infty)\}$ (all $\bm{\rho}_\beta$-free), and $\widehat{B}_{\mathrm{aff}}(\infty) \defeq (\beta/2) \cdot \Tr\bigl(\widetilde{\bm{V}}(\bm{\rho}_L \otimes \bm{\rho}_R - \bm{\rho}_\beta)\bigr)$ (state-dependent). On $20$ instances, coordinate search over extra single-site Pauli shifts yielded $0/20$ improvements (maximum decrease $0.00$), without claiming global optimality over $\mathcal{D}(\bm{H}; L \mid R)$.

Using the reduced states $\bm{\rho}_L$ and $\bm{\rho}_R$, we evaluate $I(L{:}R) \defeq S_1(\bm{\rho}_L) + S_1(\bm{\rho}_R) - S_1(\bm{\rho}_\beta)$ and both bounds of Wolf \emph{et al.}~\cite[Eq.~(3)]{WolfVerstraeteHastingsCirac2008}, namely the state-dependent bound $\beta \cdot \Tr\bigl(\widetilde{\bm{V}}(\bm{\rho}_L \otimes \bm{\rho}_R - \bm{\rho}_\beta)\bigr)$ (\emph{Wolf State}) and the operator-norm bound $2 \cdot \beta \cdot \|\widetilde{\bm{V}}\|_\infty$ (\emph{Wolf Op.}). Table~\ref{tab:isit_wolf_comparison} compares these bounds across matched information tiers. Without $\widehat{D}_\beta$, the two-term minimum $\min\{\widehat{C}_\beta, \widehat{B}_{\mathrm{spec}}(\infty)\}$ remains $O(\beta)$ at high temperature and exceeds Wolf State on $97/97$ models at $\beta = 0.8$ ($289/291$ across $\beta \in \{0.8, 1.0, 1.5\}$ and $500/500$ random graphs). Specifically, at the state-dependent tier the affinity bound $\widehat{B}_{\mathrm{aff}}(\infty)$ equals exactly half of Wolf State by chain~\eqref{eq:isit_wolf_halving}, halving Wolf State on $839/839$ exact-diagonalization instances (on the $500$ random graphs, mean $0.4426$ versus $0.8852$ and median ratio to $S_\infty$ equal to $2.405$ versus $4.811$). At the boundary-operator tier the spectral bound $\widehat{B}_{\mathrm{spec}}(\infty) \leq \beta \cdot \|\widetilde{\bm{V}}\|_\infty$ guarantees at least a factor of $2$ below Wolf Op.\ on every instance. Most notably, even without accessing $\bm{\rho}_\beta$, the MPO-scalable relative-entropy bound $\widehat{D}_\beta$ cancels the leading $O(\beta)$ term to yield $O(\beta^2)$ scaling. Consequently, the $\bm{\rho}_\beta$-free hybrid bound $\widehat{B}_{\mathrm{hyb}}(\infty)$ improves upon Wolf State on $97/97$ models at $\beta = 0.8$ ($96/97$ at $\beta = 1.0$, $90/97$ at $\beta = 1.5$, $283/291$ overall, and $463/500$ random graphs, lowering the random-graph mean from $2.3916$ to $0.6366$ and median ratio to $S_\infty$ from $17.292$ to $3.111$), and is $6.74$ to $18.98$ times tighter than Wolf Op.\ on $\beta = 0.8$ model means ($5.97$ to $117.88$ across the $97$ samples, $3.52$ to $99.68$ across the $500$ random graphs). Across the $500$ random graphs, the ratio of $\widehat{B}_{\mathrm{hyb}}(\infty)$ to Wolf State has median $0.6325$, $95$th percentile $1.0892$, and worst-case maximum $5.0804$ (on a low-temperature 1D chain at $\beta = 1.7437$), whereas across all $291$ main-benchmark instances it has median $0.6184$ and maximum $1.7543$ (on a weighted tree at $\beta = 1.5$, and at most $0.8740$ at $\beta = 0.8$). Finally, across $\alpha \in [1/2, 1]$, mutual-information bounds do not control purified entanglement, as exact $S_1$ exceeds $I(L{:}R)$ on $97/97$ instances at $\beta = 0.8$ (and $S_{1/2}$ exceeds Wolf State on $96/97$).

\input{figures/generated/tab_wolf_comparison.tex}

\begin{table*}[t]
\centering
\scriptsize
\caption{Exact definitions of the ten $n = 12$ benchmark models and five $n = 10$ random-graph ensembles.}
\label{tab:isit_exp_models}
\renewcommand{\arraystretch}{0.82}
\setlength{\tabcolsep}{1.0pt}
\begin{tabular*}{\textwidth}{@{\extracolsep{\fill}}llcc@{}}
\toprule
Model / Ensemble & Interaction Terms and Parameters & Locality $k$ & Bipartition $|L|$ \\
\midrule
1D Critical TFIM & $-\sum_i \bm{Z}_i \bm{Z}_{i+1} - \sum_i \bm{X}_i$ (open chain) & $2$ & $\lfloor n/2 \rfloor$ \\
1D Chaotic XYZ+Field & $\sum_i (0.8 \cdot \bm{X}_i \bm{X}_{i+1} + 0.5 \cdot \bm{Y}_i \bm{Y}_{i+1} + \bm{Z}_i \bm{Z}_{i+1}) + \sum_i (0.5 \cdot \bm{X}_i + 0.3 \cdot \bm{Z}_i)$ (open) & $2$ & $\lfloor n/2 \rfloor$ \\
2D Heisenberg Ladder & $0.6 \cdot \sum_{\langle i,j\rangle} (\bm{X}_i \bm{X}_j + \bm{Y}_i \bm{Y}_j + \bm{Z}_i \bm{Z}_j) + 0.2 \cdot \sum_i \bm{Z}_i$ ($2 \times (n/2)$, rung split) & $2$ & $2 \cdot \lfloor n/4 \rfloor$ \\
2D Heisenberg Grid & $3 \times 4$ lattice with $0.6 \cdot \sum_{\langle i,j\rangle} (\bm{X}_i \bm{X}_j + \bm{Y}_i \bm{Y}_j + \bm{Z}_i \bm{Z}_j) + 0.2 \cdot \sum_i \bm{Z}_i$ (column split) & $2$ & $6$ \\
1D Rydberg Array & Range-$2$ ($3$-site span) $1.6 \cdot \bm{n}_i \bm{n}_{i+1} + 0.2 \cdot \bm{n}_i \bm{n}_{i+2} + 0.5 \cdot \bm{X}_i - 1.1 \cdot \bm{n}_i$ (open) & $2$ & $\lfloor n/2 \rfloor$ \\
3-Local Cluster-Ising & $-\sum_i 0.8 \cdot \bm{Z}_{i-1} \bm{X}_i \bm{Z}_{i+1} - \sum_i 0.35 \cdot \bm{Z}_i \bm{Z}_{i+1} - \sum_i 0.45 \cdot \bm{X}_i$ (open chain) & $3$ & $\lfloor n/2 \rfloor$ \\
1D Long-Range Dipolar & All-to-all $-\sum_{i<j} 1/|i-j|^3 \cdot \bm{Z}_i \bm{Z}_j - \sum_i \bm{X}_i$ & $2$ & $\lfloor n/2 \rfloor$ \\
Disordered Heisenberg & $\sum_i \bigl(0.5 \cdot (\bm{X}_i \bm{X}_{i+1} + \bm{Y}_i \bm{Y}_{i+1}) + 0.6 \cdot \bm{Z}_i \bm{Z}_{i+1} + 0.25 \cdot \bm{X}_i + h_{z,i} \cdot \bm{Z}_i\bigr)$ ($|h_{z,i}| \leq 2.5$, $30$ seeds) & $2$ & $\lfloor n/2 \rfloor$ \\
Weighted Tree & Two root-joined binary trees, zero-mean 3-axis Gaussian couplings ($0.45$) and fields ($0.40$), $30$ seeds & $2$ & $\lfloor n/2 \rfloor$ \\
Random 3-Regular & Random 3-regular (min-bisection), zero-mean 3-axis Gaussian couplings ($0.45$) and fields ($0.40$), $30$ seeds & $2$ & $\lfloor n/2 \rfloor$ \\
Random-Graph Ensembles & Chain and $2 \times (n/2)$ grid, tree, 3-regular (min-bisection), Erd\H{o}s--R\'enyi ($p = 0.30$, index split), $\beta \in [0.3, 1.8]$ & $2$ & $\lfloor n/2 \rfloor$ (2D: $2\lfloor n/4 \rfloor$) \\
\bottomrule
\end{tabular*}
\end{table*}

\input{figures/generated/tab5_ablation.tex}

\input{figures/generated/tab6_supp.tex}

\input{figures/generated/tab_mpo_convergence.tex}

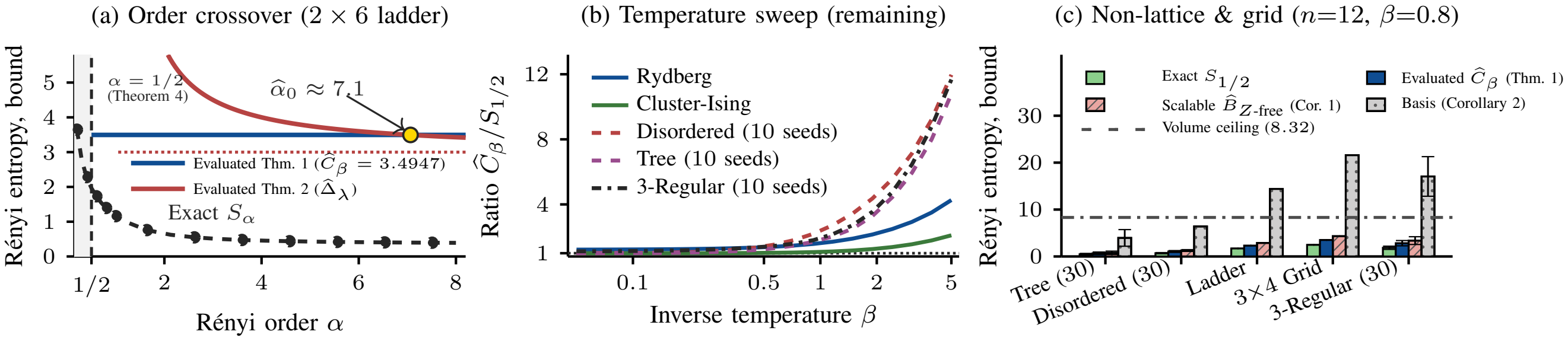
\begin{figure*}[t]
    \centering
    \input{figures/tikz/fig5_sweeps.tex}
    \caption{Supplementary sweeps: (a) $\alpha$-order crossover on the isotropic $2 \times 6$ ladder ($\beta = 1.5$), (b) $n = 10$ temperature sweep (disordered ensembles show $10$-seed medians), and (c) means with one-standard-deviation error bars ($n = 12$ and $\beta = 0.8$).}
    \label{fig:isit_exp_sweeps}
\end{figure*}

For larger one-dimensional systems up to $n = 64$ and the 2D Heisenberg ladder up to $n = 24$, we run a fourth-order Suzuki--Trotter matrix-product-operator (MPO) evolution with nominal step length $\Delta\tau = 0.04$ up to $\tau = \beta/2 = 0.5$ at $\beta = 1.0$, SVD truncation threshold $\varepsilon_{\mathrm{SVD}} = 10^{-9}$, and bond-dimension limit $\chi_{\max} = 96$ (1D) or $\chi_{\max} = 128$ (2D ladder). These MPO outputs at $n > 12$ are \emph{numerical estimates}, not certified analytic bounds, because truncation and Trotter errors are not rigorously bounded at large $n$. Systematic convergence sweeps across $\Delta\tau \in \{0.08, 0.04, 0.02, 0.01\}$, $\chi_{\max} \in \{32, 64, 96, 128, 192, 256\}$, and $\varepsilon_{\mathrm{SVD}} \in \{10^{-7}, 10^{-9}, 10^{-11}, 10^{-13}\}$ appear in \cref{tab:isit_mpo_convergence}, comparing against exact diagonalization at $n = 12$ and against the finest MPO run at $n = 32$ (1D) or $n = 16$ (2D ladder). On the 1D chaotic XYZ chain at $n = 12$ ($\chi_{\max} = 192$, $\varepsilon_{\mathrm{SVD}} = 10^{-11}$), the discrepancy $|\Delta S_{1/2}|$ falls from $1.18 \times 10^{-5}$ at $\Delta\tau = 0.08$ to $1.37 \times 10^{-8}$ at $\Delta\tau = 0.01$. At $n = 32$ ($\Delta\tau = 0.02$, $\varepsilon_{\mathrm{SVD}} = 10^{-12}$), raising $\chi_{\max}$ from $32$ to $192$ reduces $|\Delta \widehat{S}_{1/2}^{\mathrm{MPO}}|$ relative to the $\chi_{\max} = 256$ run from $9.15 \times 10^{-5}$ to $5.93 \times 10^{-10}$, and tightening $\varepsilon_{\mathrm{SVD}}$ from $10^{-7}$ to $10^{-11}$ at $\chi_{\max} = 192$ lowers the discrepancy relative to the $\varepsilon_{\mathrm{SVD}} = 10^{-13}$ run from $2.76 \times 10^{-5}$ to $4.30 \times 10^{-9}$. On the 2D Heisenberg ladder at $n = 12$, the discrepancy $|\Delta S_{1/2}|$ remains between $6.44 \times 10^{-4}$ and $7.26 \times 10^{-4}$ across all tested $\Delta\tau$ and $\varepsilon_{\mathrm{SVD}}$, whereas raising $\chi_{\max}$ from $32$ to $128$ and $256$ drops $|\Delta S_{1/2}|$ from $5.48 \times 10^{-2}$ to $2.69 \times 10^{-3}$ and $2.52 \times 10^{-4}$, respectively. At $n = 16$ relative to the $\chi_{\max} = 256$ ladder run, $|\Delta \widehat{S}_{1/2}^{\mathrm{MPO}}|$ drops from $5.74 \times 10^{-2}$ at $\chi_{\max} = 32$ to $3.95 \times 10^{-4}$ at $\chi_{\max} = 192$. Thus bond-dimension truncation governs the 2D ladder discrepancy, while $\widehat{C}_\beta$ agrees with exact diagonalization at $n = 12$ to $1.31 \times 10^{-5}$ at $\chi_{\max} = 128$ and $3.97 \times 10^{-7}$ at $\chi_{\max} = 256$.

\Cref{tab:isit_exp_models} documents all ten benchmark models and five random-graph topologies, where $\bm{n}_i \defeq (\bm{I} - \bm{Z}_i)/2$ for the Rydberg array. \Cref{tab:isit_exp_ablation} ablates each refinement at $n = 12$ and $\beta = 1.0$, and \cref{tab:isit_exp_supp} reports the $\beta = 1.5$ regime (including single-instance maxima), MPO scaling estimates with $n \leq 12$ exact-diagonalization discrepancies, and exact verification of \cref{prop:isit_spec_sharp} for $N = 1,\dots,5$. Across the $500$ random graphs at $n = 10$ (\cref{fig:isit_exp_ensemble}(a)--(b)), zero violations occur (minimum margin $0.0075$ at $\alpha = 0.5$, $0.0684$ at $\alpha = 1$, $0.0018$ at $\alpha = 2$, and $0.0009$ at $\alpha = \infty$), median ratios to exact $S_{1/2}$ are $1.8155$ ($\widehat{C}_\beta$, $54/500$ above volume ceiling) and $2.2212$ ($\widehat{B}_{Z\text{-free}}$, $76/500$ above ceiling) versus $11.0599$ (Basis Bound, $336/500$ above ceiling). On the ten $n = 12$ models at $\beta = 0.8$, model-wise median ratios span $1.052$ to $1.549$, while the single disordered Heisenberg instance with the largest ratio reaches $2.5205$. Finally, \cref{fig:isit_exp_ensemble}(c) confirms nearly constant median $\widehat{C}_\beta / S_{1/2}$ ratios across $n = 6, 8, 10, 12$ at $\beta = 0.8$, and \cref{fig:isit_exp_sweeps} presents the $2 \times 6$ isotropic-ladder $\alpha$-order crossover ($\widehat{\alpha}_0 = 7.0649$), remaining $n = 10$ temperature sweeps, and $n = 12$ mean-and-deviation bar comparisons.

\end{document}

%% file: figures/tikz/fig1_mechanism.tex
\begin{tikzpicture}[
    font=\footnotesize,
    >=Stealth,
    vopen/.style={circle, draw=fblack, fill=white, line width=0.8pt, inner sep=0pt, minimum size=4.4pt},
    vcut/.style={circle, draw=fred, fill=fred, inner sep=0pt, minimum size=5.4pt},
    qfillB/.style={circle, draw=fblue, fill=fblue, inner sep=0pt, minimum size=4.4pt},
    qfillG/.style={circle, draw=fgreendk, fill=fgreendk, inner sep=0pt, minimum size=4.4pt},
    qholB/.style={circle, draw=fblue, fill=white, line width=0.85pt, inner sep=0pt, minimum size=4.4pt},
    qholG/.style={circle, draw=fgreendk, fill=white, line width=0.85pt, inner sep=0pt, minimum size=4.4pt}
]
\begin{scope}[xshift=2.76cm, yshift=1.18cm]
    \node[font=\footnotesize] at (0, 1.24) {(a) Factor graph and bipartition};

    \draw[rounded corners=3pt, fill=fbluebg, draw=fbluelt, line width=0.75pt] (-2.58, -0.46) rectangle (-0.36, 0.72);
    \draw[rounded corners=3pt, fill=fgreenbg, draw=fgreendk!80, line width=0.75pt] (0.36, -0.46) rectangle (2.58, 0.72);
    \node[font=\scriptsize\bfseries, text=fblue] at (-1.47, 0.61) {$L$};
    \node[font=\scriptsize\bfseries, text=fgreendk] at (1.47, 0.61) {$R$};

    \draw[fblack, line width=0.95pt] (-2.42, -0.02) -- (-1.62, -0.02);
    \node[font=\scriptsize, text=fgraydk] at (-1.40, -0.02) {$\cdots$};
    \draw[fblack, line width=0.95pt] (-1.18, -0.02) -- (1.18, -0.02);
    \node[font=\scriptsize, text=fgraydk] at (1.40, -0.02) {$\cdots$};
    \draw[fblack, line width=0.95pt] (1.62, -0.02) -- (2.42, -0.02);

    \foreach \x in {-2.14, -0.78, 0.78, 2.14} {
        \draw[fblack, line width=0.75pt] (\x, -0.02) -- (\x, 0.28);
        \node[vopen] at (\x, 0.28) {};
    }
    \foreach \x in {-1.78, -1.04, 1.04, 1.78} {
        \node[vopen] at (\x, -0.02) {};
    }

    \node[font=\scriptsize, text=fgraydk] (gx) at (-1.30, 0.36) {$-g \cdot \bm{X}_i$};
    \draw[->, fgraydk, line width=0.5pt] (gx.west) -- (-2.01, 0.30);

    \node[font=\scriptsize, text=fblue] at (-2.14, -0.26) {$1$};
    \node[font=\scriptsize, text=fblue] at (-0.78, -0.26) {$r$};
    \node[font=\scriptsize, text=fgreendk] at (0.78, -0.26) {$r{+}1$};
    \node[font=\scriptsize, text=fgreendk] at (2.14, -0.26) {$n$};

    \draw[fred, densely dashed, line width=0.9pt] (0, -0.52) -- (0, 0.79);
    \node[vcut] at (0, -0.02) {};
    \node[font=\scriptsize, text=fred] at (0, 0.94) {$\bm{V} = -J \cdot \bm{Z}_r \bm{Z}_{r+1}$};

    \node[font=\tiny, text=fblack] at (0, -0.73) {$\bm{H} = \bm{H}_L \otimes \bm{I}_R + \bm{I}_L \otimes \bm{H}_R + \bm{V}$, $\lambda_{\bm{H}}(L) = J$};
\end{scope}

\begin{scope}[xshift=8.62cm, yshift=1.18cm]
    \node[font=\footnotesize] at (0, 1.24) {(b) Purified Gibbs state $\ket{\Psi_\beta}$};

    \draw[rounded corners=3pt, fill=fbluebg, draw=fbluelt, line width=0.75pt] (-2.30, -0.46) rectangle (-0.48, 0.72);
    \draw[rounded corners=3pt, fill=fgreenbg, draw=fgreendk!80, line width=0.75pt] (0.48, -0.46) rectangle (2.30, 0.72);
    \node[font=\scriptsize, text=fblue] at (-1.39, 0.57) {$L\overline{L}$};
    \node[font=\scriptsize, text=fgreendk] at (1.39, 0.57) {$R\overline{R}$};

    \node[font=\scriptsize, text=fblack] at (-2.52, 0.22) {$\mathcal{H}$};
    \node[font=\scriptsize, text=fblack] at (-2.52, -0.26) {$\overline{\mathcal{H}}$};

    \draw[fblue, line width=0.8pt] (-1.94, 0.22) -- (-1.60, 0.22);
    \node[font=\scriptsize, text=fblue] at (-1.40, 0.22) {$\cdots$};
    \draw[fblue, line width=0.8pt] (-1.20, 0.22) -- (-0.86, 0.22);

    \draw[fgreendk, line width=0.8pt] (0.86, 0.22) -- (1.20, 0.22);
    \node[font=\scriptsize, text=fgreendk] at (1.40, 0.22) {$\cdots$};
    \draw[fgreendk, line width=0.8pt] (1.60, 0.22) -- (1.94, 0.22);

    \node[font=\scriptsize, text=fbluelt] at (-1.40, -0.26) {$\cdots$};
    \node[font=\scriptsize, text=fgreendk!80] at (1.40, -0.26) {$\cdots$};

    \foreach \x in {-1.94, -0.86} {
        \draw[fblue, densely dotted, line width=0.75pt] (\x, -0.26) -- (\x, 0.22);
    }
    \foreach \x in {0.86, 1.94} {
        \draw[fgreendk, densely dotted, line width=0.75pt] (\x, -0.26) -- (\x, 0.22);
    }

    \draw[fred, line width=1.45pt] (-0.86, 0.22) -- (0.86, 0.22);

    \node[qfillB] at (-1.94, 0.22) {};
    \node[qfillB] at (-0.86, 0.22) {};
    \node[qfillG] at (0.86, 0.22) {};
    \node[qfillG] at (1.94, 0.22) {};
    \node[qholB] at (-1.94, -0.26) {};
    \node[qholB] at (-0.86, -0.26) {};
    \node[qholG] at (0.86, -0.26) {};
    \node[qholG] at (1.94, -0.26) {};

    \node[font=\scriptsize, text=fblue] at (-1.94, 0.41) {$1$};
    \node[font=\scriptsize, text=fblue] at (-0.86, 0.41) {$r$};
    \node[font=\scriptsize, text=fgreendk] at (0.86, 0.41) {$r{+}1$};
    \node[font=\scriptsize, text=fgreendk] at (1.94, 0.41) {$n$};

    \draw[fred, densely dashed, line width=0.9pt] (0, -0.52) -- (0, 0.79);
    \node[font=\scriptsize, text=fred] at (0, 0.94) {$L\overline{L} \mid R\overline{R}$};
    \node[font=\scriptsize, text=fred, fill=white, inner sep=0.8pt] at (0, 0.41) {$\bm{V}$};
    \node[font=\scriptsize, text=fgraymid, fill=white, inner sep=0.6pt, align=center] at (0, -0.26) {no\\[-2.5pt]bond};

    \node[font=\scriptsize, text=fblack] at (0, -0.73) {$\ket{\Psi_\beta} \propto \mathrm{vec}(e^{-\beta \cdot \bm{H}/2})$,\ \ $\bm{V} = 0 \Rightarrow S_\alpha = 0$};
\end{scope}

\begin{axis}[
    f4p,
    at={(12.34cm, 0.80cm)},
    anchor=south west,
    scale only axis,
    width=4.68cm,
    height=1.12cm,
    xmin=0, xmax=1,
    ymin=0, ymax=4.4,
    xtick={0, 0.333333, 0.5, 0.666667, 0.833333, 1.0},
    xticklabels={$0$, $1/2$, $1$, $2$, $5$, $\infty$},
    ytick={0, 1, 2, 3, 4},
    xlabel={R\'enyi order $\alpha$},
    ylabel={Bound $/ (\beta \cdot J)$},
    xlabel style={yshift=3.5pt},
    ylabel style={yshift=-2pt},
    title={(c) R\'enyi-order bounds on Example~1},
    title style={yshift=0.5pt},
]
    \fill[black!5] (axis cs:0, 0) rectangle (axis cs:0.333333, 4.4);
    \draw[fblack, densely dashed, line width=0.9pt] (axis cs:0.333333, 0) -- (axis cs:0.333333, 4.4);

    \addplot[fblue, line width=1.4pt, domain=0.333333:1.0, samples=2] {2};

    \addplot[fred, line width=1.4pt, domain=1.294:12, samples=120, variable=\a] ({\a/(1+\a)}, {\a/(\a-1)});
    \addplot[fred, line width=1.4pt, domain=12:400, samples=40, variable=\a, forget plot] ({\a/(1+\a)}, {\a/(\a-1)});

    \draw[fred, densely dotted, line width=0.9pt] (axis cs:0.52, 1) -- (axis cs:1.0, 1);

    \addplot[only marks, mark=*, mark size=2.2pt, mark options={fill=fgold, draw=fblack, line width=0.65pt}, forget plot] coordinates {(0.666667, 2)};

    \node[font=\tiny, text=fgraydk, align=center] at (axis cs:0.167, 1.95) {No $\lambda_{\bm{H}}$-only\\[-0.3pt]bound (Cor.~3)};
    \node[font=\tiny, text=fblack, anchor=east] at (axis cs:0.315, 3.85) {$\alpha{=}1/2$};
    \node[font=\tiny, text=fblue, anchor=south west] at (axis cs:0.355, 2.08) {Corollary~1};
    \node[font=\tiny, text=fred, anchor=west] at (axis cs:0.59, 3.92) {Thm.~2 (spectral)};
    \node[font=\tiny, text=fblack, align=right, anchor=east] (tn) at (axis cs:0.99, 2.85) {Crossover $\alpha{=}2$};
    \draw[->, fblack, line width=0.55pt] (tn.south west) -- (axis cs:0.680, 2.08);
    \node[font=\tiny, text=fred, anchor=base east, inner sep=0.5pt] at (axis cs:0.99, 0.25) {Asymptote $1$ at $\alpha{=}\infty$};
\end{axis}
\end{tikzpicture}

%% file: figures/tikz/fig2_bounds.tex
\begin{tikzpicture}
\begin{groupplot}[
    group style={
        group size=3 by 1,
        horizontal sep=1.22cm,
    },
    f4p,
    scale only axis,
    width=4.72cm,
    height=1.10cm,
    xlabel style={yshift=2pt},
    ylabel style={yshift=-2pt},
    title style={yshift=0pt},
]
\nextgroupplot[
    xmin=0, xmax=3.0,
    ymin=0, ymax=4.6,
    ytick={0, 1, 2, 3, 4},
    xlabel={Coupling $\beta \cdot \eta$},
    ylabel={Entropy, bound},
    title={(a) Two-qubit Ising ($C_\beta$ tighter, $\alpha{=}\infty$)},
    legend pos=north west,
    legend style={xshift=1pt, yshift=1pt, font=\tiny, row sep=-2.0pt, inner sep=1.0pt},
    legend image post style={scale=0.68},
]
    \addplot[name path=a_cbeta, fblue, solid, line width=1.35pt] table[x=be, y=cbeta_xx, col sep=comma] {figures/data/fig2_ab.csv};
    \addlegendentry{Theorem~1 ($C_\beta$)}
    \addplot[name path=a_spec, fred, dashed, line width=1.25pt] table[x=be, y=spec, col sep=comma] {figures/data/fig2_ab.csv};
    \addlegendentry{Thm.~2 spectral ($\beta \cdot \eta$)}
    \addplot[fblack, densely dotted, line width=1.25pt] table[x=be, y=sinf_xx, col sep=comma] {figures/data/fig2_ab.csv};
    \addlegendentry{Exact $S_\infty$}
    \addplot[fbluelt, fill opacity=0.15, forget plot] fill between[of=a_cbeta and a_spec];

\nextgroupplot[
    xmin=0, xmax=3.0,
    ymin=0, ymax=6.8,
    ytick={0, 2, 4, 6},
    xlabel={Coupling $\beta \cdot \eta$},
    ylabel={Entropy, bound},
    title={(b) Two-qubit Swap (spectral tighter, $\alpha{=}\infty$)},
    legend pos=north west,
    legend style={xshift=1pt, yshift=1pt, font=\tiny, row sep=-2.0pt, inner sep=1.0pt},
    legend image post style={scale=0.68},
]
    \addplot[name path=b_cbeta, fblue, solid, line width=1.35pt] table[x=be, y=cbeta_swap, col sep=comma] {figures/data/fig2_ab.csv};
    \addlegendentry{Theorem~1 ($C_\beta$)}
    \addplot[name path=b_spec, fred, dashed, line width=1.25pt] table[x=be, y=spec, col sep=comma] {figures/data/fig2_ab.csv};
    \addlegendentry{Thm.~2 spectral ($\beta \cdot \eta$)}
    \addplot[fblack, densely dotted, line width=1.25pt] table[x=be, y=sinf_swap, col sep=comma] {figures/data/fig2_ab.csv};
    \addlegendentry{Exact $S_\infty$}
    \addplot[fredbg, fill opacity=0.70, forget plot] fill between[of=b_spec and b_cbeta];

\nextgroupplot[
    xmin=0, xmax=152,
    ymin=0, ymax=52.0,
    xtick={0, 50, 100, 150},
    ytick={0, 20, 40},
    xlabel={Number of qubit pairs $N$},
    ylabel={R\'enyi entropy $S_\alpha$},
    title={(c) Sharp $\alpha = 1/2$ threshold ($\beta \cdot \eta = 2$)},
    legend columns=2,
    legend pos=north west,
    legend style={xshift=-1pt, yshift=2pt, column sep=3pt, row sep=-2.3pt, inner sep=0.6pt, font=\tiny},
    legend image post style={scale=0.62},
]
    \addplot[fred, solid, line width=1.35pt] table[x=N, y=a025, col sep=comma] {figures/data/fig2_c.csv};
    \addlegendentry{$\alpha = 0.25$}
    \addplot[fredlt, dashdotted, line width=1.35pt] table[x=N, y=a035, col sep=comma] {figures/data/fig2_c.csv};
    \addlegendentry{$\alpha = 0.35$}
    \addplot[fblue, solid, line width=1.35pt] table[x=N, y=a050, col sep=comma] {figures/data/fig2_c.csv};
    \addlegendentry{$\alpha = 1/2$}
    \addplot[fgreen, dashed, line width=1.45pt] table[x=N, y=a100, col sep=comma] {figures/data/fig2_c.csv};
    \addlegendentry{$\alpha = 1$}
    \addplot[only marks, mark=o, mark size=2.0pt, mark options={draw=fblue, fill=none, line width=0.95pt}] table[x=N, y=cbeta, col sep=comma] {figures/data/fig2_c_markers.csv};
    \addlegendentry{Thm.~1 ($C_\beta{=}S_{1/2}$, $\bm{H}_N$)}
    \draw[fgraymid, densely dotted, line width=0.9pt] (axis cs:0, 2) -- (axis cs:152, 2);
\end{groupplot}
\end{tikzpicture}

%% file: figures/generated/tab3_main_isit.tex
\begin{table*}[t]
\centering
\scriptsize
\caption{Exact R\'enyi entropies and bounds at $n = 12$, $\beta = 0.8$ (nats, ceiling $12\ln 2 \approx 8.32$).}
\label{tab:isit_exp_main}
\renewcommand{\arraystretch}{0.71}
\setlength{\tabcolsep}{1.1pt}
\begin{tabular*}{0.99\textwidth}{@{\extracolsep{\fill}}lccccccccc@{}}
\toprule
Model ($n = 12,\ \beta = 0.8$) & Exact $S_{1/2}$ & Basis (\cref{cor:isit_area}) & $\widehat{C}_\beta$ (\cref{thm:isit_entropic}) & $\widehat{C}_\beta / S_{1/2}$ & Exact $S_\infty$ & Wolf State & Wolf Op. & $\widehat{B}_{\mathrm{hyb}}(\infty)$ & $\widehat{B}_{\mathrm{aff}}(\infty)$ \\
\midrule
1D Critical TFIM~\cite{Sachdev2011} & $0.4803$ & $4.000$ & $\mathbf{0.5795}$ & $1.207$ & $0.0954$ & $0.4152$ & $1.600$ & $0.2205$ & $\mathbf{0.2076}$ \\
1D Chaotic XYZ+Field & $1.0623$ & $9.200$ & $\mathbf{1.4167}$ & $1.334$ & $0.2076$ & $0.9176$ & $3.680$ & $0.4591$ & $\mathbf{0.4588}$ \\
2D Heisenberg Ladder ($2 \times 6$) & $1.7094$ & $14.400$ & $\mathbf{2.3215}$ & $1.358$ & $0.2435$ & $1.1643$ & $5.760$ & $\mathbf{0.5607}$ & $0.5822$ \\
2D Heisenberg Grid ($3 \times 4$) & $2.4761$ & $21.600$ & $\mathbf{3.5105}$ & $1.418$ & $0.3446$ & $1.6727$ & $8.640$ & $\mathbf{0.8121}$ & $0.8363$ \\
1D Rydberg Array~\cite{Bernien2017} & $0.2469$ & $2.000$ & $\mathbf{0.3727}$ & $1.509$ & $0.0186$ & $0.0767$ & $0.800$ & $0.0421$ & $\mathbf{0.0384}$ \\
3-Local Cluster-Ising~\cite{BriegelRaussendorf2001} & $0.8754$ & $7.800$ & $\mathbf{0.9213}$ & $1.052$ & $0.1800$ & $0.7247$ & $2.621$ & $0.3889$ & $\mathbf{0.3624}$ \\
1D Long-Range Dipolar ($1/r^3$) & $0.5835$ & $6.083$ & $\mathbf{0.8658}$ & $1.484$ & $0.1500$ & $0.6436$ & $2.433$ & $0.3507$ & $\mathbf{0.3218}$ \\
Disordered Heisenberg ($30$ samples)~\cite{NandkishoreHuse2015} & $0.6986$ & $6.400$ & $\mathbf{1.0634}$ & $1.484$ & $0.0728$ & $0.3466$ & $2.560$ & $0.2050$ & $\mathbf{0.1733}$ \\
Weighted Tree ($30$ samples) & $0.4676$ & $3.955$ & $\mathbf{0.6693}$ & $1.408$ & $0.0418$ & $0.1895$ & $1.582$ & $0.1162$ & $\mathbf{0.0947}$ \\
Random 3-Regular ($30$ samples)~\cite{HooryLinialWigderson2006} & $1.8516$ & $17.057$ & $\mathbf{2.8320}$ & $1.549$ & $0.2043$ & $0.9215$ & $5.883$ & $0.5484$ & $\mathbf{0.4607}$ \\
\bottomrule
\end{tabular*}
\end{table*}

%% file: figures/tikz/fig3_exp_main.tex
\input{figures/data/fig3_b_params.tex}
\begin{tikzpicture}
\begin{groupplot}[
    group style={
        group size=3 by 1,
        horizontal sep=1.34cm,
    },
    f4p,
    scale only axis,
    width=4.50cm,
    height=1.08cm,
    xlabel style={yshift=3.5pt},
    ylabel style={yshift=-2pt},
    title style={yshift=-1pt},
]
\nextgroupplot[
    xmin=2, xmax=66,
    ymin=0, ymax=3.4,
    xtick={4, 16, 32, 48, 64},
    ytick={0, 1, 2, 3},
    xlabel={Number of qubits $n$},
    ylabel={Entropy, bound},
    title={(a) MPO scaling to $n{=}64$ at $\beta{=}1.0$},
    legend to name=fig3aleg,
    legend columns=8,
    legend style={draw=fgraymid!45, fill=fbluebg!25, rounded corners=1.5pt, inner xsep=3pt, inner ysep=1.2pt, column sep=3.2pt, font=\tiny},
    legend image post style={scale=0.58},
]
    \addplot[fgraymid, densely dotted, line width=1.1pt, domain=2:4.9, samples=2, forget plot] {x*ln(2)};
    \addplot[fred, solid, line width=1.15pt, mark=diamond*, mark size=1.35pt, mark options={fill=fred}, forget plot] table[x=n, y=cbeta, col sep=comma] {figures/data/fig3_a_ladder.csv};
    \addplot[fred, dashed, line width=1.0pt, mark=diamond*, mark size=1.2pt, mark options={fill=white, draw=fred, line width=0.65pt}, forget plot] table[x=n, y=exact, col sep=comma] {figures/data/fig3_a_ladder.csv};
    \addplot[fviolet, solid, line width=1.15pt, mark=square*, mark size=1.2pt, mark options={fill=fviolet}, forget plot] table[x=n, y=cbeta, col sep=comma] {figures/data/fig3_a_xyz.csv};
    \addplot[fviolet, dashed, line width=1.0pt, mark=square*, mark size=1.1pt, mark options={fill=white, draw=fviolet, line width=0.65pt}, forget plot] table[x=n, y=exact, col sep=comma] {figures/data/fig3_a_xyz.csv};
    \addplot[fgreendk, solid, line width=1.15pt, mark=triangle*, mark size=1.35pt, mark options={fill=fgreendk}, forget plot] table[x=n, y=cbeta, col sep=comma] {figures/data/fig3_a_cluster.csv};
    \addplot[fgreendk, dashed, line width=1.0pt, mark=triangle*, mark size=1.2pt, mark options={fill=white, draw=fgreendk, line width=0.65pt}, forget plot] table[x=n, y=exact, col sep=comma] {figures/data/fig3_a_cluster.csv};
    \addplot[fblue, solid, line width=1.15pt, mark=*, mark size=1.25pt, mark options={fill=fblue}, forget plot] table[x=n, y=cbeta, col sep=comma] {figures/data/fig3_a_tfim.csv};
    \addplot[fblue, dashed, line width=1.0pt, mark=*, mark size=1.15pt, mark options={fill=white, draw=fblue, line width=0.65pt}, forget plot] table[x=n, y=exact, col sep=comma] {figures/data/fig3_a_tfim.csv};
    \addplot[isitwarm, solid, line width=1.15pt, mark=triangle*, mark size=1.35pt, mark options={rotate=180, fill=isitwarm}, forget plot] table[x=n, y=cbeta, col sep=comma] {figures/data/fig3_a_ryd.csv};
    \addplot[isitwarm, dashed, line width=1.0pt, mark=triangle*, mark size=1.2pt, mark options={rotate=180, fill=white, draw=isitwarm, line width=0.65pt}, forget plot] table[x=n, y=exact, col sep=comma] {figures/data/fig3_a_ryd.csv};
    \addlegendimage{fred, solid, line width=1.15pt, mark=diamond*, mark size=1.3pt, mark options={fill=fred}}
    \addlegendentry{2D Ladder}
    \addlegendimage{fviolet, solid, line width=1.15pt, mark=square*, mark size=1.15pt, mark options={fill=fviolet}}
    \addlegendentry{1D XYZ}
    \addlegendimage{fgreendk, solid, line width=1.15pt, mark=triangle*, mark size=1.3pt, mark options={fill=fgreendk}}
    \addlegendentry{Cluster}
    \addlegendimage{fblue, solid, line width=1.15pt, mark=*, mark size=1.2pt, mark options={fill=fblue}}
    \addlegendentry{1D TFIM}
    \addlegendimage{isitwarm, solid, line width=1.15pt, mark=triangle*, mark size=1.3pt, mark options={rotate=180, fill=isitwarm}}
    \addlegendentry{1D Rydberg}
    \addlegendimage{fblack, solid, line width=1.1pt}
    \addlegendentry{Solid: $\widehat{C}_\beta^{\mathrm{MPO}}$}
    \addlegendimage{fblack, dashed, line width=1.0pt}
    \addlegendentry{Dashed: $\widehat{S}_{1/2}^{\mathrm{MPO}}$}
    \addlegendimage{fgraymid, densely dotted, line width=1.1pt}
    \addlegendentry{Dotted: Volume}

\nextgroupplot[
    xmode=log,
    xmin=0.045, xmax=5.5,
    ymin=0.6, ymax=12.8,
    xtick={0.1, 0.5, 1, 2, 5},
    xticklabels={$0.1$, $0.5$, $1$, $2$, $5$},
    ytick={1, 4, 8, 12},
    xlabel={Inverse temperature $\beta$},
    ylabel={Ratio $\widehat{C}_\beta / S_{1/2}$},
    title={(b) Temperature sweep ($n{=}10$)},
    legend pos=north west,
    legend columns=2,
    legend style={xshift=1pt, yshift=2pt, column sep=2.5pt, row sep=-2.0pt, inner sep=0.6pt, font=\tiny, fill=white, fill opacity=0.92, text opacity=1},
    legend image post style={scale=0.50},
]
    \draw[fblack, densely dotted, line width=0.85pt] (axis cs:0.045, 1.0) -- (axis cs:5.5, 1.0);
    \node[font=\tiny, text=fgraydk, anchor=south east, inner sep=0.4pt] at (axis cs:5.3, 1.04) {exact};
    \addplot[fblue, solid, line width=1.25pt, mark=*, mark size=1.15pt, mark repeat=3, mark options={fill=fblue}] table[x=beta, y=TFIM_ratio, col sep=comma] {figures/data/fig3_b_temp.csv};
    \addlegendentry{1D TFIM}
    \addplot[fviolet, solid, line width=1.25pt, mark=square*, mark size=1.15pt, mark repeat=3, mark options={fill=fviolet}] table[x=beta, y=XYZ_Field_ratio, col sep=comma] {figures/data/fig3_b_temp.csv};
    \addlegendentry{1D XYZ}
    \addplot[fred, solid, line width=1.25pt, mark=diamond*, mark size=1.3pt, mark repeat=3, mark options={fill=fred}] table[x=beta, y=Ladder_2D_ratio, col sep=comma] {figures/data/fig3_b_temp.csv};
    \addlegendentry{2D Ladder}
    \addplot[fblack, dashdotted, line width=1.15pt, mark=pentagon*, mark size=1.2pt, mark repeat=3, mark options={fill=fblack}] table[x=beta, y=Dipolar_1r3_ratio, col sep=comma] {figures/data/fig3_b_temp.csv};
    \addlegendentry{Dipolar $1/r^3$}

\nextgroupplot[
    xmode=log,
    ymode=log,
    xmin=0.06, xmax=5.8,
    ymin=0.015, ymax=8500,
    ytick={0.1, 1, 10, 100, 1000},
    xlabel={Exact R\'enyi entropy $S_{1/2}$},
    ylabel={Upper bound},
    title={(c) $500$ random graphs ($n{=}10$, $0$ violations)},
    legend pos=north west,
    legend style={xshift=1pt, yshift=1pt, row sep=-1.6pt, inner sep=1.0pt, font=\tiny},
]
    \addplot[only marks, mark=*, mark size=0.65pt, color=fgraymid, opacity=0.38, mark options={fill=fgraymid, draw=none}] table[x=exact, y=basis, col sep=comma] {figures/data/fig3_c.csv};
    \addlegendentry{Basis, Cor.~2}
    \addplot[only marks, mark=*, mark size=0.68pt, color=fblue, opacity=0.65, mark options={fill=fblue, draw=none}] table[x=exact, y=ours, col sep=comma] {figures/data/fig3_c.csv};
    \addlegendentry{Evaluated $\widehat{C}_\beta$, Thm.~1}
    \addplot[fblack, solid, line width=1.0pt, domain=0.08:3.7, samples=2, forget plot] {x};
    \node[font=\tiny, text=fblack, anchor=west, inner sep=0.3pt] at (axis cs:3.75, 3.75) {$y{=}x$};
    \node[font=\tiny, text=fblack, anchor=south east, align=right, fill=white, fill opacity=0.90, text opacity=1, inner sep=0.4pt] at (axis cs:5.55, 0.020) {Med.\ $\widehat{C}_\beta$ $1.82{\times}$, Basis $11.06{\times}$};
\end{groupplot}
\path (group c1r1.north west) -- (group c3r1.north east) node[midway, anchor=south, yshift=13pt] {\pgfplotslegendfromname{fig3aleg}};
\end{tikzpicture}

%% file: figures/generated/tab_wolf_comparison.tex
\begin{table*}[t]
\centering
\scriptsize
\caption{Complete $\alpha = \infty$ comparison against both Wolf \emph{et al.}~\cite[Eq.~(3)]{WolfVerstraeteHastingsCirac2008} bounds (means unless marked median).}
\label{tab:isit_wolf_comparison}
\renewcommand{\arraystretch}{0.79}
\setlength{\tabcolsep}{1.1pt}
\begin{tabular*}{\textwidth}{@{\extracolsep{\fill}}lccccccccc@{}}
\toprule
Model / Ensemble & Exact $S_\infty$ & Exact $I(L{:}R)$ & Wolf State & Wolf Op. & $\widehat{C}_\beta$ & $\widehat{D}_\beta$ & $\widehat{B}_{\mathrm{spec}}(\infty)$ & $\widehat{B}_{\mathrm{hyb}}(\infty)$ & $\widehat{B}_{\mathrm{aff}}(\infty)$ \\
\midrule
\multicolumn{10}{l}{\emph{$n = 12$, $\beta = 0.8$ (ten benchmark models, $97$ instances)}} \\
1D Critical TFIM & $0.0954$ & $0.1863$ & $0.4152$ & $1.600$ & $0.5795$ & $0.2205$ & $0.8000$ & $0.2205$ & $\mathbf{0.2076}$ \\
1D Chaotic XYZ+Field & $0.2076$ & $0.4308$ & $0.9176$ & $3.680$ & $1.4167$ & $0.4591$ & $1.4400$ & $0.4591$ & $\mathbf{0.4588}$ \\
2D Heisenberg Ladder ($2 \times 6$) & $0.2435$ & $0.5745$ & $1.1643$ & $5.760$ & $2.3215$ & $0.5607$ & $1.9200$ & $\mathbf{0.5607}$ & $0.5822$ \\
2D Heisenberg Grid ($3 \times 4$) & $0.3446$ & $0.8141$ & $1.6727$ & $8.640$ & $3.5105$ & $0.8121$ & $2.8800$ & $\mathbf{0.8121}$ & $0.8363$ \\
1D Rydberg Array & $0.0186$ & $0.0375$ & $0.0767$ & $0.800$ & $0.3727$ & $0.0421$ & $0.4000$ & $0.0421$ & $\mathbf{0.0384}$ \\
3-Local Cluster-Ising & $0.1800$ & $0.3333$ & $0.7247$ & $2.621$ & $0.9213$ & $0.3889$ & $1.3103$ & $0.3889$ & $\mathbf{0.3624}$ \\
1D Long-Range Dipolar ($1/r^3$) & $0.1500$ & $0.2719$ & $0.6436$ & $2.433$ & $0.8658$ & $0.3507$ & $1.2165$ & $0.3507$ & $\mathbf{0.3218}$ \\
Disordered Heisenberg ($30$) & $0.0728$ & $0.1741$ & $0.3466$ & $2.560$ & $1.0634$ & $0.2050$ & $0.8800$ & $0.2050$ & $\mathbf{0.1733}$ \\
Weighted Tree ($30$) & $0.0418$ & $0.0896$ & $0.1895$ & $1.582$ & $0.6693$ & $0.1162$ & $0.6856$ & $0.1162$ & $\mathbf{0.0947}$ \\
Random 3-Regular ($30$) & $0.2043$ & $0.4248$ & $0.9215$ & $5.883$ & $2.8320$ & $0.5484$ & $2.7065$ & $0.5484$ & $\mathbf{0.4607}$ \\
\midrule
\multicolumn{10}{l}{\emph{$n = 12$, $\beta = 1.5$ (ten benchmark models, $97$ instances)}} \\
1D Critical TFIM & $0.1752$ & $0.3306$ & $0.9055$ & $3.000$ & $0.9992$ & $0.5008$ & $1.5000$ & $0.5008$ & $\mathbf{0.4528}$ \\
1D Chaotic XYZ+Field & $0.3869$ & $0.7511$ & $2.0366$ & $6.900$ & $2.4861$ & $1.0397$ & $2.7000$ & $1.0397$ & $\mathbf{1.0183}$ \\
2D Heisenberg Ladder ($2 \times 6$) & $0.3678$ & $0.9921$ & $2.5299$ & $10.800$ & $4.1681$ & $1.2332$ & $3.6000$ & $\mathbf{1.2332}$ & $1.2649$ \\
2D Heisenberg Grid ($3 \times 4$) & $0.4982$ & $1.2840$ & $3.3994$ & $16.200$ & $6.4110$ & $1.6903$ & $5.4000$ & $\mathbf{1.6903}$ & $1.6997$ \\
1D Rydberg Array & $0.0426$ & $0.0880$ & $0.1892$ & $1.500$ & $0.6920$ & $0.1145$ & $0.7500$ & $0.1145$ & $\mathbf{0.0946}$ \\
3-Local Cluster-Ising & $0.4328$ & $0.7065$ & $1.8258$ & $4.914$ & $1.3708$ & $1.0860$ & $2.4568$ & $1.0860$ & $\mathbf{0.9129}$ \\
1D Long-Range Dipolar ($1/r^3$) & $0.3214$ & $0.4932$ & $1.5849$ & $4.562$ & $1.3376$ & $0.9434$ & $2.2810$ & $0.9434$ & $\mathbf{0.7925}$ \\
Disordered Heisenberg ($30$) & $0.1183$ & $0.3021$ & $0.7286$ & $4.800$ & $1.9200$ & $0.4535$ & $1.6500$ & $0.4535$ & $\mathbf{0.3643}$ \\
Weighted Tree ($30$) & $0.0583$ & $0.1451$ & $0.3450$ & $2.966$ & $1.1868$ & $0.2649$ & $1.2855$ & $0.2649$ & $\mathbf{0.1725}$ \\
Random 3-Regular ($30$) & $0.3036$ & $0.6885$ & $1.7748$ & $11.030$ & $5.0254$ & $1.2841$ & $5.0748$ & $1.2841$ & $\mathbf{0.8874}$ \\
\midrule
$500$ Random Graphs ($n = 10$, mean) & $0.1640$ & $0.3423$ & $0.8852$ & $5.421$ & $2.8818$ & $0.6367$ & $2.4733$ & $0.6366$ & $\mathbf{0.4426}$ \\
$500$ Random Graphs (median ratio to $S_\infty$) & $1.000$ & $2.101$ & $4.811$ & $40.317$ & $19.633$ & $3.111$ & $18.050$ & $3.111$ & $\mathbf{2.405}$ \\
\bottomrule
\end{tabular*}
\end{table*}

%% file: figures/generated/tab5_ablation.tex
\begin{table*}[t]
\centering
\scriptsize
\caption{Ablation at $n = 12$ and $\beta = 1.0$ against exact $S_{1/2}$ ($30$-sample means and median per-sample ratios).}
\label{tab:isit_exp_ablation}
\renewcommand{\arraystretch}{0.83}
\setlength{\tabcolsep}{2.2pt}
\begin{tabular*}{\textwidth}{@{\extracolsep{\fill}}lccccccc@{}}
\toprule
Model ($n = 12,\ \beta = 1.0$) & Exact $S_{1/2}$ & Traceless Basis & Unrefined Corollary~1 & Traceless Norm & Scalable $\widehat{B}_{Z\text{-free}}$ & $\widehat{C}_\beta$ (\cref{thm:isit_entropic}) & Median Ratio \\
\midrule
1D Critical TFIM~\cite{Sachdev2011} & $0.5359$ & $5.000$ & $2.0000$ & $2.0000$ & $1.0000$ & $\mathbf{0.6985}$ & $1.304$ \\
1D Chaotic XYZ+Field & $1.1748$ & $11.500$ & $4.6000$ & $4.6000$ & $2.3498$ & $\mathbf{1.7257}$ & $1.469$ \\
2D Heisenberg Ladder ($2 \times 6$) & $1.8480$ & $18.000$ & $7.2000$ & $7.2000$ & $3.6022$ & $\mathbf{2.8398}$ & $1.537$ \\
2D Heisenberg Grid ($3 \times 4$) & $2.6505$ & $27.000$ & $10.8000$ & $10.8000$ & $5.4024$ & $\mathbf{4.3154}$ & $1.628$ \\
1D Rydberg Array~\cite{Bernien2017} & $0.2868$ & $2.500$ & $4.0000$ & $1.0000$ & $0.5245$ & $\mathbf{0.4631}$ & $1.615$ \\
3-Local Cluster-Ising~\cite{BriegelRaussendorf2001} & $0.9877$ & $9.750$ & $3.5878$ & $3.2757$ & $1.6378$ & $\mathbf{1.0674}$ & $1.081$ \\
1D Long-Range Dipolar ($1/r^3$) & $0.6490$ & $7.603$ & $3.0413$ & $3.0413$ & $1.5206$ & $\mathbf{1.0092}$ & $1.555$ \\
Disordered Heisenberg ($30$ samples)~\cite{NandkishoreHuse2015} & $0.7457$ & $8.000$ & $3.2000$ & $3.2000$ & $1.5848$ & $\mathbf{1.3070}$ & $1.704$ \\
Weighted Tree ($30$ samples) & $0.5061$ & $4.944$ & $1.9776$ & $1.9776$ & $0.9775$ & $\mathbf{0.8184}$ & $1.596$ \\
Random 3-Regular ($30$ samples)~\cite{HooryLinialWigderson2006} & $2.0011$ & $21.322$ & $7.9410$ & $7.9410$ & $4.2170$ & $\mathbf{3.4589}$ & $1.742$ \\
\bottomrule
\end{tabular*}
\end{table*}

%% file: figures/generated/tab6_supp.tex
\begin{table*}[t]
\centering
\scriptsize
\caption{Evaluated bounds at $n = 12$ and $\beta = 1.5$, numerical MPO estimates at $\beta = 1.0$ ($n \leq 12$ ED errors), and \cref{prop:isit_spec_sharp} checks.}
\label{tab:isit_exp_supp}
\renewcommand{\arraystretch}{0.80}
\setlength{\tabcolsep}{1.0pt}
\begin{tabular*}{\textwidth}{@{\extracolsep{\fill}}lccccccccc@{}}
\toprule
Model ($n = 12,\ \beta = 1.5$) & Exact $S_{1/2}$ & Basis & $\widehat{C}_\beta$ & Median Ratio & Max Ratio & Exact $S_\infty$ & Wolf State & Wolf Op. & $\widehat{B}_{\mathrm{hyb}}(\infty)$ \\
\midrule
1D Critical TFIM~\cite{Sachdev2011} & $0.6361$ & $7.500$ & $\mathbf{0.9992}$ & $1.571$ & $1.571$ & $0.1752$ & $0.9055$ & $3.000$ & $\mathbf{0.5008}$ \\
1D Chaotic XYZ+Field & $1.3774$ & $17.250$ & $\mathbf{2.4861}$ & $1.805$ & $1.805$ & $0.3869$ & $2.0366$ & $6.900$ & $\mathbf{1.0397}$ \\
2D Heisenberg Ladder ($2 \times 6$) & $2.0389$ & $27.000$ & $\mathbf{4.1681}$ & $2.044$ & $2.044$ & $0.3678$ & $2.5299$ & $10.800$ & $\mathbf{1.2332}$ \\
2D Heisenberg Grid ($3 \times 4$) & $2.8906$ & $40.500$ & $\mathbf{6.4110}$ & $2.218$ & $2.218$ & $0.4982$ & $3.3994$ & $16.200$ & $\mathbf{1.6903}$ \\
1D Rydberg Array~\cite{Bernien2017} & $0.3628$ & $3.750$ & $\mathbf{0.6920}$ & $1.907$ & $1.907$ & $0.0426$ & $0.1892$ & $1.500$ & $\mathbf{0.1145}$ \\
3-Local Cluster-Ising~\cite{BriegelRaussendorf2001} & $1.1725$ & $14.625$ & $\mathbf{1.3708}$ & $1.169$ & $1.169$ & $0.4328$ & $1.8258$ & $4.914$ & $\mathbf{1.0860}$ \\
1D Long-Range Dipolar ($1/r^3$) & $0.7477$ & $11.405$ & $\mathbf{1.3376}$ & $1.789$ & $1.789$ & $0.3214$ & $1.5849$ & $4.562$ & $\mathbf{0.9434}$ \\
Disordered Heisenberg ($30$ samples)~\cite{NandkishoreHuse2015} & $0.8025$ & $12.000$ & $\mathbf{1.9200}$ & $2.326$ & $5.913$ & $0.1183$ & $0.7286$ & $4.800$ & $\mathbf{0.4535}$ \\
Weighted Tree ($30$ samples) & $0.5490$ & $7.416$ & $\mathbf{1.1868}$ & $2.119$ & $4.261$ & $0.0583$ & $0.3450$ & $2.966$ & $\mathbf{0.2649}$ \\
Random 3-Regular ($30$ samples)~\cite{HooryLinialWigderson2006} & $2.1599$ & $31.983$ & $\mathbf{5.0254}$ & $2.320$ & $2.915$ & $0.3036$ & $1.7748$ & $11.030$ & $\mathbf{1.2841}$ \\
\midrule
MPO Model ($\beta = 1.0$) & Range of $n$ & $\widehat{S}_{1/2}^{\mathrm{MPO}}$ & $\widehat{C}_\beta^{\mathrm{MPO}}$ & $\widehat{B}_{Z\text{-free}}^{\mathrm{MPO}}$ & $\chi_{\mathrm{b}}$ & Time (s) & Max $\lvert\Delta S_{1/2}\rvert$ & Max $\lvert\Delta C_\beta\rvert$ & Max $\lvert\Delta Z_{\mathrm{free}}\rvert$ \\
\midrule
1D Critical TFIM & $4$--$64$ & $0.5359$ & $0.6985$ & $1.0000$ & $13$ & $3.57$ & $1.01 \times 10^{-7}$ & $3.40 \times 10^{-8}$ & $0$ \\
1D Chaotic XYZ+Field & $4$--$64$ & $1.1713$ & $1.7395$ & $2.3578$ & $96$ & $175.18$ & $1.30 \times 10^{-6}$ & $4.81 \times 10^{-7}$ & $6.78 \times 10^{-9}$ \\
1D Rydberg Array & $6$--$64$ & $0.2868$ & $0.4631$ & $0.5245$ & $15$ & $16.86$ & $1.18 \times 10^{-7}$ & $3.62 \times 10^{-9}$ & $3.19 \times 10^{-11}$ \\
3-Local Cluster-Ising & $6$--$64$ & $0.9877$ & $1.0674$ & $1.6378$ & $45$ & $104.11$ & $3.12 \times 10^{-7}$ & $3.07 \times 10^{-9}$ & $0$ \\
2D Heisenberg Ladder & $4$--$24$ & $1.8414$ & $2.8469$ & $3.6020$ & $128$ & $795.74$ & $2.68 \times 10^{-3}$ & $1.24 \times 10^{-5}$ & $1.56 \times 10^{-10}$ \\
\midrule
\cref{prop:isit_spec_sharp} ($N$) & $d_N = 2^N$ & $\beta \cdot \eta$ & $\lvert\Delta p_1\rvert$ & Exact $S_\infty$ & $C_\beta$ & $B_{\mathrm{spec}}$ & Lower Bound & $S_\infty / B_{\mathrm{spec}}$ & $C_\beta / B_{\mathrm{spec}}$ \\
\midrule
$1$ & $2$ & $2.7726$ & $1.11 \times 10^{-16}$ & $0.4389$ & $1.2144$ & $1.3863$ & $0.0000$ & $0.3166$ & $0.8760$ \\
$2$ & $4$ & $5.5452$ & $0$ & $1.5067$ & $2.7156$ & $2.7726$ & $1.3863$ & $0.5434$ & $0.9795$ \\
$3$ & $8$ & $8.3178$ & $4.16 \times 10^{-17}$ & $2.8035$ & $4.1436$ & $4.1589$ & $2.7726$ & $0.6741$ & $0.9963$ \\
$4$ & $16$ & $11.0904$ & $1.73 \times 10^{-18}$ & $4.1667$ & $5.5413$ & $5.5452$ & $4.1589$ & $0.7514$ & $0.9993$ \\
$5$ & $32$ & $13.8629$ & $2.60 \times 10^{-18}$ & $5.5471$ & $6.9305$ & $6.9315$ & $5.5452$ & $0.8003$ & $0.9999$ \\
\bottomrule
\end{tabular*}
\end{table*}

%% file: figures/generated/tab_mpo_convergence.tex
\begin{table*}[t]
\centering
\scriptsize
\caption{MPO convergence across step length $\Delta\tau$, bond dimension $\chi_{\max}$, and SVD threshold $\varepsilon_{\mathrm{SVD}}$ at $\beta = 1.0$.}
\label{tab:isit_mpo_convergence}
\renewcommand{\arraystretch}{0.78}
\setlength{\tabcolsep}{1.8pt}
\begin{tabular*}{\textwidth}{@{\extracolsep{\fill}}lcccccccc@{}}
\toprule
Sweep / Model & $n$ & $\Delta\tau$ (nominal) & $\chi_{\max}$ & $\varepsilon_{\mathrm{SVD}}$ & Reference & $\lvert\Delta \widehat{S}_{1/2}^{\mathrm{MPO}}\rvert$ & $\lvert\Delta \widehat{C}_\beta^{\mathrm{MPO}}\rvert$ & $\lvert\Delta \widehat{B}_{Z\text{-free}}^{\mathrm{MPO}}\rvert$ \\
\midrule
\multicolumn{9}{l}{\emph{Step length $\Delta\tau$}} \\
1D XYZ & $12$ & $0.08$ & $192$ & $1.00 \times 10^{-11}$ & Exact ED & $1.18 \times 10^{-5}$ & $5.89 \times 10^{-6}$ & $1.42 \times 10^{-8}$ \\
1D XYZ & $12$ & $0.04$ & $192$ & $1.00 \times 10^{-11}$ & Exact ED & $1.01 \times 10^{-6}$ & $4.89 \times 10^{-7}$ & $1.20 \times 10^{-9}$ \\
1D XYZ & $12$ & $0.02$ & $192$ & $1.00 \times 10^{-11}$ & Exact ED & $7.85 \times 10^{-8}$ & $3.54 \times 10^{-8}$ & $1.03 \times 10^{-10}$ \\
1D XYZ & $12$ & $0.01$ & $192$ & $1.00 \times 10^{-11}$ & Exact ED & $1.37 \times 10^{-8}$ & $1.86 \times 10^{-9}$ & $3.77 \times 10^{-11}$ \\
Cluster & $12$ & $0.08$ & $192$ & $1.00 \times 10^{-11}$ & Exact ED & $2.71 \times 10^{-7}$ & $5.48 \times 10^{-8}$ & $0$ \\
Cluster & $12$ & $0.04$ & $192$ & $1.00 \times 10^{-11}$ & Exact ED & $2.61 \times 10^{-8}$ & $4.44 \times 10^{-9}$ & $0$ \\
Cluster & $12$ & $0.02$ & $192$ & $1.00 \times 10^{-11}$ & Exact ED & $7.67 \times 10^{-9}$ & $4.37 \times 10^{-11}$ & $0$ \\
Cluster & $12$ & $0.01$ & $192$ & $1.00 \times 10^{-11}$ & Exact ED & $1.10 \times 10^{-8}$ & $5.33 \times 10^{-10}$ & $0$ \\
2D Ladder & $12$ & $0.08$ & $192$ & $1.00 \times 10^{-11}$ & Exact ED & $6.44 \times 10^{-4}$ & $6.87 \times 10^{-6}$ & $2.62 \times 10^{-9}$ \\
2D Ladder & $12$ & $0.04$ & $192$ & $1.00 \times 10^{-11}$ & Exact ED & $6.65 \times 10^{-4}$ & $8.59 \times 10^{-7}$ & $2.16 \times 10^{-10}$ \\
2D Ladder & $12$ & $0.02$ & $192$ & $1.00 \times 10^{-11}$ & Exact ED & $6.98 \times 10^{-4}$ & $1.53 \times 10^{-6}$ & $1.57 \times 10^{-11}$ \\
2D Ladder & $12$ & $0.01$ & $192$ & $1.00 \times 10^{-11}$ & Exact ED & $6.82 \times 10^{-4}$ & $1.57 \times 10^{-6}$ & $3.61 \times 10^{-13}$ \\
1D XYZ & $32$ & $0.08$ & $192$ & $1.00 \times 10^{-11}$ & Finest MPO & $1.17 \times 10^{-5}$ & $5.73 \times 10^{-6}$ & $9.36 \times 10^{-8}$ \\
1D XYZ & $32$ & $0.04$ & $192$ & $1.00 \times 10^{-11}$ & Finest MPO & $9.85 \times 10^{-7}$ & $4.75 \times 10^{-7}$ & $7.76 \times 10^{-9}$ \\
1D XYZ & $32$ & $0.02$ & $192$ & $1.00 \times 10^{-11}$ & Finest MPO & $6.43 \times 10^{-8}$ & $3.27 \times 10^{-8}$ & $5.18 \times 10^{-10}$ \\
1D XYZ & $32$ & $0.01$ & $192$ & $1.00 \times 10^{-11}$ & Finest MPO & $0$ & $0$ & $0$ \\
2D Ladder & $16$ & $0.08$ & $256$ & $1.00 \times 10^{-11}$ & Finest MPO & $1.61 \times 10^{-5}$ & $5.08 \times 10^{-6}$ & $9.36 \times 10^{-9}$ \\
2D Ladder & $16$ & $0.04$ & $256$ & $1.00 \times 10^{-11}$ & Finest MPO & $3.13 \times 10^{-6}$ & $7.53 \times 10^{-7}$ & $7.81 \times 10^{-10}$ \\
2D Ladder & $16$ & $0.02$ & $256$ & $1.00 \times 10^{-11}$ & Finest MPO & $4.36 \times 10^{-6}$ & $8.41 \times 10^{-8}$ & $5.63 \times 10^{-11}$ \\
2D Ladder & $16$ & $0.01$ & $256$ & $1.00 \times 10^{-11}$ & Finest MPO & $0$ & $0$ & $0$ \\
\midrule
\multicolumn{9}{l}{\emph{Bond dimension $\chi_{\max}$}} \\
1D XYZ & $12$ & $0.02$ & $32$ & $1.00 \times 10^{-12}$ & Exact ED & $9.17 \times 10^{-5}$ & $3.54 \times 10^{-7}$ & $1.62 \times 10^{-7}$ \\
1D XYZ & $12$ & $0.02$ & $64$ & $1.00 \times 10^{-12}$ & Exact ED & $3.61 \times 10^{-6}$ & $3.53 \times 10^{-8}$ & $8.87 \times 10^{-11}$ \\
1D XYZ & $12$ & $0.02$ & $96$ & $1.00 \times 10^{-12}$ & Exact ED & $2.50 \times 10^{-7}$ & $3.54 \times 10^{-8}$ & $8.87 \times 10^{-11}$ \\
1D XYZ & $12$ & $0.02$ & $128$ & $1.00 \times 10^{-12}$ & Exact ED & $9.18 \times 10^{-8}$ & $3.56 \times 10^{-8}$ & $8.87 \times 10^{-11}$ \\
1D XYZ & $12$ & $0.02$ & $192$ & $1.00 \times 10^{-12}$ & Exact ED & $7.47 \times 10^{-8}$ & $3.56 \times 10^{-8}$ & $8.87 \times 10^{-11}$ \\
1D XYZ & $12$ & $0.02$ & $256$ & $1.00 \times 10^{-12}$ & Exact ED & $7.41 \times 10^{-8}$ & $3.56 \times 10^{-8}$ & $8.87 \times 10^{-11}$ \\
2D Ladder & $12$ & $0.02$ & $32$ & $1.00 \times 10^{-12}$ & Exact ED & $5.48 \times 10^{-2}$ & $3.68 \times 10^{-3}$ & $1.15 \times 10^{-5}$ \\
2D Ladder & $12$ & $0.02$ & $64$ & $1.00 \times 10^{-12}$ & Exact ED & $1.40 \times 10^{-2}$ & $1.55 \times 10^{-4}$ & $1.57 \times 10^{-11}$ \\
2D Ladder & $12$ & $0.02$ & $96$ & $1.00 \times 10^{-12}$ & Exact ED & $5.63 \times 10^{-3}$ & $5.46 \times 10^{-5}$ & $1.57 \times 10^{-11}$ \\
2D Ladder & $12$ & $0.02$ & $128$ & $1.00 \times 10^{-12}$ & Exact ED & $2.69 \times 10^{-3}$ & $1.31 \times 10^{-5}$ & $1.57 \times 10^{-11}$ \\
2D Ladder & $12$ & $0.02$ & $192$ & $1.00 \times 10^{-12}$ & Exact ED & $6.98 \times 10^{-4}$ & $1.53 \times 10^{-6}$ & $1.57 \times 10^{-11}$ \\
2D Ladder & $12$ & $0.02$ & $256$ & $1.00 \times 10^{-12}$ & Exact ED & $2.52 \times 10^{-4}$ & $3.97 \times 10^{-7}$ & $1.57 \times 10^{-11}$ \\
1D XYZ & $32$ & $0.02$ & $32$ & $1.00 \times 10^{-12}$ & Finest MPO & $9.15 \times 10^{-5}$ & $4.67 \times 10^{-7}$ & $3.78 \times 10^{-8}$ \\
1D XYZ & $32$ & $0.02$ & $64$ & $1.00 \times 10^{-12}$ & Finest MPO & $3.54 \times 10^{-6}$ & $5.17 \times 10^{-10}$ & $7.21 \times 10^{-11}$ \\
1D XYZ & $32$ & $0.02$ & $96$ & $1.00 \times 10^{-12}$ & Finest MPO & $1.83 \times 10^{-7}$ & $3.22 \times 10^{-10}$ & $4.88 \times 10^{-11}$ \\
1D XYZ & $32$ & $0.02$ & $128$ & $1.00 \times 10^{-12}$ & Finest MPO & $1.83 \times 10^{-8}$ & $4.05 \times 10^{-11}$ & $1.32 \times 10^{-12}$ \\
1D XYZ & $32$ & $0.02$ & $192$ & $1.00 \times 10^{-12}$ & Finest MPO & $5.93 \times 10^{-10}$ & $0$ & $2.35 \times 10^{-14}$ \\
1D XYZ & $32$ & $0.02$ & $256$ & $1.00 \times 10^{-12}$ & Finest MPO & $0$ & $0$ & $0$ \\
2D Ladder & $16$ & $0.02$ & $32$ & $1.00 \times 10^{-12}$ & Finest MPO & $5.74 \times 10^{-2}$ & $4.84 \times 10^{-3}$ & $1.24 \times 10^{-5}$ \\
2D Ladder & $16$ & $0.02$ & $64$ & $1.00 \times 10^{-12}$ & Finest MPO & $1.41 \times 10^{-2}$ & $1.69 \times 10^{-4}$ & $1.95 \times 10^{-7}$ \\
2D Ladder & $16$ & $0.02$ & $96$ & $1.00 \times 10^{-12}$ & Finest MPO & $5.70 \times 10^{-3}$ & $5.29 \times 10^{-5}$ & $1.85 \times 10^{-7}$ \\
2D Ladder & $16$ & $0.02$ & $128$ & $1.00 \times 10^{-12}$ & Finest MPO & $2.37 \times 10^{-3}$ & $1.19 \times 10^{-5}$ & $7.75 \times 10^{-8}$ \\
2D Ladder & $16$ & $0.02$ & $192$ & $1.00 \times 10^{-12}$ & Finest MPO & $3.95 \times 10^{-4}$ & $4.89 \times 10^{-7}$ & $6.32 \times 10^{-9}$ \\
2D Ladder & $16$ & $0.02$ & $256$ & $1.00 \times 10^{-12}$ & Finest MPO & $0$ & $0$ & $0$ \\
\midrule
\multicolumn{9}{l}{\emph{SVD threshold $\varepsilon_{\mathrm{SVD}}$}} \\
1D XYZ & $12$ & $0.02$ & $192$ & $1.00 \times 10^{-7}$ & Exact ED & $2.75 \times 10^{-5}$ & $2.03 \times 10^{-6}$ & $2.64 \times 10^{-7}$ \\
1D XYZ & $12$ & $0.02$ & $192$ & $1.00 \times 10^{-9}$ & Exact ED & $4.23 \times 10^{-7}$ & $2.02 \times 10^{-8}$ & $2.13 \times 10^{-9}$ \\
1D XYZ & $12$ & $0.02$ & $192$ & $1.00 \times 10^{-11}$ & Exact ED & $7.85 \times 10^{-8}$ & $3.54 \times 10^{-8}$ & $1.03 \times 10^{-10}$ \\
1D XYZ & $12$ & $0.02$ & $192$ & $1.00 \times 10^{-13}$ & Exact ED & $7.44 \times 10^{-8}$ & $3.57 \times 10^{-8}$ & $8.75 \times 10^{-11}$ \\
Cluster & $12$ & $0.02$ & $192$ & $1.00 \times 10^{-7}$ & Exact ED & $2.70 \times 10^{-5}$ & $8.48 \times 10^{-7}$ & $0$ \\
Cluster & $12$ & $0.02$ & $192$ & $1.00 \times 10^{-9}$ & Exact ED & $4.55 \times 10^{-7}$ & $1.44 \times 10^{-8}$ & $0$ \\
Cluster & $12$ & $0.02$ & $192$ & $1.00 \times 10^{-11}$ & Exact ED & $7.67 \times 10^{-9}$ & $4.37 \times 10^{-11}$ & $0$ \\
Cluster & $12$ & $0.02$ & $192$ & $1.00 \times 10^{-13}$ & Exact ED & $1.74 \times 10^{-9}$ & $3.33 \times 10^{-10}$ & $0$ \\
2D Ladder & $12$ & $0.02$ & $192$ & $1.00 \times 10^{-7}$ & Exact ED & $7.26 \times 10^{-4}$ & $1.56 \times 10^{-5}$ & $2.51 \times 10^{-8}$ \\
2D Ladder & $12$ & $0.02$ & $192$ & $1.00 \times 10^{-9}$ & Exact ED & $6.58 \times 10^{-4}$ & $1.54 \times 10^{-6}$ & $6.74 \times 10^{-11}$ \\
2D Ladder & $12$ & $0.02$ & $192$ & $1.00 \times 10^{-11}$ & Exact ED & $6.98 \times 10^{-4}$ & $1.53 \times 10^{-6}$ & $1.57 \times 10^{-11}$ \\
2D Ladder & $12$ & $0.02$ & $192$ & $1.00 \times 10^{-13}$ & Exact ED & $6.95 \times 10^{-4}$ & $1.53 \times 10^{-6}$ & $1.57 \times 10^{-11}$ \\
1D XYZ & $32$ & $0.02$ & $192$ & $1.00 \times 10^{-7}$ & Finest MPO & $2.76 \times 10^{-5}$ & $2.09 \times 10^{-6}$ & $1.65 \times 10^{-7}$ \\
1D XYZ & $32$ & $0.02$ & $192$ & $1.00 \times 10^{-9}$ & Finest MPO & $3.51 \times 10^{-7}$ & $1.79 \times 10^{-8}$ & $1.99 \times 10^{-9}$ \\
1D XYZ & $32$ & $0.02$ & $192$ & $1.00 \times 10^{-11}$ & Finest MPO & $4.30 \times 10^{-9}$ & $2.57 \times 10^{-10}$ & $1.68 \times 10^{-11}$ \\
1D XYZ & $32$ & $0.02$ & $192$ & $1.00 \times 10^{-13}$ & Finest MPO & $0$ & $0$ & $0$ \\
\bottomrule
\end{tabular*}
\end{table*}

%% file: figures/tikz/fig4_ensemble.tex
\begin{tikzpicture}
\begin{groupplot}[
    group style={
        group size=3 by 1,
        horizontal sep=1.30cm,
    },
    f4p,
    scale only axis,
    width=4.22cm,
    height=2.08cm,
    xlabel style={yshift=2pt},
    ylabel style={yshift=-2pt},
    title style={yshift=0pt},
]
\nextgroupplot[
    xmode=log,
    ymode=log,
    xmin=0.06, xmax=5.8,
    ymin=0.025, ymax=6500,
    ytick={0.1, 1, 10, 100, 1000},
    xlabel={Exact R\'enyi entropy $S_{1/2}$},
    ylabel={Upper bound},
    title={(a) $500$ random graphs ($0/500$ violations)},
    legend pos=north west,
    legend style={xshift=1pt, yshift=1pt, row sep=-1.2pt, font=\tiny},
]
    \addplot[only marks, mark=*, mark size=0.65pt, color=fgraymid, opacity=0.38, mark options={fill=fgraymid, draw=none}] table[x=exact, y=basis, col sep=comma] {figures/data/fig3_c.csv};
    \addlegendentry{Basis (Corollary~2)}
    \addplot[only marks, mark=*, mark size=0.68pt, color=fblue, opacity=0.65, mark options={fill=fblue, draw=none}] table[x=exact, y=ours, col sep=comma] {figures/data/fig3_c.csv};
    \addlegendentry{Evaluated $\widehat{C}_\beta$ (Thm.~1)}
    \addplot[fblack, solid, line width=1.0pt, domain=0.08:5.2, samples=2, forget plot] {x};
    \addplot[fgraydk, dashed, line width=0.9pt, domain=0.08:5.2, samples=2, forget plot] {2*x};
    \node[font=\scriptsize, text=fblack, anchor=north west] at (axis cs:2.2, 1.35) {$y = x$};
    \node[font=\tiny, text=fgraydk, anchor=south west, inner sep=0.6pt, fill=white, fill opacity=0.92, text opacity=1] at (axis cs:0.068, 0.42) {$y = 2 \cdot x$};
    \draw[->, fgraydk, line width=0.5pt] (axis cs:0.105, 0.39) -- (axis cs:0.115, 0.24);

\nextgroupplot[
    ymode=log,
    xmin=-0.55, xmax=4.55,
    ymin=0.82, ymax=680,
    xtick={0, 1, 2, 3, 4},
    xticklabels={1D Chain, 2D Grid, Tree, 3-Regular, Erd\H{o}s--R\'enyi},
    xticklabel style={rotate=22, anchor=east, yshift=1pt},
    ytick={1, 10, 100},
    ylabel={Ratio to exact $S_{1/2}$},
    title={(b) Tightness by topology (with outliers)},
    legend image code/.code={
        \draw[#1] (0cm,-0.08cm) rectangle (0.30cm,0.08cm);
    },
    legend pos=north west,
    legend style={xshift=1pt, yshift=1pt, row sep=-1pt, font=\tiny},
]
    \draw[fblack, dashed, line width=0.75pt] (axis cs:-0.55, 1.0) -- (axis cs:4.55, 1.0);
    \addlegendimage{fill=fblue, draw=black, line width=0.6pt}
    \addlegendentry{Evaluated $\widehat{C}_\beta$, Thm.~1 (median $1.82{\times}$)}
    \addlegendimage{fill=fneutral, postaction={pattern=north east lines, pattern color=black!70}, draw=black, line width=0.6pt}
    \addlegendentry{Basis, Cor.~2 (median $11.06{\times}$)}

    \input{figures/data/fig4_b_boxes.tex}

\nextgroupplot[
    xmin=5.4, xmax=12.6,
    ymin=0, ymax=18.2,
    xtick={6, 8, 10, 12},
    ytick={0, 4, 8, 12, 16},
    xlabel={Number of qubits $n$},
    ylabel={Ratio to exact $S_{1/2}$},
    title={(c) Random-graph scaling ($\beta{=}0.8$)},
    legend pos=north west,
    legend style={xshift=1pt, yshift=1pt, row sep=-1.2pt, font=\tiny},
    legend image post style={scale=0.72},
]
    \draw[fblack, densely dotted, line width=0.8pt] (axis cs:5.4, 1.0) -- (axis cs:12.6, 1.0);
    \addplot[name path=b_hi, draw=none, forget plot] table[x=n, y=basis_q75, col sep=comma] {figures/data/fig4_c_r6.csv};
    \addplot[name path=b_lo, draw=none, forget plot] table[x=n, y=basis_q25, col sep=comma] {figures/data/fig4_c_r6.csv};
    \addplot[fgraymid, opacity=0.22, forget plot] fill between[of=b_hi and b_lo];
    \addplot[fgraydk, dashed, line width=1.3pt, mark=square*, mark size=1.45pt, mark options={fill=fgraydk}] table[x=n, y=basis_med, col sep=comma] {figures/data/fig4_c_r6.csv};
    \addlegendentry{Basis, Corollary~2 (median, quartiles)}

    \addplot[name path=o_hi, draw=none, forget plot] table[x=n, y=ours_q75, col sep=comma] {figures/data/fig4_c_r6.csv};
    \addplot[name path=o_lo, draw=none, forget plot] table[x=n, y=ours_q25, col sep=comma] {figures/data/fig4_c_r6.csv};
    \addplot[fblue, opacity=0.22, forget plot] fill between[of=o_hi and o_lo];
    \addplot[fblue, solid, line width=1.35pt, mark=*, mark size=1.55pt, mark options={fill=fblue}] table[x=n, y=ours_med, col sep=comma] {figures/data/fig4_c_r6.csv};
    \addlegendentry{Evaluated $\widehat{C}_\beta$, Thm.~1 (median, quartiles)}
\end{groupplot}
\end{tikzpicture}

%% file: figures/tikz/fig5_sweeps.tex
\input{figures/data/fig3_b_params.tex}
\begin{tikzpicture}
\begin{groupplot}[
    group style={
        group size=3 by 1,
        horizontal sep=1.14cm,
    },
    f4p,
    scale only axis,
    width=4.36cm,
    height=2.25cm,
    xlabel style={yshift=2pt},
    ylabel style={yshift=-2pt},
    title style={yshift=0pt},
]
\nextgroupplot[
    xmin=0.15, xmax=8.2,
    ymin=0, ymax=5.8,
    xtick={0.5, 2, 4, 6, 8},
    xticklabels={$1/2$, $2$, $4$, $6$, $8$},
    ytick={0, 1, 2, 3, 4, 5},
    xlabel={R\'enyi order $\alpha$},
    ylabel={R\'enyi entropy, bound},
    title={(a) Order crossover ($2 \times 6$ ladder)},
    legend style={at={(0.99,0.22)}, anchor=south east, row sep=-2.2pt, font=\tiny},
]
    \fill[black!5] (axis cs:0.15, 0) rectangle (axis cs:0.5, 5.8);
    \draw[fblack, densely dashed, line width=0.95pt] (axis cs:0.5, 0) -- (axis cs:0.5, 5.8);
    \addplot[fblack, dashed, line width=1.25pt, mark=*, mark size=1.35pt, mark repeat=2, mark options={fill=fblack}, forget plot] table[x=alpha, y=exact, col sep=comma] {figures/data/fig3_b_exact.csv};
    \node[font=\scriptsize, text=fblack, anchor=south west] at (axis cs:1.85, 0.65) {Exact $S_\alpha$};
    \addplot[fblue, solid, line width=1.45pt, domain=0.5:8.2, samples=2] {\FigCbeta};
    \addlegendentry{Evaluated Thm.~1 ($\widehat{C}_\beta = \FigCbeta$)}
    \addplot[fred, solid, line width=1.45pt, domain=2.072:8.2, samples=120] {\FigHalfDl * x / (x - 1)};
    \addlegendentry{Evaluated Thm.~2 ($\widehat{\Delta}_\lambda$)}
    \draw[fred, densely dotted, line width=0.95pt] (axis cs:1.05, \FigHalfDl) -- (axis cs:8.2, \FigHalfDl);
    \addplot[only marks, mark=*, mark size=2.3pt, mark options={fill=fgold, draw=fblack, line width=0.7pt}, forget plot] coordinates {(\FigAstar, \FigCbeta)};
    \node[font=\scriptsize, text=fblack] (ast) at (axis cs:5.15, 4.82) {$\widehat{\alpha}_0 \approx 7.1$};
    \draw[->, fblack, line width=0.6pt] (axis cs:5.75, 4.62) -- (axis cs:6.95, 3.63);
    \node[font=\tiny, text=fblack, align=left, anchor=north west] at (axis cs:0.60, 5.58) {$\alpha = 1/2$\\[-1pt](Theorem~4)};

\nextgroupplot[
    xmode=log,
    xmin=0.045, xmax=5.5,
    ymin=0.8, ymax=13.2,
    xtick={0.1, 0.5, 1, 2, 5},
    xticklabels={$0.1$, $0.5$, $1$, $2$, $5$},
    ytick={1, 4, 8, 12},
    xlabel={Inverse temperature $\beta$},
    ylabel={Ratio $\widehat{C}_\beta / S_{1/2}$},
    title={(b) Temperature sweep (remaining)},
    legend pos=north west,
    legend style={xshift=0pt, yshift=2pt, row sep=-1.5pt},
    legend image post style={scale=0.68},
]
    \draw[fblack, densely dotted, line width=0.85pt] (axis cs:0.045, 1.0) -- (axis cs:5.5, 1.0);
    \addplot[fblue, solid, line width=1.25pt] table[x=beta, y=Rydberg_ratio, col sep=comma] {figures/data/fig3_b_temp.csv};
    \addlegendentry{Rydberg}
    \addplot[fgreendk, solid, line width=1.25pt] table[x=beta, y=Cluster_3Local_ratio, col sep=comma] {figures/data/fig3_b_temp.csv};
    \addlegendentry{Cluster-Ising}
    \addplot[fred, dashed, line width=1.25pt] table[x=beta, y=MBL_Heisenberg_ratio, col sep=comma] {figures/data/fig3_b_temp.csv};
    \addlegendentry{Disordered ($10$ seeds)}
    \addplot[fviolet, dashed, line width=1.25pt] table[x=beta, y=Tree_ratio, col sep=comma] {figures/data/fig3_b_temp.csv};
    \addlegendentry{Tree ($10$ seeds)}
    \addplot[fblack, dashdotted, line width=1.25pt] table[x=beta, y=3Reg_Expander_ratio, col sep=comma] {figures/data/fig3_b_temp.csv};
    \addlegendentry{3-Regular ($10$ seeds)}

\nextgroupplot[
    ybar=0pt,
    bar width=0.17,
    xmin=-0.58, xmax=4.58,
    ymin=0, ymax=43.0,
    xtick={0, 1, 2, 3, 4},
    xticklabels={Tree ($30$), Disordered ($30$), Ladder, $3{\times}4$ Grid, 3-Regular ($30$)},
    xticklabel style={rotate=22, anchor=east, yshift=1pt},
    ytick={0, 10, 20, 30},
    ylabel={R\'enyi entropy, bound},
    title={(c) Non-lattice \& grid ($n{=}12$, $\beta{=}0.8$)},
    legend columns=2,
    legend pos=north west,
    legend style={xshift=-1pt, yshift=2pt, column sep=3pt, row sep=-1.8pt, font=\tiny, /tikz/every even column/.append style={column sep=6pt}},
    legend image code/.code={
        \draw[#1] (0cm,-0.07cm) rectangle (0.20cm,0.07cm);
    },
]
    \addplot[fill=fgreen, draw=black, line width=0.6pt, error bars/.cd, y dir=both, y explicit, error bar style={line width=0.55pt, black}]
        table[x=idx, y=ex_m, y error=ex_s, col sep=comma] {figures/data/fig5_c_bars.csv};
    \addlegendentry{Exact $S_{1/2}$}
    \addplot[fill=fblue, draw=black, line width=0.6pt, error bars/.cd, y dir=both, y explicit, error bar style={line width=0.55pt, black}]
        table[x=idx, y=our_m, y error=our_s, col sep=comma] {figures/data/fig5_c_bars.csv};
    \addlegendentry{Evaluated $\widehat{C}_\beta$ (Thm.~1)}
    \addplot[fill=fredlt, postaction={pattern=north east lines, pattern color=black!65}, draw=black, line width=0.6pt, error bars/.cd, y dir=both, y explicit, error bar style={line width=0.55pt, black}]
        table[x=idx, y=zf_m, y error=zf_s, col sep=comma] {figures/data/fig5_c_bars.csv};
    \addlegendentry{Scalable $\widehat{B}_{Z\text{-free}}$ (Cor.~1)}
    \addplot[fill=fneutral, postaction={pattern=dots, pattern color=black!65}, draw=black, line width=0.6pt, error bars/.cd, y dir=both, y explicit, error bar style={line width=0.55pt, black}]
        table[x=idx, y=bas_m, y error=bas_s, col sep=comma] {figures/data/fig5_c_bars.csv};
    \addlegendentry{Basis (Corollary~2)}
    \draw[fgraydk, dash pattern=on 4pt off 2pt on 1pt off 2pt, line width=0.95pt] (axis cs:-0.58, 8.3178) -- (axis cs:4.58, 8.3178);
    \addlegendimage{line legend, fgraydk, dash pattern=on 4pt off 2pt on 1pt off 2pt, line width=0.95pt}
    \addlegendentry{Volume ceiling ($8.32$)}
\end{groupplot}
\end{tikzpicture}

%% file: main_isit_long.bbl
\begin{thebibliography}{10}
\providecommand{\url}[1]{#1}
\csname url@samestyle\endcsname
\providecommand{\newblock}{\relax}
\providecommand{\bibinfo}[2]{#2}
\providecommand{\BIBentrySTDinterwordspacing}{\spaceskip=0pt\relax}
\providecommand{\BIBentryALTinterwordstretchfactor}{4}
\providecommand{\BIBentryALTinterwordspacing}{\spaceskip=\fontdimen2\font plus
\BIBentryALTinterwordstretchfactor\fontdimen3\font minus
  \fontdimen4\font\relax}
\providecommand{\BIBforeignlanguage}[2]{{%
\expandafter\ifx\csname l@#1\endcsname\relax
\typeout{** WARNING: IEEEtran.bst: No hyphenation pattern has been}%
\typeout{** loaded for the language `#1'. Using the pattern for}%
\typeout{** the default language instead.}%
\else
\language=\csname l@#1\endcsname
\fi
#2}}
\providecommand{\BIBdecl}{\relax}
\BIBdecl

\bibitem{AmicoFazioOsterlohVedral2008}
L.~Amico, R.~Fazio, A.~Osterloh, and V.~Vedral, ``Entanglement in many-body
  systems,'' \emph{Reviews of Modern Physics}, vol.~80, no.~2, pp. 517--576,
  2008.

\bibitem{EisertCramerPlenio2010}
J.~Eisert, M.~Cramer, and M.~B. Plenio, ``Colloquium: Area laws for the
  entanglement entropy,'' \emph{Reviews of Modern Physics}, vol.~82, no.~1, pp.
  277--306, 2010.

\bibitem{Feynman1982}
R.~P. Feynman, ``Simulating physics with computers,'' \emph{International
  Journal of Theoretical Physics}, vol.~21, no. 6--7, pp. 467--488, 1982.

\bibitem{VerstraeteMurgCirac2008}
F.~Verstraete, V.~Murg, and J.~I. Cirac, ``Matrix product states, projected
  entangled pair states, and variational renormalization group methods for
  quantum spin systems,'' \emph{Advances in Physics}, vol.~57, no.~2, pp.
  143--224, 2008.

\bibitem{NielsenChuang2010}
M.~A. Nielsen and I.~L. Chuang, \emph{Quantum Computation and Quantum
  Information}, 10th~ed.\hskip 1em plus 0.5em minus 0.4em\relax Cambridge,
  U.K.: Cambridge University Press, 2010.

\bibitem{TakahashiUmezawa1975}
Y.~Takahashi and H.~Umezawa, ``Thermo field dynamics,'' \emph{Collective
  Phenomena}, vol.~2, pp. 55--80, 1975.

\bibitem{Israel1976}
W.~Israel, ``Thermo-field dynamics of black holes,'' \emph{Physics Letters A},
  vol.~57, no.~2, pp. 107--110, 1976.

\bibitem{Watrous2018}
J.~Watrous, \emph{The Theory of Quantum Information}.\hskip 1em plus 0.5em
  minus 0.4em\relax Cambridge, U.K.: Cambridge University Press, 2018.

\bibitem{DuttaFaulkner2021}
S.~Dutta and T.~Faulkner, ``A canonical purification for the entanglement wedge
  cross-section,'' \emph{Journal of High Energy Physics}, vol. 2021, no.~3, p.
  178, 2021.

\bibitem{Hastings2006}
M.~B. Hastings, ``Solving gapped {Hamiltonians} locally,'' \emph{Physical
  Review B}, vol.~73, no.~8, p. 085115, 2006.

\bibitem{MolnarSchuchVerstraeteCirac2015}
A.~Moln{\'a}r, N.~Schuch, F.~Verstraete, and J.~I. Cirac, ``Approximating
  {Gibbs} states of local {Hamiltonians} efficiently with {PEPS},''
  \emph{Physical Review B}, vol.~91, no.~4, p. 045138, 2015.

\bibitem{GuthJarkovskyMolnarSchuchCirac2020}
J.~Guth~Jarkovsk{\'y}, A.~Moln{\'a}r, N.~Schuch, and J.~I. Cirac, ``Efficient
  description of many-body systems with matrix product density operators,''
  \emph{PRX Quantum}, vol.~1, no.~1, p. 010304, 2020.

\bibitem{NysCarrasquilla2025}
J.~Nys and J.~Carrasquilla, ``Fermionic neural {Gibbs} states,'' 2025,
  arXiv:2512.04663.

\bibitem{VerstraeteCirac2006}
F.~Verstraete and J.~I. Cirac, ``Matrix product states represent ground states
  faithfully,'' \emph{Physical Review B}, vol.~73, no.~9, p. 094423, 2006.

\bibitem{SchuchWolfVerstraeteCirac2008}
N.~Schuch, M.~M. Wolf, F.~Verstraete, and J.~I. Cirac, ``Entropy scaling and
  simulability by matrix product states,'' \emph{Physical Review Letters}, vol.
  100, no.~3, p. 030504, 2008.

\bibitem{Alhambra2023}
{\'A}.~M. Alhambra, ``Quantum many-body systems in thermal equilibrium,''
  \emph{PRX Quantum}, vol.~4, no.~4, p. 040201, 2023.

\bibitem{WolfVerstraeteHastingsCirac2008}
M.~M. Wolf, F.~Verstraete, M.~B. Hastings, and J.~I. Cirac, ``Area laws in
  quantum systems: Mutual information and correlations,'' \emph{Physical Review
  Letters}, vol. 100, no.~7, p. 070502, 2008.

\bibitem{she16}
N.~E. Sherman, T.~Devakul, M.~B. Hastings, and R.~R.~P. Singh,
  ``Nonzero-temperature entanglement negativity of quantum spin models: {Area}
  law, linked cluster expansions, and sudden death,'' \emph{Physical Review E},
  vol.~93, no.~2, p. 022128, 2016.

\bibitem{ScaletAlhambraStyliarisCirac2021}
S.~O. Scalet, {\'A}.~M. Alhambra, G.~Styliaris, and J.~I. Cirac, ``Computable
  {R\'enyi} mutual information: Area laws and correlations,'' \emph{Quantum},
  vol.~5, p. 541, 2021.

\bibitem{KlieschGogolinKastoryanoRieraEisert2014}
M.~Kliesch, C.~Gogolin, M.~J. Kastoryano, A.~Riera, and J.~Eisert, ``Locality
  of temperature,'' \emph{Physical Review X}, vol.~4, no.~3, p. 031019, 2014.

\bibitem{burri2026minreflected}
L.~Burri, ``Min-reflected entropy = doubly minimized {Petz} {R\'enyi} mutual
  information of order 1/2,'' \emph{Journal of Mathematical Physics}, vol.~67,
  no.~8, p. 082202, 2026.

\bibitem{KuwaharaAlhambraAnshu2021}
T.~Kuwahara, {\'A}.~M. Alhambra, and A.~Anshu, ``Improved thermal area law and
  quasilinear time algorithm for quantum {Gibbs} states,'' \emph{Physical
  Review X}, vol.~11, no.~1, p. 011047, 2021.

\bibitem{Zanardi2001}
P.~Zanardi, ``Entanglement of quantum evolutions,'' \emph{Physical Review A},
  vol.~63, no.~4, p. 040304, 2001.

\bibitem{Ryan2002}
R.~A. Ryan, \emph{Introduction to Tensor Products of {Banach} Spaces}, ser.
  Springer Monographs in Mathematics.\hskip 1em plus 0.5em minus 0.4em\relax
  London, U.K.: Springer, 2002.

\bibitem{AubrunSzarek2017}
G.~Aubrun and S.~J. Szarek, \emph{Alice and {Bob} Meet {Banach}: The Interface
  of Asymptotic Geometric Analysis and Quantum Information Theory}, ser.
  Mathematical Surveys and Monographs.\hskip 1em plus 0.5em minus 0.4em\relax
  Providence, RI, USA: American Mathematical Society, 2017, vol. 223.

\bibitem{Sachdev2011}
S.~Sachdev, \emph{Quantum Phase Transitions}, 2nd~ed.\hskip 1em plus 0.5em
  minus 0.4em\relax Cambridge, U.K.: Cambridge University Press, 2011.

\bibitem{Renyi1961}
A.~R{\'e}nyi, ``On measures of entropy and information,'' in \emph{Proceedings
  of the Fourth Berkeley Symposium on Mathematical Statistics and Probability,
  Volume 1: Contributions to the Theory of Statistics}.\hskip 1em plus 0.5em
  minus 0.4em\relax Berkeley, CA, USA: University of California Press, 1961,
  pp. 547--561.

\bibitem{tom15}
M.~Tomamichel, \emph{Quantum Information Processing with Finite Resources:
  Mathematical Foundations}, ser. SpringerBriefs in Mathematical Physics.\hskip
  1em plus 0.5em minus 0.4em\relax Cham, Switzerland: Springer, 2016, vol.~5.

\bibitem{Bernien2017}
H.~Bernien, S.~Schwartz, A.~Keesling, H.~Levine, A.~Omran, H.~Pichler, S.~Choi,
  A.~S. Zibrov, M.~Endres, M.~Greiner, V.~Vuleti\'c, and M.~D. Lukin, ``Probing
  many-body dynamics on a 51-atom quantum simulator,'' \emph{Nature}, vol. 551,
  pp. 579--584, 2017.

\bibitem{BriegelRaussendorf2001}
H.~J. Briegel and R.~Raussendorf, ``Persistent entanglement in arrays of
  interacting particles,'' \emph{Physical Review Letters}, vol.~86, no.~5, pp.
  910--913, 2001.

\bibitem{NandkishoreHuse2015}
R.~Nandkishore and D.~A. Huse, ``Many-body localization and thermalization in
  quantum statistical mechanics,'' \emph{Annual Review of Condensed Matter
  Physics}, vol.~6, pp. 15--38, 2015.

\bibitem{HooryLinialWigderson2006}
S.~Hoory, N.~Linial, and A.~Wigderson, ``Expander graphs and their
  applications,'' \emph{Bulletin of the American Mathematical Society},
  vol.~43, no.~4, pp. 439--561, 2006.

\bibitem{Knuth1997}
D.~E. Knuth, \emph{The Art of Computer Programming, Volume 1: Fundamental
  Algorithms}, 3rd~ed.\hskip 1em plus 0.5em minus 0.4em\relax Reading, MA, USA:
  Addison-Wesley, 1997.

\bibitem{Bhatia1997}
R.~Bhatia, \emph{Matrix Analysis}, ser. Graduate Texts in Mathematics.\hskip
  1em plus 0.5em minus 0.4em\relax New York, NY, USA: Springer-Verlag, 1997,
  vol. 169.

\bibitem{zag19}
V.~A. Zagrebnov, \emph{Gibbs Semigroups}, ser. Operator Theory: Advances and
  Applications.\hskip 1em plus 0.5em minus 0.4em\relax Cham, Switzerland:
  Birkh{\"a}user, 2019, vol. 273.

\bibitem{Simon2005}
B.~Simon, \emph{Trace Ideals and Their Applications}, 2nd~ed., ser.
  Mathematical Surveys and Monographs.\hskip 1em plus 0.5em minus 0.4em\relax
  Providence, RI, USA: American Mathematical Society, 2005, vol. 120.

\bibitem{gol11}
C.~Goldschmidt, D.~Ueltschi, and P.~Windridge, ``Quantum {Heisenberg} models
  and their probabilistic representations,'' in \emph{Entropy and the Quantum
  II}, ser. Contemporary Mathematics.\hskip 1em plus 0.5em minus 0.4em\relax
  Providence, RI, USA: American Mathematical Society, 2011, vol. 552, pp.
  177--224.

\bibitem{eng00}
K.-J. Engel and R.~Nagel, \emph{One-Parameter Semigroups for Linear Evolution
  Equations}, ser. Graduate Texts in Mathematics.\hskip 1em plus 0.5em minus
  0.4em\relax New York, NY, USA: Springer-Verlag, 2000, vol. 194.

\bibitem{Petz1986}
D.~Petz, ``Quasi-entropies for finite quantum systems,'' \emph{Reports on
  Mathematical Physics}, vol.~23, no.~1, pp. 57--65, 1986.

\bibitem{Audenaert2014}
K.~M.~R. Audenaert, ``Comparisons between quantum state distinguishability
  measures,'' \emph{Quantum Information and Computation}, vol.~14, no. 1--2,
  pp. 31--38, 2014.

\end{thebibliography}
